\documentclass[11pt,letterpaper]{article}

\usepackage[hmargin=1in,vmargin=0.9in]{geometry}
\usepackage{amsmath,amssymb,amsthm}
\usepackage{graphicx,booktabs,tikz}
\usepackage[ruled]{algorithm2e}
\usepackage[round]{natbib}
\usepackage[hidelinks]{hyperref}
\usepackage{cleveref}

\newtheorem{theorem}{Theorem}
\newtheorem{lemma}[theorem]{Lemma}
\newtheorem{proposition}[theorem]{Proposition}
\newtheorem{corollary}[theorem]{Corollary}
\theoremstyle{definition}
\newtheorem{definition}[theorem]{Definition}
\newenvironment{proofsketch}{\begin{proof}[Proof sketch]}{\end{proof}}
\newcommand{\Idiv}[2]{I(#1 \Vert #2)}
\Crefname{algocf}{Algorithm}{Algorithms}
\hypersetup{pdftitle={Exact Recovery in the Geometric Block Model via Graph Repair},pdfauthor={Feng Yu, Ying Su}}
\title{Exact Recovery in the\\Geometric Block Model via Graph Repair}
\author{%
Feng Yu\textsuperscript{1}\qquad Ying Su\textsuperscript{2}\\[0.4em]
\small \textsuperscript{1}Department of Mathematical Sciences\qquad \textsuperscript{2}Border Biomedical Research Center\\
\small The University of Texas at El Paso, El Paso, TX 79968, USA\\
\small\texttt{\href{mailto:fyu@utep.edu}{fyu@utep.edu}\quad\href{mailto:ysu2@utep.edu}{ysu2@utep.edu}}}
\date{}

\begin{document}

\maketitle

\begin{abstract}
In the geometric block model (GBM), vertices have random positions and are connected within a larger radius for same-community pairs than for cross-community pairs. Existing methods for exact recovery in the GBM delete edges based on their common-neighbor counts. However, such methods face a structural limitation: same-community and cross-community edges can have similar common-neighbor counts, so removing the latter may also disconnect a community. To address this limitation, we propose a graph repair algorithm that uses information about non-adjacent pairs overlooked by the deletion method. We introduce a deterministic test that adds an edge between two non-adjacent vertices if they have sufficiently many common neighbors and these common neighbors form a clique in the original graph. For two balanced communities in the one-dimensional GBM with within- and cross-community connection radii $a\log n/n$ and $b\log n/n$, respectively, we derive an explicit sufficient condition under which the proposed algorithm achieves exact recovery with high probability. For moderate $b$, adding edges improves the sufficient bound on $a$. Previous recovery guarantees require $a\ge 2b$ \citep{chien2020,gbm2023}. Our new connectivity analysis of deletion alone gives a sufficient boundary of $b+\tfrac{2+2\sqrt2}{3}\sqrt b+O(b^{1/4})$ as $b\to\infty$, matching the necessary condition $a\ge b+1/2$ to leading order \citep{gbm2023}. We also extend parts of our analysis to $k$ balanced communities.

\end{abstract}

\section{Introduction}

Block models are the standard framework for community detection on random graphs. In the stochastic block model (SBM), the vertex set is a disjoint union $V=V_1\sqcup\dots\sqcup V_k$, and a pair $u\in V_i$, $v\in V_j$ is joined independently with probability $q_{ij}$, typically higher within communities than between communities. The Erd\H{o}s-R\'enyi graph \citep{erdos1959} is the case of a single block. The exact recovery threshold for the SBM is understood in considerable detail \citep{abbe2017}. Many real networks exhibit transitivity, meaning that two neighbors of a vertex tend to be connected to each other. The SBM does not capture this dependence because edges are independent given the community labels. The geometric block model (GBM) \citep{gbm2018} introduces transitivity through geometry: every vertex carries a position in a metric space, and two vertices are connected if their distance is below a threshold that depends on whether they belong to the same community. The GBM stands to the random geometric graph (RGG) \citep{gilbert1961} as the SBM stands to the Erd\H{o}s-R\'enyi graph. The overlap between neighborhoods makes the number of common neighbors a natural statistic for community detection in the GBM.

The existing recovery guarantee for the one-dimensional GBM \citep{gbm2023} is based on an edge-deletion algorithm: it computes the common-neighbor count for each edge, retains or deletes the edge according to this count, and then returns the connected components of the remaining graph. This design has an inherent limitation: same-community and cross-community edges can have similar common-neighbor counts. Consequently, removing cross-community edges may also remove same-community edges. For exact recovery, however, the remaining edges must still connect all vertices within each community. This additional connectivity requirement leads to a more restrictive sufficient condition for recovery. \citet{gbm2023} identified whether exact recovery is possible beyond their sufficient recovery boundary as an open question.

In this work, we study exact recovery in the one-dimensional geometric block model. To overcome the inherent limitation of the edge-deletion approach, we propose an algorithm that adds edges between selected non-adjacent vertices that are likely to belong to the same community. We call this the \emph{add stage}. For a cross-community radius of $b\log n/n$, the add stage improves our bound on the within-community radius for moderate values of $b$. The bound for deletion alone matches the necessary bound of \citet{gbm2023} to leading order as $b\to\infty$.

In this paper, \Cref{sec:prelim} introduces the model and the proposed algorithm. \Cref{sec:analysis} establishes sufficient conditions for exact recovery, which we convert into explicit recovery boundaries in \Cref{sec:boundary}. The appendices contain the detailed proofs, the extension to $k$ balanced communities, and numerical experiments.

\subsection{Main contributions}\label{sec:contributions}

Consider the vertex set $V=V_1\sqcup V_2$ with $|V_1|=|V_2|=n/2$ and their the positions $X_1,\ldots,X_n$ are independent and uniform on the circle of circumference $1$. For fixed $a>b>0$, a pair of vertices $(u, v)$ at distance $d(X_u,X_v)$ is joined when
\begin{align*}
    d(X_u,X_v)\le r_s=\frac{a\log n}{n}\ \mbox{ if $u,v$ share a community}, \quad d(X_u,X_v)\le r_d=\frac{b\log n}{n}\ \mbox{ otherwise}.
\end{align*}
Let $x=d(X_u,X_v)$ be the separation of $(u,v)$ and write $\xi=xn/\log n$ for its separation in units of $\log n/n$. Let $C(u,v)$ be the number of common neighbors of $u$ and $v$. Conditional on their separation, the count has mean approximately $c_s(\xi)\log n$ for a same-community pair and $c_d(\xi)\log n$ for a cross-community pair. $c_d(\xi)=2b$ when $\xi\le a-b$ and $c_s(\xi)$ can also equal to $2b$. Therefore, a rule that removes edges with counts near $2b\log n$ to eliminate cross-community edges can also remove same-community edges.

Our algorithm has two stages. Following \citet{tsourakakis2017, gbm2023}, the first stage deletes an existing edge $(u,v)$ if its triangle count satisfies $C(u,v)/\log n\in[T_-,T_+)$. The second stage adds an edge for a non-adjacent pair $(u,v)$ if $C(u,v)\ge\mu\log n$ and its common neighborhood induces a complete subgraph. Our main result in \Cref{thm:main} gives sufficient conditions for the recovery of the two communities with high probability, yielding a sufficient recovery boundary $a_{\mathrm{rep}}(b)$. That is, whenever $a>a_{\mathrm{rep}}(b)$, the GBM is recovered with high probability through our algorithm. A new analysis of connectivity through retained edges gives a sharper sufficient bound on $a$ for deletion alone. For moderate values of $b$, adding edges lowers this bound further. The recovery guarantees of \citet{chien2020} and \citet{gbm2023} require $a\ge 2b$. For sufficiently large $b$, our two bounds coincide and equal $b+\tfrac{2+2\sqrt2}{3}\sqrt b+O(b^{1/4})$, which is below $2b$.

Finally, the main technical challenge is to establish connectivity within each community through the added edges. Even if every vertex gains a neighbor on each side, the community may remain disconnected because vertices from different connected components can interleave around the circle. To address this difficulty, we call a pair of consecutive vertices within a community a \emph{boundary} if the two vertices belong to different components. We show that, under suitable conditions, the existence of one boundary implies the existence of another further along the circle. Repeating this argument yields a chain of $\Theta(n/\log n)$ boundaries, which we rule out with high probability.

\subsection{Related work}
\noindent\textbf{Geometric block models.} The GBM was introduced by \citet{gbm2018} to incorporate transitivity into block models. \citet{gbm2023} established necessary and sufficient conditions for community recovery using connectivity results for random annulus graphs. \citet{chien2020} study active learning in the GBM and give conditions under which their algorithm recovers the communities exactly without querying any labels. \citet{avrachenkov2021} develop higher-order spectral methods for clustering geometric graphs. \citet{lichev2024} study the structure and coloring of deterministic annulus graphs in $\mathbb{R}^d$.

\noindent\textbf{Euclidean and latent space models.} A related line of work studies community detection in Euclidean random graphs \citep{sankararaman2018}. Sharp exact recovery thresholds have been established for the geometric stochastic block model \citep{gaudio2024,gaudio2025b} and the two-community geometric hidden community model \citep{gaudio2025}. In the geometric stochastic block model, vertex locations are observed, and edges are sampled independently given the locations and community labels. Related models include latent space models \citep{hoff2002,handcock2007}, random dot product graphs \citep{young2007,athreya2018}, and hyperbolic random graphs \citep{krioukov2010}.

\noindent\textbf{Recovery without geometry.} \citet{abbe2017} surveys exact recovery in the stochastic block model and its variants. Related extensions include degree-corrected models \citep{karrer2011}, mixed-membership models \citep{airoldi2008}, and mixture multilayer networks, for which \citet{fan2022alma} develop an alternating minimization method. In the logarithmic-degree regime of the SBM, most vertices do not belong to any triangle, making triangle-counting methods ineffective for exact recovery \citep{gbm2023}.

\noindent\textbf{Transitivity and the detection of geometry.} Other random graph models incorporate transitivity through triangles and other small subgraphs \citep{newman2009,bollobas2011}, random intersections \citep{karonski1999}, small-world rewiring \citep{watts1998}, or exponential-family specifications \citep{frank1986,chatterjee2013}. \citet{bubeck2016} and \citet{bangachev2024} study the detection of latent geometry using small-subgraph statistics, including signed triangle counts. \citet{yuan2025} studies the asymptotic distribution of the global clustering coefficient in random annulus graphs, while \citet{yuan2025dim} develop a statistical test for the dimension of random geometric graphs. \citet{yu2025subgraphs} derive explicit formulas for counting small edge-weighted subgraphs.

\section{Model, geometry, and algorithm}\label{sec:prelim}

We first introduce the necessary definitions and notation, then describe the geometry of common neighborhoods in the GBM and present the graph repair algorithm.

\begin{definition}[Random annulus graph (RAG)]
Draw $X_1,\dots,X_n$ independently and uniformly on $[0,1]$ and let $d(x,y) = \min\{|x-y|, 1-|x-y|\}$ be wraparound distance. For $0 \le r_1 \le r_2 \le 1/2$, the graph $\mathrm{RAG}^*_1(n,[r_1,r_2])$ joins $u \ne v$ exactly when $r_1 \le d(X_u,X_v) \le r_2$.
\end{definition}

Taking $r_1=0$ recovers the one-dimensional random geometric graph. When $r_1>0$, vertices at distance less than $r_1$ are non-adjacent. \citet{gbm2023} show that $\mathrm{RAG}^*_1(n,[r_1,r_2])$ with $r_1=b\log n/n$ and $r_2=a\log n/n$ is connected with high probability if $a>1$ and $a-b>1/2$, and disconnected with high probability if $a<1$ or $a-b<1/2$. The GBM extends the RGG by introducing community structure. Each community induces a random geometric graph, while connections between communities are governed by a smaller radius. Its formal definition is given as follows.

\begin{definition}[Geometric block model (GBM)]
Let $n$ be even, $V = V_1 \sqcup V_2$ with $|V_1| = |V_2| = n/2$. Draw $X_1,\dots,X_n$ independently and uniformly on the circle of circumference $1$, and write $d$ for geodesic distance. Fix $r_s > r_d > 0$ and give each pair $u \ne v$ the radius
\begin{align*}
 r(u,v) = \begin{cases} r_s, & \text{when $u,v\in V_1$ or $u,v\in V_2$},
 \\ r_d, & \text{when $u\in V_1,v\in V_2$ or $u\in V_2,v\in V_1$}.\end{cases}
\end{align*}
Then $\mathrm{GBM}_1(r_s,r_d)$ is the graph on $V$ in which $u$ and $v$ are adjacent if and only if $d(X_u,X_v) \le r(u,v)$.
\end{definition}

Throughout, we take $r_s=a\log n/n$ and $r_d=b\log n/n$ for fixed $a>b>0$. A pair $(u,v)$ is called a \emph{same-community pair} if $u$ and $v$ belong to the same community and a \emph{cross-community pair} otherwise. A pair is \emph{adjacent} if it forms an edge and \emph{non-adjacent} otherwise. Let $N(u)$ denote the neighborhood of $u$. We define the common neighborhood of $(u,v)$ as $W(u,v)=N(u)\cap N(v)$ and its common-neighbor count as $C(u,v)=|W(u,v)|$. We use the scaled separation $\xi=d(X_u,X_v)n/\log n$, so adjacency corresponds to $\xi\le a$ within a community and $\xi\le b$ across communities. For local geometric calculations, we unwrap the relevant arc and let $\tau(z)$ denote the coordinate of vertex $z$ in units of $\log n/n$. For a fixed pair $(u,v)$, we choose the origin and orientation so that $\tau(u)=0$ and $\tau(v)=\xi>0$. For a nonempty vertex set $S$, define $\tau(S)=\{\tau(z):z\in S\}$, with minimum and maximum coordinates $\min\tau(S)$ and $\max\tau(S)$, respectively.

For an edge $(u,v)$, $C(u,v)$ is exactly the number of triangles containing that edge \citep{gbm2018,gbm2023}. To understand when this count can distinguish same-community from cross-community pairs, we first describe its distribution conditional on the scaled separation $\xi$ in \Cref{lem:profiles}. Since $\xi$ is unobserved, the comparison must account for all possible separations.

\begin{proposition}[Count profiles]\label[proposition]{lem:profiles}
Condition on the positions $X_u,X_v$. $C(u,v)$ is a sum of two independent binomials of total mean $c_s(\xi)\log n (1+o(1))$ for a same-community pair and $c_d(\xi)\log n (1+o(1))$ for a cross-community pair, where
\begin{align*}
c_s(\xi) = \tfrac12(2a-\xi)^+ + \tfrac12(2b-\xi)^+,
\quad
c_d(\xi) = \min\{(a+b-\xi)^+, 2b\},
\end{align*}
or explicitly,
\begin{align*}
c_s(\xi) = \begin{cases}
a+b-\xi, & \xi \le 2b,\\
a-\xi/2, & 2b < \xi \le 2a,\\
0, & \xi > 2a,
\end{cases}
\quad
c_d(\xi) = \begin{cases}
2b, & \xi \le a-b,\\
a+b-\xi, & a-b < \xi \le a+b,\\
0, & \xi > a+b.
\end{cases}
\end{align*}
\end{proposition}

\begin{proof}
See \Cref{sec:profiles-proof}.
\end{proof}

\begin{figure}[!htb]
\centering
\begingroup
\definecolor{gbmSameLens}{RGB}{53,108,155}
\definecolor{gbmCrossLens}{RGB}{180,80,47}
\resizebox{0.98\linewidth}{!}{%
\begin{tikzpicture}[font=\scriptsize,line cap=round,line join=round,
 gbmUArc/.style={black!65,line width=0.75pt},
 gbmVArc/.style={black!65,line width=0.75pt,dash pattern=on 3pt off 2pt},
 gbmLensGuide/.style={black!25,densely dotted,line width=0.5pt}]
 \path[use as bounding box] (-0.15,-1.8) rectangle (15.1,3.85);
 % Compact overview preserves the circular model and its local unwrapping.
 \node[align=center,text=black!70] at (2.0,3.15) {Circle, length $1$};
 \begin{scope}[shift={(4.1,3.1)}]
  \draw[black!25,line width=0.6pt] (0,0) circle[radius=0.45cm];
  \draw[gbmUArc] (40:0.55) arc[start angle=40,end angle=180,radius=0.55cm];
  \draw[gbmVArc] (0:0.67) arc[start angle=0,end angle=140,radius=0.67cm];
  \draw[gbmSameLens!70,line width=2.2pt] (40:0.61) arc[start angle=40,end angle=140,radius=0.61cm];
  \draw[black!80,line width=1pt] (70:0.45) arc[start angle=70,end angle=110,radius=0.45cm];
  \fill[black!80] (110:0.45) circle[radius=1.5pt];
  \fill[black!80] (70:0.45) circle[radius=1.5pt];
  \node at (126:0.28) {$u$};
  \node at (54:0.28) {$v$};
 \end{scope}
 \draw[->,black!55,line width=0.75pt] (5.3,3.15) -- (7.1,3.15) node[midway,above=3pt] {unwrap local arcs};
 \fill[gbmSameLens!14] (9.0,3.08) rectangle (10.5,3.52);
 \draw[gbmUArc] (8.1,3.45) -- (10.5,3.45);
 \draw[gbmVArc] (9.0,3.2) -- (11.4,3.2);
 \draw[gbmSameLens,line width=2.2pt] (9.0,3.325) -- (10.5,3.325);
 \draw[gbmLensGuide] (9.3,2.8) -- (9.3,3.55) (10.2,2.8) -- (10.2,3.55);
 \fill[black!80] (9.3,2.8) circle[radius=1.5pt];
 \fill[black!80] (10.2,2.8) circle[radius=1.5pt];
 \node[anchor=north east,inner sep=1pt] at (9.3,2.75) {$u\ (0)$};
 \node[anchor=north west,inner sep=1pt] at (10.2,2.75) {$v\ (\xi)$};
 \node[text=black!65,anchor=west] at (11.7,3.3) {local intervals};
 \node[font=\small] at (3.65,2.2) {Same-community pairs};
 \node[font=\small] at (11.25,2.2) {Cross-community pairs};
 \draw[black!12,line width=0.5pt] (7.3,1.85) -- (7.3,-1.15);
 % All four panels use a=2.2, b=0.8 and the same spatial scale.
 \foreach \gbmLensPanel/\gbmLensX/\gbmLensY/\gbmLensXi in {1/1.2/0/0.8,2/5.0/0/2.2,3/8.8/0/0.8,4/12.6/0/2.0}{
  \begin{scope}[shift={(\gbmLensX,\gbmLensY)},x=0.4cm]
   \ifnum\gbmLensPanel<3
    \def\gbmLensColor{gbmSameLens}
    \def\gbmLensUOne{2.2}\def\gbmLensVOne{2.2}
    \def\gbmLensUTwo{0.8}\def\gbmLensVTwo{0.8}
   \else
    \def\gbmLensColor{gbmCrossLens}
    \def\gbmLensUOne{2.2}\def\gbmLensVOne{0.8}
    \def\gbmLensUTwo{0.8}\def\gbmLensVTwo{2.2}
   \fi
   \ifcase\gbmLensPanel\relax\or
    \def\gbmLensHeading{\textbf{(a1)}}
    \def\gbmLensRange{$0\le\xi\le2b$}
    \def\gbmLensLengthOne{$2a-\xi$}\def\gbmLensLengthTwo{$2b-\xi$}
    \def\gbmLensProfile{$c_s=a+b-\xi$}
   \or
    \def\gbmLensHeading{\textbf{(a2)}}
    \def\gbmLensRange{$2b<\xi\le2a$}
    \def\gbmLensLengthOne{$2a-\xi$}\def\gbmLensLengthTwo{empty}
    \def\gbmLensProfile{$c_s=a-\xi/2$}
   \or
    \def\gbmLensHeading{\textbf{(b1)}}
    \def\gbmLensRange{$0\le\xi\le a-b$}
    \def\gbmLensLengthOne{$2b$}\def\gbmLensLengthTwo{$2b$}
    \def\gbmLensProfile{$c_d=2b$}
   \or
    \def\gbmLensHeading{\textbf{(b2)}}
    \def\gbmLensRange{$a-b<\xi\le a+b$}
    \def\gbmLensLengthOne{$a+b-\xi$}\def\gbmLensLengthTwo{$a+b-\xi$}
    \def\gbmLensProfile{$c_d=a+b-\xi$}
   \fi
   \node at (1.1,1.85) {\gbmLensHeading};
   \node[text=black!65] at (1.1,1.5) {\gbmLensRange};
   % A row shows the two neighborhoods and their intersection in V_j.
   \foreach \gbmLensRow/\gbmLensRowY/\gbmLensRU/\gbmLensRV in {1/0.85/\gbmLensUOne/\gbmLensVOne,2/0.0/\gbmLensUTwo/\gbmLensVTwo}{
    \pgfmathsetmacro{\gbmLensLeft}{max(-\gbmLensRU,\gbmLensXi-\gbmLensRV)}
    \pgfmathsetmacro{\gbmLensRight}{min(\gbmLensRU,\gbmLensXi+\gbmLensRV)}
    \node[anchor=east,text=black!70] at (-2.4,{\gbmLensRowY-0.1}) {$V_{\gbmLensRow}$};
    \ifdim\gbmLensRight pt>\gbmLensLeft pt
     \fill[\gbmLensColor!14] (\gbmLensLeft,{\gbmLensRowY-0.3}) rectangle (\gbmLensRight,{\gbmLensRowY+0.1});
     \draw[\gbmLensColor,line width=2.2pt] (\gbmLensLeft,{\gbmLensRowY-0.1}) -- (\gbmLensRight,{\gbmLensRowY-0.1});
    \fi
    \draw[gbmUArc] (-\gbmLensRU,\gbmLensRowY) -- (\gbmLensRU,\gbmLensRowY);
    \draw[gbmVArc] ({\gbmLensXi-\gbmLensRV},{\gbmLensRowY-0.2}) -- ({\gbmLensXi+\gbmLensRV},{\gbmLensRowY-0.2});
    \foreach \gbmLensEnd in {-1,1}{
     \draw[black!65,line width=0.6pt] ({\gbmLensEnd*\gbmLensRU},{\gbmLensRowY-0.04}) -- ({\gbmLensEnd*\gbmLensRU},{\gbmLensRowY+0.04});
     \draw[black!65,line width=0.6pt] ({\gbmLensXi+\gbmLensEnd*\gbmLensRV},{\gbmLensRowY-0.24}) -- ({\gbmLensXi+\gbmLensEnd*\gbmLensRV},{\gbmLensRowY-0.16});
    }
    \node[text=\gbmLensColor] at (1.1,{\gbmLensRowY+0.3}) {\ifnum\gbmLensRow=1 \gbmLensLengthOne\else \gbmLensLengthTwo\fi};
   }
   % Endpoint locations are separate from the candidate-neighborhood rows.
   \draw[->,black!30,line width=0.5pt] (-2.2,-0.45) -- (4.6,-0.45) node[right] {$\tau$};
   \draw[gbmLensGuide] (0,-0.45) -- (0,1.0) (\gbmLensXi,-0.45) -- (\gbmLensXi,1.0);
   \fill[black!80] (0,-0.45) circle[radius=1.7pt];
   \fill[black!80] (\gbmLensXi,-0.45) circle[radius=1.7pt];
   \node[anchor=north east,inner sep=2pt] at (0,-0.5) {$u$};
   \node[anchor=north west,inner sep=2pt] at (\gbmLensXi,-0.5) {$v$};
   \node[text=\gbmLensColor] at (1.1,-1.0) {\gbmLensProfile};
  \end{scope}
 }
 % One legend below all panels.
 \draw[gbmUArc] (1.55,-1.55) -- (2.15,-1.55);
 \node[anchor=west] at (2.3,-1.55) {neighborhood of $u$};
 \draw[gbmVArc] (5.65,-1.55) -- (6.25,-1.55);
 \node[anchor=west] at (6.4,-1.55) {neighborhood of $v$};
 \fill[gbmSameLens!14] (9.8,-1.65) rectangle (10.4,-1.45);
 \draw[gbmSameLens,line width=2.2pt] (9.8,-1.55) -- (10.4,-1.55);
 \node[anchor=west] at (10.55,-1.55) {common-neighbor overlap};
\end{tikzpicture}%
}
\endgroup
\caption{Illustration of the four cases of $c_s(\xi)$ and $c_d(\xi)$ in \Cref{lem:profiles}. Local arcs on the circle are unwrapped into intervals; colored segments mark their overlaps.}
\label{fig:lens}
\end{figure}
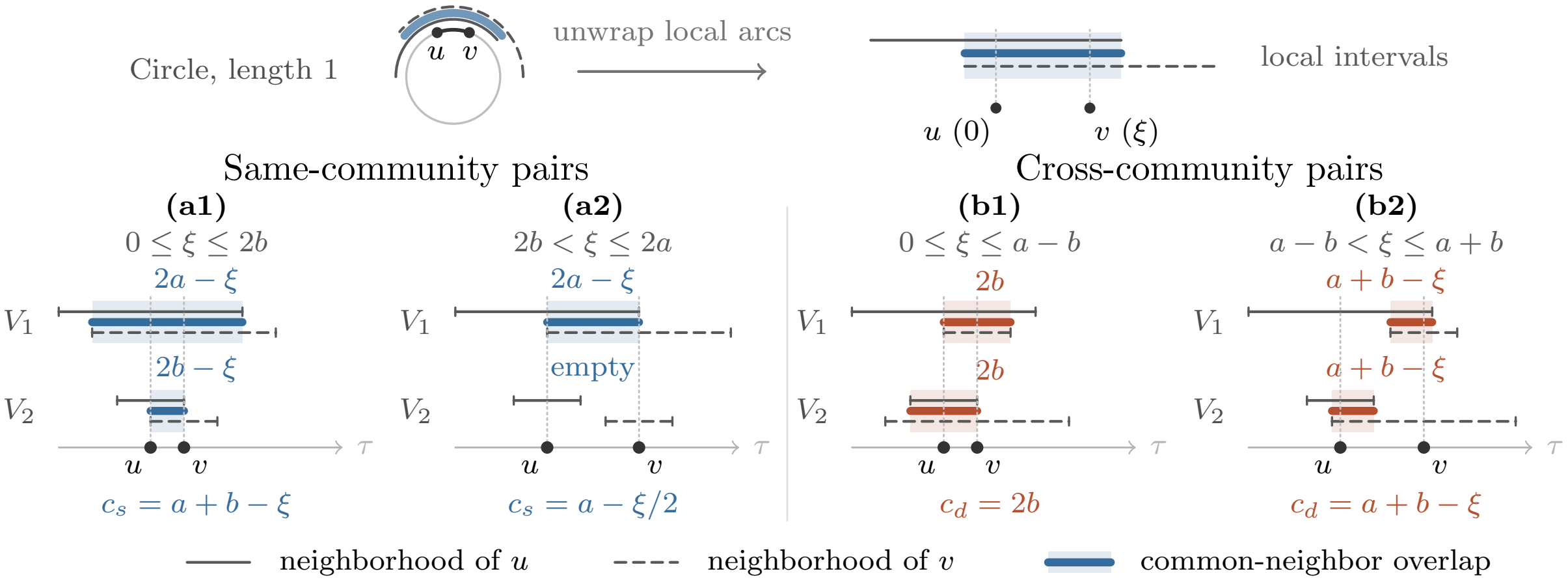

\subsection{Limits of count-based deletion}\label{sec:deletion}

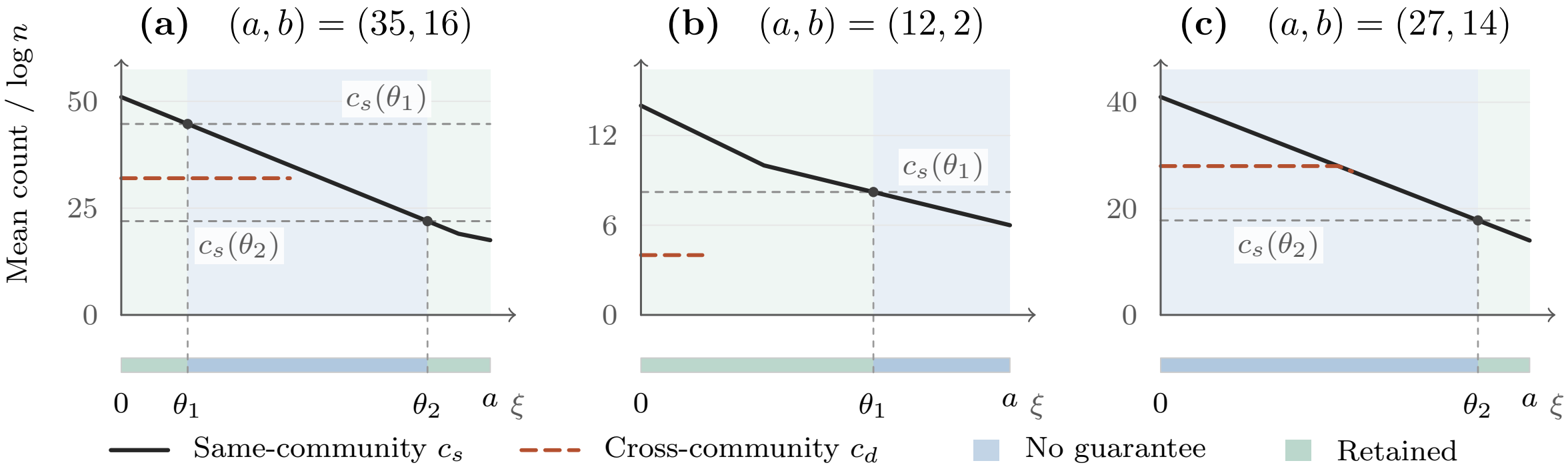
\begin{figure}[htbp]
\centering
\begingroup
\definecolor{gbmBand}{RGB}{80,132,184}
\definecolor{gbmKeep}{RGB}{61,142,108}
\definecolor{gbmCross}{RGB}{180,80,47}
\resizebox{0.94\linewidth}{!}{%
\begin{tikzpicture}[font=\scriptsize,line cap=round,line join=round]
 \path[use as bounding box] (-0.4,-1.6) rectangle (14.65,3.05);
 % One legend for all panels; line styles also distinguish the profiles in print.
 \draw[black!85,line width=1.15pt] (0.7,-1.3) -- (1.25,-1.3);
 \node[anchor=west] at (1.36,-1.3) {Same-community $c_s$};
 \draw[gbmCross,line width=1.05pt,dash pattern=on 4pt off 2.5pt] (4.65,-1.3) -- (5.2,-1.3);
 \node[anchor=west] at (5.31,-1.3) {Cross-community $c_d$};
 \fill[gbmBand!35] (9.0,-1.4) rectangle (9.25,-1.2);
 \node[anchor=west] at (9.36,-1.3) {No guarantee};
 \fill[gbmKeep!35] (12.0,-1.4) rectangle (12.25,-1.2);
 \node[anchor=west] at (12.36,-1.3) {Retained};
 \node[rotate=90] at (-0.18,1.55) {Mean count / $\log n$};
 % Threshold positions are schematic. The profiles use the displayed (a,b).
 \foreach \gbmFigPanel/\gbmFigA/\gbmFigB/\gbmFigYMax/\gbmFigLeft/\gbmFigRight/\gbmFigTickStep/\gbmFigOffset in {
 a/35/16/56/6.3/29.05/25/0.8,
 b/12/2/16/7.56/12/6/5.8,
 c/27/14/45/0/23.22/20/10.8}{
  \begin{scope}[shift={(\gbmFigOffset,0)},x=3.55cm,y=2.3cm]
   \pgfmathsetmacro{\gbmFigBandLeft}{max(0,min(1,\gbmFigLeft/\gbmFigA))}
   \pgfmathsetmacro{\gbmFigBandRight}{max(0,min(1,\gbmFigRight/\gbmFigA))}
   \node[font=\small] at (0.5,1.21) {\textbf{(\gbmFigPanel)}\quad $(a,b)=(\gbmFigA,\gbmFigB)$};
   \fill[gbmKeep!8] (0,0) rectangle (1,1.025);
   \fill[gbmBand!13] (\gbmFigBandLeft,0) rectangle (\gbmFigBandRight,1.025);
   \foreach \gbmFigTickIndex in {0,1,2}{
    \pgfmathsetmacro{\gbmFigTickValue}{\gbmFigTickIndex*\gbmFigTickStep}
    \draw[black!10,line width=0.35pt] (0,{\gbmFigTickValue/\gbmFigYMax}) -- (1,{\gbmFigTickValue/\gbmFigYMax});
    \node[anchor=east,text=black!65] at (-0.025,{\gbmFigTickValue/\gbmFigYMax}) {\pgfmathprintnumber{\gbmFigTickValue}};
   }
   \pgfmathsetmacro{\gbmFigUpper}{max(\gbmFigA-\gbmFigLeft/2,\gbmFigA+\gbmFigB-\gbmFigLeft)}
   \pgfmathsetmacro{\gbmFigLower}{max(\gbmFigA-\gbmFigRight/2,\gbmFigA+\gbmFigB-\gbmFigRight)}
   \ifdim\gbmFigLeft pt>0pt
    \draw[black!45,dash pattern=on 2pt off 2pt,line width=0.55pt] (0,{\gbmFigUpper/\gbmFigYMax}) -- (1,{\gbmFigUpper/\gbmFigYMax});
    \pgfmathsetmacro{\gbmFigLabelX}{max(0.72,\gbmFigBandLeft+0.19)}
    \node[anchor=south,text=black!65,fill=white,fill opacity=0.85,text opacity=1,inner sep=1pt] at (\gbmFigLabelX,{\gbmFigUpper/\gbmFigYMax+0.025}) {$c_s(\theta_1)$};
   \fi
   \ifdim\gbmFigRight pt<\gbmFigA pt
    \draw[black!45,dash pattern=on 2pt off 2pt,line width=0.55pt] (0,{\gbmFigLower/\gbmFigYMax}) -- (1,{\gbmFigLower/\gbmFigYMax});
    \node[anchor=north,text=black!65,fill=white,fill opacity=0.85,text opacity=1,inner sep=1pt] at (0.32,{\gbmFigLower/\gbmFigYMax-0.025}) {$c_s(\theta_2)$};
   \fi
   % Mean profiles on the observed-edge ranges.
   \draw[black!85,line width=1.15pt] (0,{(\gbmFigA+\gbmFigB)/\gbmFigYMax}) -- ({min(2*\gbmFigB,\gbmFigA)/\gbmFigA},{(\gbmFigA+\gbmFigB-min(2*\gbmFigB,\gbmFigA))/\gbmFigYMax}) -- (1,{max(\gbmFigA/2,\gbmFigB)/\gbmFigYMax});
   \draw[gbmCross,line width=1.05pt,dash pattern=on 4pt off 2.5pt] (0,{2*\gbmFigB/\gbmFigYMax}) -- ({min(\gbmFigB,\gbmFigA-\gbmFigB)/\gbmFigA},{2*\gbmFigB/\gbmFigYMax}) -- ({\gbmFigB/\gbmFigA},{min(\gbmFigA,2*\gbmFigB)/\gbmFigYMax});
   % A separate strip shows the corresponding intervals of separation.
   \fill[gbmKeep!35] (0,-0.24) rectangle (1,-0.18);
   \fill[gbmBand!45] (\gbmFigBandLeft,-0.24) rectangle (\gbmFigBandRight,-0.18);
   \draw[black!20,line width=0.35pt] (0,-0.24) rectangle (1,-0.18);
   \ifdim\gbmFigLeft pt>0pt
    \ifdim\gbmFigLeft pt<\gbmFigA pt
     \draw[black!40,dash pattern=on 1.5pt off 2pt,line width=0.5pt] ({\gbmFigLeft/\gbmFigA},-0.24) -- ({\gbmFigLeft/\gbmFigA},{\gbmFigUpper/\gbmFigYMax});
     \fill[black!75] ({\gbmFigLeft/\gbmFigA},{\gbmFigUpper/\gbmFigYMax}) circle[radius=1.4pt];
     \node[anchor=north] at ({\gbmFigLeft/\gbmFigA},-0.27) {$\theta_1$};
    \fi
   \fi
   \ifdim\gbmFigRight pt<\gbmFigA pt
    \draw[black!40,dash pattern=on 1.5pt off 2pt,line width=0.5pt] ({\gbmFigRight/\gbmFigA},-0.24) -- ({\gbmFigRight/\gbmFigA},{\gbmFigLower/\gbmFigYMax});
    \fill[black!75] ({\gbmFigRight/\gbmFigA},{\gbmFigLower/\gbmFigYMax}) circle[radius=1.4pt];
    \pgfmathsetmacro{\gbmFigEndGap}{1-\gbmFigRight/\gbmFigA}
    \ifdim\gbmFigEndGap pt<0.09pt
     \node[anchor=north east,inner xsep=0pt] at ({\gbmFigRight/\gbmFigA},-0.27) {$\theta_2$};
    \else
     \node[anchor=north] at ({\gbmFigRight/\gbmFigA},-0.27) {$\theta_2$};
    \fi
   \fi
   \draw[->,black!65,line width=0.55pt] (0,0) -- (1.07,0);
   \draw[->,black!65,line width=0.55pt] (0,0) -- (0,1.07);
   \node[anchor=north] at (0,-0.27) {$0$};
   \node[anchor=north] at (1,-0.27) {$a$};
   \node[anchor=north,text=black!65] at (1.075,-0.27) {$\xi$};
  \end{scope}
 }
\end{tikzpicture}%
}
\endgroup
\caption{Count profiles and deletion bands for three parameter settings. Blue marks the deletion band; green marks the separation intervals outside it.}
\label{fig:band}
\end{figure}

By \Cref{lem:profiles}, the cross-community mean coefficient equals $2b$ for $\xi\le a-b$, while the same-community mean coefficients range over $[\max\{a/2,b\},a+b]$. Since $c_s$ decreases with separation $\xi$, the separations whose mean counts fall inside the deletion window form an interval. We call this interval the \emph{deletion band}, shown in blue in \Cref{fig:band}.

Let $\theta_1$ and $\theta_2$ denote the separations at which $c_s(\xi)\log n$ reaches the upper and lower endpoints of the deletion window, respectively, whenever they exist. The green regions in \Cref{fig:band} show the separations outside the deletion band. In (a), both intervals $[0,\theta_1]$ and $(\theta_2,a]$ lie outside the deletion band. In (b), only $[0,\theta_1]$ remains, and in (c), only $(\theta_2,a]$ remains. This result is discussed and formalized in \Cref{lem:delete}.

\subsection{A deterministic structural test}

An easily overlooked source of community information is the common neighborhood of a non-adjacent pair. Even at separation $a<\xi<2a$, where $u$ and $v$ are non-adjacent, they can still have common neighbors. For instance, when $a+b\le\xi<2a$, a cross-community pair has no common neighbors almost surely since $c_d(\xi)=0$, whereas a same-community pair has a positive mean count coefficient $c_s(\xi)=a-\xi/2>0$. We therefore propose a second stage that adds edges between selected non-adjacent vertices. The repaired graph can thus be \emph{denser} within communities than the observed graph.

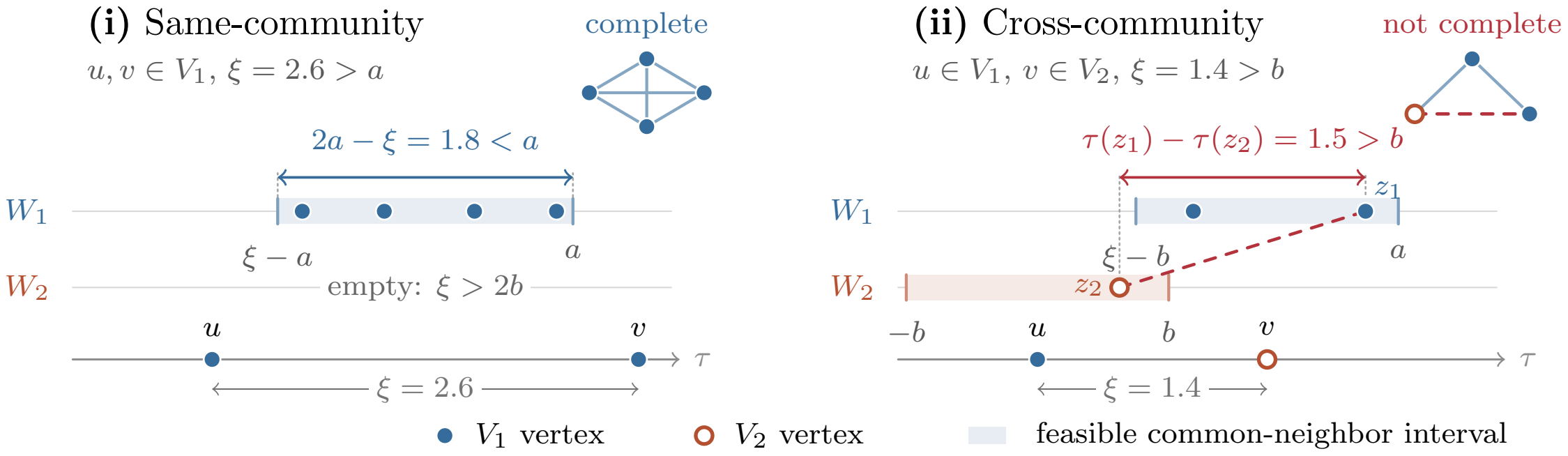
\begin{figure}[!htbp]
\centering
\begingroup
\definecolor{gbmOwn}{RGB}{53,108,155}
\definecolor{gbmOther}{RGB}{180,80,47}
\definecolor{gbmMissing}{RGB}{180,50,60}
\resizebox{0.90\linewidth}{!}{%
\begin{tikzpicture}[font=\scriptsize,line cap=round,line join=round,y=0.8cm,
 gbmOne/.style={circle,fill=gbmOwn,draw=white,line width=0.5pt,inner sep=0pt,minimum size=4.5pt},
 gbmTwo/.style={circle,fill=white,draw=gbmOther,line width=1pt,inner sep=0pt,minimum size=4.5pt},
 gbmGuide/.style={black!35,densely dotted,line width=0.5pt}]
 \path[use as bounding box] (-1.0,-1.15) rectangle (13.8,4.25);
 \foreach \gbmSide/\gbmShift in {1/0.9,2/8.7}{
  \begin{scope}[shift={(\gbmShift,0)},x=1.55cm]
   \node[font=\small,anchor=west] at (-0.85,3.95) {\ifnum\gbmSide=1 \textbf{(i)} Same-community\else \textbf{(ii)} Cross-community\fi};
   \node[text=black!65,anchor=west] at (-0.85,3.4) {\ifnum\gbmSide=1 $u,v\in V_1$, $\xi=2.6>a$\else $u\in V_1$, $v\in V_2$, $\xi=1.4>b$\fi};
   % Common-neighbor locations are shown separately for the two communities.
   \draw[black!15] (-0.85,1.75) -- (2.8,1.75);
   \draw[black!15] (-0.85,0.85) -- (2.8,0.85);
   \node[anchor=east,text=gbmOwn] at (-0.9,1.75) {$W_1$};
   \node[anchor=east,text=gbmOther] at (-0.9,0.85) {$W_2$};
   \ifnum\gbmSide=1
    \fill[gbmOwn!12] (0.4,1.6) rectangle (2.2,1.9);
    \draw[gbmOwn!65,line width=0.8pt] (0.4,1.6) -- (0.4,1.9) (2.2,1.6) -- (2.2,1.9);
    \foreach \gbmPoint in {0.55,1.05,1.6,2.1}{\node[gbmOne] at (\gbmPoint,1.75) {};}
    \node[anchor=north,text=black!65] at (0.4,1.52) {$\xi-a$};
    \node[anchor=north,text=black!65] at (2.2,1.52) {$a$};
    \draw[gbmGuide] (0.4,1.92) -- (0.4,2.2) (2.2,1.92) -- (2.2,2.2);
    \draw[<->,gbmOwn,line width=0.7pt] (0.4,2.15) -- (2.2,2.15) node[midway,above=2pt] {$2a-\xi=1.8<a$};
    \node[text=black!60,fill=white,inner sep=2pt] at (1.3,0.85) {empty: $\xi>2b$};
   \else
    \fill[gbmOwn!12] (0.6,1.6) rectangle (2.2,1.9);
    \fill[gbmOther!12] (-0.8,0.7) rectangle (0.8,1.0);
    \draw[gbmOwn!65,line width=0.8pt] (0.6,1.6) -- (0.6,1.9) (2.2,1.6) -- (2.2,1.9);
    \draw[gbmOther!65,line width=0.8pt] (-0.8,0.7) -- (-0.8,1.0) (0.8,0.7) -- (0.8,1.0);
    \node[anchor=north,text=black!65] at (0.6,1.52) {$\xi-b$};
    \node[anchor=north,text=black!65] at (2.2,1.52) {$a$};
    \node[anchor=north,text=black!65] at (-0.8,0.62) {$-b$};
    \node[anchor=north,text=black!65] at (0.8,0.62) {$b$};
    \draw[gbmMissing,dashed,line width=0.85pt] (0.5,0.85) -- (2.0,1.75);
    \node[gbmOne] at (0.95,1.75) {};
    \node[gbmOne] at (2.0,1.75) {};
    \node[gbmTwo] at (0.5,0.85) {};
    \node[anchor=south west,text=gbmOwn,inner sep=2pt] at (2.0,1.8) {$z_1$};
    \node[anchor=east,text=gbmOther,inner sep=4pt] at (0.5,0.85) {$z_2$};
    \draw[gbmGuide] (0.5,1.02) -- (0.5,2.2) (2.0,1.95) -- (2.0,2.2);
    \draw[<->,gbmMissing,line width=0.7pt] (0.5,2.15) -- (2.0,2.15) node[midway,above=2pt] {$\tau(z_1)-\tau(z_2)=1.5>b$};
   \fi
   % The queried pair is on its own coordinate axis, outside W.
   \draw[->,black!45,line width=0.55pt] (-0.85,0) -- (2.85,0) node[right] {$\tau$};
   \node[gbmOne,label={[text=black]above:{$u$}}] at (0,0) {};
   \ifnum\gbmSide=1
    \node[gbmOne,label={[text=black]above:{$v$}}] at (2.6,0) {};
    \draw[<->,black!55] (0,-0.35) -- (2.6,-0.35) node[midway,fill=white,inner sep=2pt] {$\xi=2.6$};
   \else
    \node[gbmTwo,label={[text=black]above:{$v$}}] at (1.4,0) {};
    \draw[<->,black!55] (0,-0.35) -- (1.4,-0.35) node[midway,fill=white,inner sep=2pt] {$\xi=1.4$};
   \fi
   % The induced graph is a compact inset beside the panel heading.
   \ifnum\gbmSide=1
    \node[text=gbmOwn] at (2.65,3.95) {complete};
    \foreach \gbmName/\gbmX/\gbmY in {p/2.3/3.15,q/2.65/3.55,r/3.0/3.15,s/2.65/2.75}{\coordinate (\gbmName) at (\gbmX,\gbmY);}
    \foreach \gbmFrom/\gbmTo in {p/q,p/r,p/s,q/r,q/s,r/s}{\draw[gbmOwn!60,line width=0.8pt] (\gbmFrom) -- (\gbmTo);}
    \foreach \gbmName in {p,q,r,s}{\node[gbmOne] at (\gbmName) {};}
   \else
    \node[text=gbmMissing] at (2.65,3.95) {not complete};
    \draw[gbmOwn!60,line width=0.8pt] (2.3,2.9) -- (2.65,3.55) -- (3.0,2.9);
    \draw[gbmMissing,dashed,line width=0.9pt] (2.3,2.9) -- (3.0,2.9);
    \node[gbmTwo] at (2.3,2.9) {};
    \node[gbmOne] at (2.65,3.55) {};
    \node[gbmOne] at (3.0,2.9) {};
   \fi
  \end{scope}
 }
 % Shared legend, below both panels.
 \node[gbmOne] at (3.1,-0.9) {};
 \node[anchor=west] at (3.25,-0.9) {$V_1$ vertex};
 \node[gbmTwo] at (5.55,-0.9) {};
 \node[anchor=west] at (5.7,-0.9) {$V_2$ vertex};
 \fill[gbmOwn!12] (8.05,-1.0) rectangle (8.4,-0.8);
 \node[anchor=west] at (8.55,-0.9) {feasible common-neighbor interval};
\end{tikzpicture}%
}
\endgroup
\caption{The completeness dichotomy in \Cref{lem:complete}, with $(a,b)=(2.2,0.8)$. The upper-right insets show the graphs induced by $W$. In (i), $W$ is complete; in (ii), the extreme cross-community pair is more than $b$ apart, so its edge is missing.}
\label{fig:complete}
\end{figure}

Since $\xi$ is unobserved, we use both the number of common neighbors and the edges among them to decide which pairs to join. \Cref{lem:complete} describes when the common neighborhood of a non-adjacent pair with separation $\xi\le 2a$ forms a clique. \Cref{fig:complete} illustrates a same-community pair whose common neighbors form a clique and a cross-community pair with a missing edge between two common neighbors.

\begin{proposition}[Completeness dichotomy]\label[proposition]{lem:complete}
Let $u,v$ be non-adjacent at scaled separation $\xi\le 2a$.
\begin{enumerate}
\item[(i)] If $u,v$ lie in the same community then $W$ induces a complete subgraph, deterministically.
\item[(ii)] If $u\in V_1, v\in V_2$, write $W_1 = W\cap V_1$ and $W_2 = W\cap V_2$. If $W_1$ or $W_2$ is empty then $W$ induces a complete subgraph; otherwise $W$ induces a complete subgraph if and only if $\max\tau(W_1) - \min\tau(W_2) \le b$.
\end{enumerate}
\end{proposition}

\begin{proof}
See \Cref{sec:complete-proof}.
\end{proof}

\subsection{The algorithm}
\Cref{alg:main} \emph{deletes} each edge $(u,v)$ whose common-neighbor count lies in $[T_-\log n,T_+\log n)$. It \emph{adds} an edge between non-adjacent vertices $u$ and $v$ if $C(u,v)\ge\mu\log n$ and $W(u,v)$ induces a complete subgraph. Both stages evaluate these conditions on the original graph $G$, so deletions do not affect which edges are added. \Cref{sec:analysis} explains how we choose the thresholds. 

\begin{algorithm}[htbp]
\caption{Repair and split}\label{alg:main}
\DontPrintSemicolon
\KwIn{adjacency $A$ of $G=(V,E)$, model parameters $a,b$, addition threshold $\mu>0$ and margin $\delta>0$}
\KwOut{a partition of $V$ into connected components}
Compute $T_-$ and $T_+$ from $a,b,\delta$ by \eqref{eq:T-+}\;
\ForEach{$(u,v) \in E$}{
  \lIf{$T_-\log n \le C(u,v) < T_+\log n$}{remove $(u,v)$}}
\ForEach{$(u,v) \notin E$ with $C(u,v) \ge \mu \log n$}{
  \lIf{$W(u,v)$ induces a complete subgraph of $A$}{insert $(u,v)$}
}
\Return the connected components of the repaired graph\;
\end{algorithm}

\section{Sufficient conditions for exact recovery}\label{sec:analysis}

We first introduce the probability estimates and notation used throughout the analysis. We then analyze the deletion and addition stages separately, establishing conditions under which no cross-community edges remain and each community is connected through either retained or added edges. Combining these results, we derive sufficient conditions for exact recovery by \Cref{alg:main}.

\subsection{Probability estimates and notation}\label{sec:rates}

Consider a vertex $z$ other than $u,v$. By \Cref{lem:profiles}, $z$ is a common neighbor of $u$ and $v$ when it lies in the corresponding feasible arc with scaled length $\lambda(\xi)$ and $p = \Pr[z \in W(u,v)] = \frac{\lambda\log n}{n}$. Let $N$ be the number of vertices of the community containing $z$ and $N\approx n/2$. Thus, the number of common neighbors contributed by this community is distributed as $\operatorname{Bin}(N,p)$, with mean $Np=\frac{\lambda\log n}{2}(1+O(1/n))$. 

For fixed $\lambda>0$, as $n\to\infty$ we have $p\to0$ while $Np=\Theta(\log n)$. Thus, the binomial counts are in a sparse regime in which their large-deviation behavior is asymptotically governed by the corresponding Poisson rate function. Specifically, for a threshold $\mu$, define $\Idiv{\mu}{m}=\mu\ln\frac{\mu}{m}-\mu+m$, which is the Kullback--Leibler (KL) divergence between $\operatorname{Poisson}(\mu)$ and $\operatorname{Poisson}(m)$. For a sum of $n-2$ independent indicators with mean $m\log n$, the binomial Chernoff comparison below has exponent $(n-2) D\bigl(\tfrac{\mu\log n}{n-2}\big\|\tfrac{m\log n}{n-2}\bigr)$, where $D(a\|b)=a\log\frac{a}{b}+(1-a)\log\frac{1-a}{1-b}$ is the KL divergence between $\operatorname{Bernoulli}(a)$ and $\operatorname{Bernoulli}(b)$. Moreover, the binomial exponent admits the expansion
\begin{align}\label{eq:expansion_exp}
(n-2)\cdot D\left(\tfrac{\mu\log n}{n-2} \Big\| \tfrac{m\log n}{n-2}\right) = \log n\Idiv{\mu}{m} + \frac{(\mu-m)^2(\log n)^2}{2n} + O \left(\tfrac{(\log n)^3}{n^2}\right),
\end{align}
which leads to the following upper bounds of the probabilities.

\begin{proposition}[Count tails]\label[proposition]{prop:tails}
Let $C$ be a sum of $n-2$ independent indicators and let $\mu,m>0$ be fixed. For all sufficiently large $n$, the following bounds hold.
\begin{enumerate}
\item[(i)] If $\mathbb{E}C\le m\log n$ and $\mu>m$, then
\begin{align}
\Pr\bigl(C \ge \mu\log n\bigr) \le \exp \left(-(n-2) D \left(\tfrac{\mu\log n}{n-2} \Big\| \tfrac{m\log n}{n-2}\right)\right) = n^{-\Idiv{\mu}{m}-\delta_n}.
\end{align}
\item[(ii)] If $\mathbb{E}C\ge m\log n$ and $\mu<m$, then
\begin{align}
\Pr\bigl(C < \mu\log n\bigr) \le \exp \left(-(n-2) D \left(\tfrac{\mu\log n}{n-2} \Big\| \tfrac{m\log n}{n-2}\right)\right) = n^{-\Idiv{\mu}{m}-\delta_n}.
\end{align}
\end{enumerate}
Here $\delta_n=\frac{(\mu-m)^2\log n}{2n}+O\left(\frac{(\log n)^2}{n^2}\right)$ is the nonnegative correction term from \eqref{eq:expansion_exp}. 
\end{proposition}

\begin{proof}
See \Cref{sec:count-tails-proof}.
\end{proof}

Define the tail-rate functions
\begin{equation}\label{eq:tail-rates}
 J_+(\mu,m)=\begin{cases}\Idiv{\mu}{m}, & m<\mu,\\ 0,& m\ge\mu,\end{cases}
 \quad \text{and} \quad
 J_-(\mu,m)=\begin{cases}\Idiv{\mu}{m}, & m>\mu,\\ 0,& m\le\mu.\end{cases}
\end{equation}
Together with the trivial bound $1$, \Cref{prop:tails} gives $\Pr(C\ge\mu\log n)\le n^{-J_+(\mu,m)}$ and $\Pr(C<\mu\log n)\le n^{-J_-(\mu,m)}$ for a count $C$ with mean $m\log n$, for a sufficiently large $n$. The zero branches encode the upper-tail case $\mu\le m$ and the lower-tail case $\mu\ge m$. 

We repeatedly use the roots of $\Idiv{\mu}{m}=1$. If a single-edge failure probability is of order $n^{-I}$, the union bounds below require $I>1$ to vanish, whereas $I=1$ leaves an $O(\log n)$ factor. For fixed $m$, define the threshold roots $\mu_\pm(m)$, and for fixed $\mu$, define the mean roots $m_\pm(\mu)$, by
\begin{equation}\label{eq:rate-roots}
\begin{aligned}
    \mu_+(m)&=\min\{\mu\ge m:\Idiv{\mu}{m}=1\},
    \quad
    \mu_-(m)=\max\{\mu\le m:\Idiv{\mu}{m}=1\},\\
    m_+(\mu)&=\min\{m\ge\mu:\Idiv{\mu}{m}=1\},
    \quad
    m_-(\mu)=\max\{m\le\mu:\Idiv{\mu}{m}=1\}.
\end{aligned}
\end{equation}
Thus a count of mean $m\log n$ reaches $\mu\log n$ with probability at most $n^{-1}$ when $\mu\ge\mu_+(m)$, equivalently when $m\le m_-(\mu)$, and it stays above $\mu\log n$ with probability at least $1-n^{-1}$ when $\mu\le\mu_-(m)$, equivalently when $m\ge m_+(\mu)$. The roots $m_\pm(\mu)$ exist for every $\mu>0$, while $\mu_-(m)$ exists only when $m>1$.

\subsection{Deletion}
We next analyze the deletion stage of \Cref{alg:main}, showing that with high probability it removes cross-community edges and identifying the same-community edges in \Cref{lem:delete}. Moreover, we provide a sufficient condition for the retained edges to connect each community in \Cref{lem:delete-connectivity}. 

\begin{lemma}[Edges surviving deletion]\label[lemma]{lem:delete}
Let $a>b>0$ and $\delta>0$. Define the deletion thresholds by
\begin{align}\label{eq:T-+}
    T_-=\begin{cases}
        \mu_-\bigl(\min(a,2b)\bigr)-\delta, &\mbox{if }\min(a,2b)>1,\\
        0, &\mbox{otherwise,}
    \end{cases} \quad \text{and} \quad T_+=\mu_+(2b)+\delta.
\end{align}
Define $\theta(L)=\max\bigl\{2(a-L), a+b-L\bigr\}$ and $\theta_1=\theta\bigl(m_+(T_+)+\delta\bigr)$,
\begin{align*}
\theta_2=\begin{cases}
\theta\bigl(m_-(T_-)-\delta\bigr), & T_->0\ \text{and }\delta<m_-(T_-),\\
+\infty, & \text{otherwise}.
\end{cases}
\end{align*}
We further define $\eta_1=\min\bigl\{\Idiv{T_+}{2b},\Idiv{T_-}{\min(a,2b)}\bigr\}-1>0$ and $\eta_2=\min\Bigl\{\Idiv{T_+}{m_+(T_+)+\tfrac\delta2},\Idiv{T_-}{m_-(T_-)-\delta}\Bigr\}-1>0$. If $T_-\le0$, no count can fall below $T_-\log n$, so only the first term in the minimum for $\eta_1$ applies. If $\theta_2=+\infty$, no edge has $\xi\ge\theta_2$, so only the first term in the minimum for $\eta_2$ applies.

For all sufficiently large $n$, the deletion stage of \Cref{alg:main} satisfies both of the following properties with probability at least $1-\frac{a+2b}{2}n^{-\min(\eta_1,\eta_2)}\log n$.
\begin{enumerate}\setlength{\itemsep}{0pt}\setlength{\parskip}{0pt}
\item[(i)] Every cross-community edge is removed.
\item[(ii)] Every same-community edge with scaled separation $\xi\in\bigl([0,\theta_1]\cup[\theta_2,\infty)\bigr)\cap[0,a]$ is retained.
\end{enumerate}
\end{lemma}

\begin{proof}
See \Cref{sec:deletion-window-details}.
\end{proof}

\begin{lemma}[Connectivity after deletion]\label[lemma]{lem:delete-connectivity}
Let $a>b>0$ and $\delta>0$, and let $T_\pm$ be as in \eqref{eq:T-+}. For vertices $u,z,w,y$ in the same community at scaled positions $0,-\xi,-a+h,a-\xi-g$, respectively, index the candidate edges $uz,uw,uy$ by $1,2,3$ in that order. Define their joint Chernoff rate by
\begin{align*}
 J(\xi,g,h)=\sup_{\substack{0<t_1\le1\\t_2,t_3\ge1}}\left\{T_+\ln t_1+T_-\ln(t_2t_3)-\sum_S\lambda_S\left(\prod_{j\in S}t_j-1\right)\right\},
\end{align*}
where, for each nonempty $S\subseteq\{1,2,3\}$, $\lambda_S$ is the mean coefficient for vertices contributing to exactly the counts indexed by $S$, excluding the empty gaps $(-\xi,0)$, $(-a,-a+h)$ and $(a-\xi-g,a-\xi]$ in $u$'s community. Define
\begin{align}
 K(a,b;\delta)=\min\left\{\frac a2,\min_{\substack{0\le\xi\le a\\0\le g,h\le a-\xi}}\left[\frac{\xi+g+h}{2}+J(\xi,g,h)\right]\right\}.
 \label{eq:delete-direct}
\end{align}
If $K(a,b;\delta)>1$, then with high probability the delete stage alone leaves exactly the two planted communities as connected components.
\end{lemma}

\begin{proofsketch}
Fix $u$ at $0$. In its community, let $z=-\xi$ and $w=-a+h$ be the rightmost and leftmost vertices in $[-a,0)$. If both $uz$ and $uw$ are deleted, $u$ may still reach $z$ through the rightmost vertex $y=a-\xi-g$ in $(0,a-\xi]$. Nesting of the common-neighbor intervals gives $C(z,y)\le C(u,y)$, so $C(u,y)<T_-\log n$ preserves both edges.

The three empty gaps and a joint Chernoff bound for the counts on $uz,uw,uy$ give the exponent $(\xi+g+h)/2+J(\xi,g,h)$. The term $a/2$ covers missing or coincident candidates. For $K>1$, a union bound shows that every vertex reaches one within distance $a$ to its left with high probability. Thus every component meets a fixed arc of length $2a$, where concentration ensures that consecutive vertices connect directly or through a common neighbor. For the full proof, see \Cref{sec:delete-direct-proof}.
\end{proofsketch}

\subsection{Addition}\label{sec:connectivity-main}

In this section, we show in \Cref{lem:false} that under a sufficient condition, no cross-community edge is added with high probability. Furthermore, we provide a second sufficient condition under which, with high probability, every vertex gains a same-community neighbor in each direction around the circle (\Cref{lem:coverage}) and the added edges connect each community (\Cref{lem:merge}). \Cref{thm:main} gives two sufficient conditions for exact recovery, one based on added edges and the other on retained edges.

\begin{lemma}[False addition]\label[lemma]{lem:false}
For $\mu>0$ and $b<\xi<a+b$, let $t_0=[\min(\xi+b, 2a-\xi-b)]^+$ and $\ell=\min(2b,a+b-\xi)$. Using $J_+(\mu,0)=+\infty$, define
\begin{align*}
 \varphi(\xi)=\tfrac{t_0}{2}+J_+\bigl(\mu,(\ell-\tfrac{t_0}{2})^+\bigr), \quad \varphi_e(\xi)=\tfrac{\ell}{2}+J_+\bigl(\mu,\tfrac{\ell}{2}\bigr), \quad \Phi=\inf_\xi\min(\varphi,\varphi_e).
\end{align*}
If $\Phi(a,b,\mu) > 1$ then with high probability no cross-community pair is added.
\end{lemma}

\begin{proofsketch}
Fix a cross-community pair with $b<\xi<a+b$. In each community, potential common neighbors lie in an interval of length $\ell$. If both communities contribute, completeness forces the gaps at the two outer ends to have total length at least $t_0$ (\Cref{lem:complete}(ii)). Larger gaps are less likely and leave less room for common neighbors. Combining the gap probability with the upper tail of the count gives $\varphi$. If one interval is empty, combining its vacancy probability with the upper tail of the other count gives $\varphi_e$. For $\Phi>1$, a union bound rules out false additions with high probability. For the full proof, see \Cref{sec:false-details}.
\end{proofsketch}

\begin{lemma}[Coverage]\label[lemma]{lem:coverage}
Define $E(a,b,\mu) = \min_{g \ge 0}\Bigl[\tfrac g2 + J_-\left(\mu,c_s(a+g)\right)\Bigr]$. Then, for all sufficiently large $n$, the probability that some vertex lacks an added same-community neighbor on at least one side is at most $(2+a\log n)\allowbreak n^{1-E+6a/n}$. Consequently, if $E>1$, then with high probability the add stage joins each vertex to the nearest vertex of its community in each direction at scaled distance in $(a,2a)$. Hence every connected component within a community has consecutive gaps of scaled length at most $2a$.
\end{lemma}

\begin{proofsketch}
On each side of a vertex, common neighborhoods shrink with distance among same-community candidates in $(a,2a)$. Since completeness is automatic by \Cref{lem:complete}(i), it suffices to check the nearest candidate. At distance $a+g$, the empty gap contributes $g/2$ to the failure exponent and the lower tail of the count contributes $J_-(\mu,c_s(a+g))$. Minimizing over $g$ gives $E$, with $g=a$ covering the absence of a candidate. We sum over all vertices and both directions. For the full proof, see \Cref{sec:coverage-details}.
\end{proofsketch}

\begin{lemma}[Connectivity through added edges]\label[lemma]{lem:merge}
Assume $E>1$. Then with high probability the repaired graph induced on each community is connected.
\end{lemma}

\begin{proofsketch}
Within one community, consider only added edges. With high probability, all consecutive gaps are less than $a$ and each vertex joins its nearest candidate on each side (\Cref{lem:coverage}). If consecutive vertices $x<x^+$ lie in different components, $(x+a,x^++a]$ must contain a vertex, or they would share their nearest right candidate. The last vertex there has $x$ as its nearest left candidate, and its successor $y$ is the nearest right candidate of $x^+$. Thus another consecutive pair lies in different components, and $C(x,y)<\mu\log n$ since adding $xy$ would join them.

Iteration forces $\Theta(n/\log n)$ such low counts. After Poissonization, we trace the chain without inspecting the disjoint common-neighbor intervals, so the counts are conditionally independent. Since $E>1$ implies $c_s(a)>\mu$, each count at separation near $a$ has a polynomially small lower tail. Gap estimates place at least half the separations in this range except with exponentially small probability. Multiplying these bounds and conditioning on the original community sizes gives an $e^{-\Omega(n)}$ bound for the chain. For the full proof, see \Cref{sec:connectivity-proof}.
\end{proofsketch}

% Combining the guarantees for the delete and add stages yields the main recovery result.

\begin{theorem}\label[theorem]{thm:main}
Let $a>b>0$ and fix $\delta>0$. Suppose that at least one of the following conditions holds.
\begin{enumerate}\setlength{\itemsep}{0pt}\setlength{\parskip}{0pt}
\item[(i)] \emph{Connectivity through added edges.} For some $\mu>0$, $\Phi(a,b,\mu)>1$ and $E(a,b,\mu)>1$.
\item[(ii)] \emph{Connectivity through retained edges.} $K(a,b;\delta)>1$.
\end{enumerate}
Then there exists a choice of $\mu>0$ for which \Cref{alg:main}, with the deletion thresholds in \eqref{eq:T-+}, recovers the two communities exactly with high probability.
\end{theorem}

\begin{proof}
In case (i), choose any $\mu$ satisfying both inequalities. By \Cref{lem:delete}(i) and \Cref{lem:false}, with high probability no cross-community edge survives or is added. Since $E(a,b,\mu)>1$, \Cref{lem:merge} gives connectivity within each community with high probability.

In case (ii), \Cref{lem:delete-connectivity} gives exact recovery after deletion alone with high probability. Choose any $\mu>\mu_+(2b)$. Since $\ell\le 2b$ in \Cref{lem:false} and $J_+(\mu,m)$ is nonincreasing in $m$, we have $\Phi(a,b,\mu)\ge J_+(\mu,2b)>1$. Thus with high probability the add stage inserts no cross-community edge and preserves the two connected components.
\end{proof}

\section{Explicit recovery boundaries}\label{sec:boundary}

\begin{figure}[htbp]
\centering
\includegraphics[width=\textwidth]{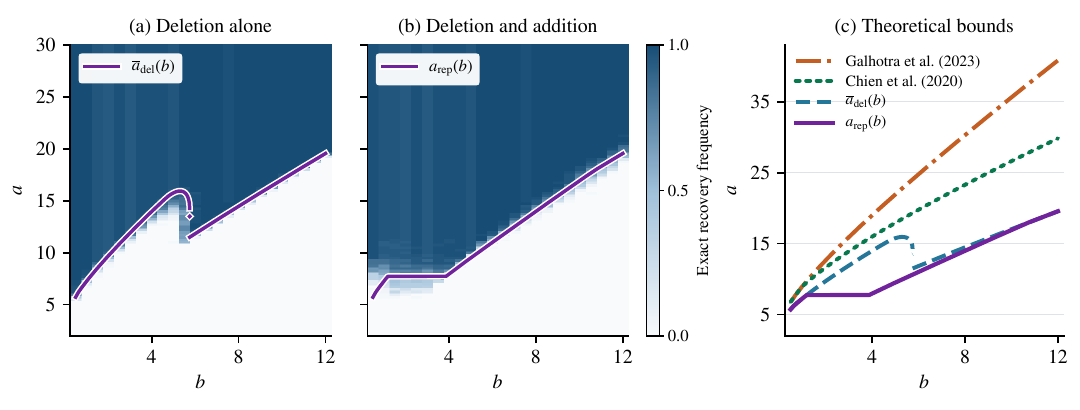}
\caption{Exact-recovery frequencies at $n=8{,}000$ for (a) deletion alone and (b) graph repair. The curves in (a) and (b) show $\overline a_{\mathrm{del}}(b)$ and $a_{\mathrm{rep}}(b)$, respectively. Panel (c) compares our bounds with the zero-query guarantee of \citet{chien2020} and the recovery guarantee of \citet{gbm2023}.}
\label{fig:recovery-frequency}
\end{figure}

The conditions of \Cref{thm:main} are given implicitly. In this section, we will convert them into explicit boundaries. To proceed, we define the following two sufficient boundaries by
\begin{align*}
a_{\mathrm{add}}(b)&=\inf\{a>b\mid \exists \mu>0 \text{ such that }E(a,b,\mu)>1 \text{ and }\Phi(a,b,\mu)>1\},\\
a_{\mathrm{del}}(b)&=\inf\{a>b\mid \exists \delta>0 \text{ such that }K(a,b;\delta)>1\}.
\end{align*}
\Cref{prop:boundaries} evaluates $a_{\mathrm{add}}(b)$ and gives an explicit upper bound $\overline{a}_{\mathrm{del}}(b)$ on $a_{\mathrm{del}}(b)$. Combining the two cases of \Cref{thm:main} gives the sufficient recovery boundary
\begin{align}\label{eq:repair-boundary}
a_{\mathrm{rep}}(b)=\min\{a_{\mathrm{add}}(b),\overline{a}_{\mathrm{del}}(b)\}.
\end{align}
\Cref{fig:recovery-frequency} compares the deletion and repair boundaries with numerical experiments. Its detailed settings are described in \Cref{sec:simulations}.

\begin{proposition}[Explicit recovery boundaries]\label[proposition]{prop:boundaries}
Let $\mu^{\mathrm A}=\mu_-(b)$ for $b>1$ and $\mu^{\mathrm D}=\mu_+(2b)$ for $b>0$. The breakpoints of the addition and deletion curves are denoted by $b_i^{\mathrm A}$ and $b_i^{\mathrm D}$, respectively. To three decimal places,
\begin{align*}
 (b_1^{\mathrm A},b_2^{\mathrm A},b_3^{\mathrm A},b_4^{\mathrm A},b_5^{\mathrm A})&\approx(0.721,3.864,5.182,6.518,9.094),\\
 (b_1^{\mathrm D},b_2^{\mathrm D},b_3^{\mathrm D})&\approx(0.341,0.685,3.310).
\end{align*}
The following formulas give $a_{\mathrm{add}}(b)$ and an upper bound $\overline a_{\mathrm{del}}(b)$ on $a_{\mathrm{del}}(b)$.
\begingroup
\medmuskip=2mu
\thickmuskip=1.75mu
\thinmuskip=2mu
\begin{align}\label{eq:delete-explicit}
 a_{\mathrm{add}}=
 \begin{cases}
  2m_+(\nu^{\mathrm A}(b)), & \hspace{-.35em}0<b\le b_1^{\mathrm A},\\
  2b_2^{\mathrm A}, & \hspace{-.35em}b_1^{\mathrm A}<b\le b_2^{\mathrm A},\\
  \kappa^{\mathrm A}(b), & \hspace{-.35em}b_2^{\mathrm A}<b\le b_3^{\mathrm A},\\
  2+\tfrac32 b, & \hspace{-.35em}b_3^{\mathrm A}<b\le b_4^{\mathrm A},\\
  1+2b-\mu^{\mathrm A}\ln2, & \hspace{-.35em}b_4^{\mathrm A}<b\le b_5^{\mathrm A},\\
  2b-m_-(\mu^{\mathrm A}), & \hspace{-.35em}b>b_5^{\mathrm A},
 \end{cases}
 \quad
 \overline a_{\mathrm{del}}=
 \begin{cases}
  2+2\mu^{\mathrm D}\ln2, & \hspace{-.35em}0<b\le b_1^{\mathrm D},\\
  2b+(1-b)m_+\!\left(\tfrac{\mu^{\mathrm D}}{1-b}\right), & \hspace{-.35em}b_1^{\mathrm D}<b\le b_2^{\mathrm D},\\
  3+3\mu^{\mathrm D}\ln(3/2)-b, & \hspace{-.35em}b_2^{\mathrm D}<b\le b_3^{\mathrm D},\\
  \min\{m_+(\mu^{\mathrm D})-b,\kappa^{\mathrm D}(b)\}, & \hspace{-.35em}b>b_3^{\mathrm D}.
 \end{cases}
\end{align}
\endgroup
Here $\nu^{\mathrm A}(b)$ is the root $\mu>b$ of $\Idiv{\mu}{b}=1-b$, and $\kappa^{\mathrm A}(b)$ is the larger root $a\in(b,2b]$ of $\Idiv{(1+2b-a)/\ln2}{a-b}=(2+a-2b)/2$. The function $\kappa^{\mathrm D}(b)$ is obtained by optimizing the joint Chernoff bound in \Cref{lem:delete-connectivity} and is defined in \Cref{sec:del-boundary-proof}.
\end{proposition}

\begin{proof}
\Cref{prop:add-boundary,prop:del-boundary} give the exact breakpoints and prove the two formulas separately.
\end{proof}

\section{Conclusion}\label{sec:discussion}

We study exact recovery in the geometric block model with two balanced communities on the circle. Since same-community and cross-community edges can have similar common-neighbor counts, deleting edges based on these counts can disconnect a community. To address this limitation, we propose adding an edge between two non-adjacent vertices if they have at least $\mu\log n$ common neighbors and these neighbors form a clique in the original graph. We analyze connectivity within each community through added and retained edges separately and derive explicit sufficient conditions for exact recovery in each case. For moderate values of $b$, graph repair gives a lower sufficient bound on $a$ than deletion alone. For sufficiently large $b$, the bound from retained edges determines $a_{\mathrm{rep}}(b)$, and the gap $a_{\mathrm{rep}}(b)-b$ is $\tfrac{2+2\sqrt2}{3}\sqrt b+O(b^{1/4})$ (\Cref{cor:all}).

For $k$ balanced communities, we account for common neighbors outside the two endpoint communities when bounding the probability of a false addition (\Cref{lem:k-counts}). For $k>2$ and $k/2<b\le\tfrac{k}{2}b_2^{\mathrm A}$, \Cref{prop:k} shows that the addition boundary satisfies $a_{\mathrm{add},k}(b)=\tfrac{k}{2}a_{\mathrm{add}}(2b/k)$.

\bibliographystyle{plainnat}
\bibliography{refs}

@inproceedings{adamic2005blogs,
  author = {Adamic, Lada A. and Glance, Natalie},
  title = {The Political Blogosphere and the 2004 {U.S.} Election: Divided They Blog},
  booktitle = {Proceedings of the 3rd International Workshop on Link Discovery},
  pages = {36--43},
  year = {2005}
}

@article{shchur2018pitfalls,
  author = {Shchur, Oleksandr and Mumme, Maximilian and Bojchevski, Aleksandar and G{\"u}nnemann, Stephan},
  title = {Pitfalls of Graph Neural Network Evaluation},
  journal = {arXiv preprint arXiv:1811.05868},
  year = {2018}
}

@inproceedings{tsourakakis2017,
  author    = {Tsourakakis, Charalampos E. and Pachocki, Jakub and Mitzenmacher, Michael},
  title     = {Scalable Motif-aware Graph Clustering},
  booktitle = {Proceedings of the 26th International Conference on World Wide Web},
  pages     = {1451--1460},
  year      = {2017}
}

@article{gbm2023,
  author  = {Galhotra, Sainyam and Mazumdar, Arya and Pal, Soumyabrata and Saha, Barna},
  title   = {Community Recovery in the Geometric Block Model},
  journal = {Journal of Machine Learning Research},
  volume  = {24},
  number  = {338},
  pages   = {1--53},
  year    = {2023}
}

@inproceedings{gbm2018,
  author    = {Galhotra, Sainyam and Pal, Soumyabrata and Mazumdar, Arya and Saha, Barna},
  title     = {The Geometric Block Model and Applications},
  booktitle = {56th Annual Allerton Conference on Communication, Control, and Computing},
  address   = {Monticello, IL},
  pages     = {1147--1150},
  year      = {2018}
}

@article{yuan2025,
  author  = {Yuan, Mingao},
  title   = {Asymptotic Distribution of the Global Clustering Coefficient in a Random Annulus Graph},
  journal = {Acta Mathematica Hungarica},
  year    = {2026}
}

@article{yuan2025dim,
  author  = {Yuan, Mingao and Yu, Feng},
  title   = {Hypothesis Testing for the Dimension of Random Geometric Graphs},
  journal = {Electronic Journal of Statistics},
  volume  = {20},
  number  = {2},
  pages   = {5431--5469},
  year    = {2026}
}

@article{lichev2024,
  author  = {Lichev, Lyuben and Mihaylov, Tsvetomir},
  title   = {Annulus Graphs in $\mathbb{R}^d$},
  journal = {Discrete \& Computational Geometry},
  volume  = {72},
  pages   = {379--401},
  year    = {2024}
}

@inproceedings{sankararaman2018,
  author    = {Sankararaman, Abishek and Baccelli, Fran{\c{c}}ois},
  title     = {Community Detection on {E}uclidean Random Graphs},
  booktitle = {Proceedings of the 29th Annual ACM-SIAM Symposium on Discrete Algorithms (SODA)},
  pages     = {2181--2200},
  year      = {2018}
}

@inproceedings{gaudio2024,
  author    = {Gaudio, Julia and Niu, Xiaochun and Wei, Ermin},
  title     = {Exact Community Recovery in the Geometric {SBM}},
  booktitle = {Proceedings of the 35th Annual ACM-SIAM Symposium on Discrete Algorithms (SODA)},
  pages     = {2158--2184},
  year      = {2024}
}

@article{gaudio2025,
  author  = {Gaudio, Julia and Guan, Charlie K.},
  title   = {Sharp Exact Recovery Threshold for Two-Community {E}uclidean Random Graphs},
  journal = {arXiv preprint arXiv:2501.14830},
  year    = {2025}
}

@article{gaudio2025b,
  author  = {Gaudio, Julia and Jin, Andrew},
  title   = {Exact Recovery in the Geometric {SBM}},
  journal = {arXiv preprint arXiv:2512.22773},
  year    = {2025}
}

@article{avrachenkov2021,
  author  = {Avrachenkov, Konstantin and Bobu, Andrei and Dreveton, Maximilien},
  title   = {Higher-Order Spectral Clustering for Geometric Graphs},
  journal = {Journal of Fourier Analysis and Applications},
  volume  = {27},
  number  = {2},
  eid     = {22},
  year    = {2021}
}

@inproceedings{chien2020,
  author    = {Chien, Eli and Tulino, Antonia M. and Llorca, Jaime},
  title     = {Active Learning in the Geometric Block Model},
  booktitle = {Proceedings of the AAAI Conference on Artificial Intelligence},
  pages     = {3641--3648},
  year      = {2020}
}

@article{krioukov2010,
  author  = {Krioukov, Dmitri and Papadopoulos, Fragkiskos and Kitsak, Maksim and Vahdat, Amin and Bogu{\~n}{\'a}, Mari{\'a}n},
  title   = {Hyperbolic Geometry of Complex Networks},
  journal = {Physical Review E},
  volume  = {82},
  pages   = {036106},
  year    = {2010}
}

@article{hoff2002,
  author  = {Hoff, Peter D. and Raftery, Adrian E. and Handcock, Mark S.},
  title   = {Latent Space Approaches to Social Network Analysis},
  journal = {Journal of the American Statistical Association},
  volume  = {97},
  number  = {460},
  pages   = {1090--1098},
  year    = {2002}
}

@article{handcock2007,
  author  = {Handcock, Mark S. and Raftery, Adrian E. and Tantrum, Jeremy M.},
  title   = {Model-Based Clustering for Social Networks},
  journal = {Journal of the Royal Statistical Society, Series A},
  volume  = {170},
  number  = {2},
  pages   = {301--354},
  year    = {2007}
}

@inproceedings{young2007,
  author    = {Young, Stephen J. and Scheinerman, Edward R.},
  title     = {Random Dot Product Graph Models for Social Networks},
  booktitle = {Algorithms and Models for the Web-Graph (WAW)},
  series    = {LNCS},
  volume    = {4863},
  pages     = {138--149},
  year      = {2007}
}

@article{athreya2018,
  author  = {Athreya, Avanti and Fishkind, Donniell E. and Tang, Minh and Priebe, Carey E. and Park, Youngser and Vogelstein, Joshua T. and Levin, Keith and Lyzinski, Vince and Qin, Yichen and Sussman, Daniel L.},
  title   = {Statistical Inference on Random Dot Product Graphs: A Survey},
  journal = {Journal of Machine Learning Research},
  volume  = {18},
  number  = {226},
  pages   = {1--92},
  year    = {2018}
}

@article{karrer2011,
  author  = {Karrer, Brian and Newman, M. E. J.},
  title   = {Stochastic Blockmodels and Community Structure in Networks},
  journal = {Physical Review E},
  volume  = {83},
  pages   = {016107},
  year    = {2011}
}

@article{airoldi2008,
  author  = {Airoldi, Edoardo M. and Blei, David M. and Fienberg, Stephen E. and Xing, Eric P.},
  title   = {Mixed Membership Stochastic Blockmodels},
  journal = {Journal of Machine Learning Research},
  volume  = {9},
  number  = {65},
  pages   = {1981--2014},
  year    = {2008}
}

@article{abbe2017,
  author  = {Abbe, Emmanuel},
  title   = {Community Detection and Stochastic Block Models: Recent Developments},
  journal = {Journal of Machine Learning Research},
  volume  = {18},
  number  = {177},
  pages   = {1--86},
  year    = {2018}
}

@article{frank1986,
  author  = {Frank, Ove and Strauss, David},
  title   = {Markov Graphs},
  journal = {Journal of the American Statistical Association},
  volume  = {81},
  pages   = {832--842},
  year    = {1986}
}

@article{chatterjee2013,
  author  = {Chatterjee, Sourav and Diaconis, Persi},
  title   = {Estimating and Understanding Exponential Random Graph Models},
  journal = {The Annals of Statistics},
  volume  = {41},
  number  = {5},
  pages   = {2428--2461},
  year    = {2013}
}

@article{newman2009,
  author  = {Newman, M. E. J.},
  title   = {Random Graphs with Clustering},
  journal = {Physical Review Letters},
  volume  = {103},
  pages   = {058701},
  year    = {2009}
}

@article{bollobas2011,
  author  = {Bollob{\'a}s, B{\'e}la and Janson, Svante and Riordan, Oliver},
  title   = {Sparse Random Graphs with Clustering},
  journal = {Random Structures \& Algorithms},
  volume  = {38},
  number  = {3},
  pages   = {269--323},
  year    = {2011}
}

@article{karonski1999,
  author  = {Karo{\'n}ski, Micha{\l} and Scheinerman, Edward R. and Singer-Cohen, Karen B.},
  title   = {On Random Intersection Graphs: The Subgraph Problem},
  journal = {Combinatorics, Probability and Computing},
  volume  = {8},
  pages   = {131--159},
  year    = {1999}
}

@article{watts1998,
  author  = {Watts, Duncan J. and Strogatz, Steven H.},
  title   = {Collective Dynamics of `Small-World' Networks},
  journal = {Nature},
  volume  = {393},
  pages   = {440--442},
  year    = {1998}
}

@article{bubeck2016,
  author  = {Bubeck, S{\'e}bastien and Ding, Jian and Eldan, Ronen and R{\'a}cz, Mikl{\'o}s Z.},
  title   = {Testing for High-Dimensional Geometry in Random Graphs},
  journal = {Random Structures \& Algorithms},
  volume  = {49},
  pages   = {503--532},
  year    = {2016}
}

@inproceedings{bangachev2024,
  author    = {Bangachev, Kiril and Bresler, Guy},
  title     = {Detection of {$L_\infty$} Geometry in Random Geometric Graphs: Suboptimality of Triangles and Cluster Expansion},
  booktitle = {Proceedings of the 37th Conference on Learning Theory},
  series    = {Proceedings of Machine Learning Research},
  volume    = {247},
  pages     = {427--497},
  year      = {2024}
}

@article{robbins1955,
  author  = {Robbins, Herbert},
  title   = {A Remark on Stirling's Formula},
  journal = {The American Mathematical Monthly},
  volume  = {62},
  number  = {1},
  pages   = {26--29},
  year    = {1955}
}

@misc{yu2025subgraphs,
  title        = {On the Number of Small Edge-Weighted Subgraphs},
  author       = {Yu, Feng and Yuan, Mingao},
  year         = {2025},
  eprint       = {2511.14058},
  archivePrefix= {arXiv},
  primaryClass = {math.CO},
  note         = {arXiv:2511.14058}
}

@article{fan2022alma,
  title   = {{ALMA}: Alternating Minimization Algorithm for Clustering Mixture Multilayer Network},
  author  = {Fan, Xing and Pensky, Marianna and Yu, Feng and Zhang, Teng},
  journal = {Journal of Machine Learning Research},
  volume  = {23},
  number  = {330},
  pages   = {1--46},
  year    = {2022},
}

@article{erdos1959,
  title   = {On Random Graphs {I}},
  author  = {Erd{\H o}s, Paul and R{\'e}nyi, Alfr{\'e}d},
  journal = {Publicationes Mathematicae Debrecen},
  volume  = {6},
  pages   = {290--297},
  year    = {1959},
}

@article{gilbert1961,
  title   = {Random Plane Networks},
  author  = {Gilbert, E. N.},
  journal = {Journal of the Society for Industrial and Applied Mathematics},
  volume  = {9},
  number  = {4},
  pages   = {533--543},
  year    = {1961},
}

\appendix

\section{Probability estimates and count profiles}\label{sec:probability-details}

\subsection{Proof of \Cref{lem:profiles}}\label{sec:profiles-proof}

\begin{proof}
A candidate $z$ is a common neighbor of $u$ and $v$ exactly when it lies in both arcs centered at the endpoints. In scaled coordinates, each arc has radius $a$ if $z$ belongs to the community of its center and $b$ otherwise. For radii $\rho_1,\rho_2$ and separation $\xi$, the overlap has scaled length $\min\{(\rho_1+\rho_2-\xi)^+,2\rho_1,2\rho_2\}$. Conditional on $X_u,X_v$, the remaining vertices are independent and uniform. Thus an overlap of scaled length $\ell$ gives a binomial count with success probability $\ell\log n/n$ and $n/2-j$ trials, where $j$ is the number of endpoints in that community. The two counts are independent, and each has mean $(1-2j/n)(\ell/2)\log n$ for the corresponding $j$ and $\ell$. For a same-community pair the radii are $a,a$ in its own community and $b,b$ in the other, giving $c_s=\tfrac12(2a-\xi)^++\tfrac12(2b-\xi)^+$. For a cross-community pair the radii are $a,b$ in each community, giving $c_d=\min\{(a+b-\xi)^+,2b\}$.
\end{proof}

\subsection{Proof of \Cref{lem:complete}}\label{sec:complete-proof}

\begin{proof}
(i) Non-adjacency gives $\xi > a$. Own-community members of $W$ lie in an interval of length $2a-\xi \le a$, so any two are within $r_s$. Other-community members lie in an interval of length $(2b-\xi)^+ \le a$, likewise. A mixed pair is separated by at most $a+b-\xi \le b$, since $\xi \ge a$, hence adjacent through the cross radius.

(ii) For any $z\in W_1$, one has $|\tau(z)|\le a$ since $u,z$ are same-community and that $|\tau(z)-\xi|\le b$ since $z,v$ are cross-community. Combining two inequalities gives $\tau(W_1) \subseteq [\xi-b, \min(\xi+b,a)]$. Similarly, we can obtain that $\tau(W_2) \subseteq [\max(-b,\xi-a), b]$. Pairs within a group are same-community and lie in an interval of length at most $\min(2b, a+b-\xi)$, which is at most $a$: if $a\ge2b$ then $2b\le a$, and if $a<2b$ then $a+b-\xi<a$ because $\xi>b$. Hence they are adjacent. If one of the groups is empty, $W$ consists of a single group, so all its pairs are of this kind and $W$ is complete. When both groups are nonempty, a pair $(z_1,z_2)\in W_1\times W_2$ is adjacent exactly when $|\tau(z_1)-\tau(z_2)|\le b$. Since $\tau(z_2)-\tau(z_1)\le b-(\xi-b)=2b-\xi<b$, it suffices to check that $\tau(z_1)-\tau(z_2)\le b$ for every such pair. This is equivalent to $\max\tau(W_1)-\min\tau(W_2)\le b$.
\end{proof}

\subsection{Proof of \Cref{prop:tails}}\label{sec:count-tails-proof}

\begin{proof}
Let $N=n-2$ and $p_i$ be the success probability of the $i$-th indicator and $\bar p=\frac1N\sum_i p_i$, so that $N\bar p=\mathbb{E}C$. For $\theta\ne0$, we have that 
\begin{align*}
 \mathbb{E} e^{\theta C} = \prod_i \bigl(1+p_i(e^\theta-1)\bigr) \le \bigl(1+\bar p(e^\theta-1)\bigr)^{N}.
\end{align*}
Let $k=\mu\log n$ and $x=k/N$. For $\theta>0$, Markov's inequality applied to $e^{\theta C}$ gives
\begin{align*}
 \Pr(C\ge k) \le e^{-\theta k} \mathbb{E}e^{\theta C} \le \exp\Bigl(-\theta k+N\ln\bigl(1+\bar p(e^\theta-1)\bigr)\Bigr).
\end{align*}
Differentiating the exponent in $\theta$ and setting the derivative to zero gives $N\bar p e^\theta=k\bigl(1+\bar p(e^\theta-1)\bigr)$, that is
\begin{align*}
 e^{\theta}=\frac{x(1-\bar p)}{(1-x)\bar p},
 \quad\text{and}\quad
 1+\bar p(e^\theta-1)=\frac{1-\bar p}{1-x},
\end{align*}
and this $\theta$ is positive exactly when $x>\bar p$. Substituting,
\begin{align*}
 -\theta k+N\ln\bigl(1+\bar p(e^\theta-1)\bigr)
 =-N\Bigl[x\ln\tfrac{x}{\bar p}+(1-x)\ln\tfrac{1-x}{1-\bar p}\Bigr]
 =-N D(x\|\bar p).
\end{align*}
The same computation with $\theta<0$ applies when $x<\bar p$, so
\begin{align*}
 \Pr(C\ge k)\le\exp\Bigl(-N D\bigl(\tfrac kN\big\|\bar p\bigr)\Bigr) \quad \text{if }k\ge N\bar p, \\
\Pr(C\le k)\le\exp\Bigl(-N D\bigl(\tfrac kN\big\|\bar p\bigr)\Bigr) \quad \text{if }k\le N\bar p.
\end{align*}
In case (i) $k\ge m\log n\ge N\bar p$, and $D(x\|p)$ decreases in $p$ on $p\le x$, so $\bar p\le\frac{m\log n}{N}$ may be replaced by $\frac{m\log n}{N}$; in case (ii) $k\le m\log n\le N\bar p$, and $D(x\|p)$ increases in $p$ on $p\ge x$, so $\bar p\ge\frac{m\log n}{N}$ may be replaced by the same quantity. Either way the exponent is $N D\bigl(\tfrac{\mu\log n}{N}\big\|\tfrac{m\log n}{N}\bigr)$, which by \eqref{eq:expansion_exp} equals $\bigl(\Idiv{\mu}{m}+\delta_n\bigr)\log n$. 
\end{proof}

\section{Supporting proofs for exact recovery}\label{sec:recovery-details}

\subsection{Proof of \Cref{lem:delete}}\label{sec:deletion-window-details}

\begin{proof}
(i) For a cross-community edge $(u,v)$, the scaled separation $\xi\le b$. By \Cref{lem:profiles}, the expected neighbor count is given by
\begin{align*}
 \mathbb{E}\bigl[C(u,v)\mid\xi\bigr] = \Bigl(1-\tfrac2n\Bigr)c_d(\xi)\log n.
\end{align*}
On $[0,b]$ the profile $c_d={\min\{(a+b-\xi)^+,2b\}}$ is flat at $2b$ when $a\ge2b$, since then $b\le a-b$, and equals $2b$ on $[0,a-b]$ and $a+b-\xi$ on $[a-b,b]$ when $a<2b$; either way
\begin{align*}
    \min(a,2b)\le c_d(\xi)\le 2b \quad\text{for every } \xi\le b .
\end{align*}
\Cref{prop:tails}(i) applies with $m=2b$ and $\mu=T_+$,
\begin{align*}
 \Pr\bigl[C(u,v)\ge T_+\log n\mid\xi\le b\bigr]\le n^{-{\Idiv{T_+}{2b}}-\delta_n},
\end{align*}
with $\delta_n = \frac{(T_+-2b)^2\log n}{2n}+O \left(\frac{(\log n)^2}{n^2}\right)>0$. Similarly, when $T_->0$, we use \Cref{prop:tails}(ii) with $m=(1-2/n)\min(a,2b)$ and $\mu=T_-$ to obtain
\begin{align*}
 \Pr\bigl[C(u,v)< T_-\log n\mid\xi\le b\bigr]\le n^{-{\Idiv{T_-}{\min(a,2b)}}-\delta_n'},
\end{align*}
with $\delta_n' = \frac{(T_--{\min(a,2b)})^2\log n}{2n}-\frac{2(\min(a,2b)-T_-)}{n}+O \left(\frac{(\log n)^2}{n^2}\right)>0$. 
When $T_->0$, both probabilities above are less than $n^{-1-{\eta_1}}$ by the definition of $\eta_1$. Moreover, when $\min(a,2b)\le1$ the equation $\Idiv{\mu}{\min(a,2b)}=1$ has no root, i.e. $\mu_-(\min(a,2b))$ does not exist. With $T_-\le0$, the lower survival event $C(u,v)<T_-\log n$ is impossible, so only the upper-tail bound is needed. There are $\tfrac{n^2}{4}$ cross-community pairs, and two vertices in different communities lie at separation $\xi\le b$ with probability $\tfrac{2b\log n}{n}$, so the expected number of cross-community edges that escape the window is at most
\begin{align*}
    \frac{n^2}{4}\cdot\frac{2b\log n}{n}\cdot 2n^{-1-{\eta_1}}=b n^{-{\eta_1}}\log n ,
\end{align*}
the factor $2$ counting the two tails a cross-community edge has to avoid, and Markov's inequality gives (i).

(ii) Let $u,v$ be a same-community pair at separation $\xi\le a$. Its own community supplies $\tfrac n2-2$ candidates and the other one $\tfrac n2$, so by \Cref{lem:profiles}
\begin{align*}
    \mathbb{E}\bigl[C(u,v)\mid\xi\bigr]
    =\Bigl[\Bigl(1-\tfrac4n\Bigr)\tfrac12(2a-\xi)^++\tfrac12(2b-\xi)^+\Bigr]\log n
    \ge\Bigl(1-\tfrac4n\Bigr)c_s(\xi)\log n=:m_\xi\log n.
\end{align*}
The same expression also gives $\mathbb{E}[C(u,v)\mid\xi]\le c_s(\xi)\log n$.
The profile $c_s$ is non-increasing and defined on $[0,2a]$. We extend it to the entire axis, i.e. \begin{align*}
    \widetilde c_s=\begin{cases}
        a+b-\xi, &\mbox{if } \xi\le 2b\\
        a-\frac{\xi}{2}, &\mbox{if } \xi\ge 2b
    \end{cases}
\end{align*}
and its inverse function is then given by
\begin{align*}
    \theta(L)=\begin{cases}
        2(a-L), &\mbox{if }  L\le a-b\\
        a+b-L, &\mbox{if } L\ge a-b
    \end{cases}
    =\max\bigl\{2(a-L),\ a+b-L\bigr\}.
\end{align*}
Both $\widetilde c_s$ and $\theta$ are strictly decreasing, so $T_-<T_+$ gives $\theta_1<\theta_2$. Since $c_s=\widetilde c_s$ on $[0,a]$, monotonicity turns each range into a statement about the mean level: for $\xi\in[0,a]$,
\begin{align*}
    \xi\le\theta_1 \Rightarrow c_s(\xi)\ge\widetilde c_s(\theta_1)=m_+(T_+)+\delta,
    \quad
    \xi\ge\theta_2 \Rightarrow c_s(\xi)\le\widetilde c_s(\theta_2)=m_-(T_-)-\delta .
\end{align*}
If $m_+(T_+)+\delta>a+b$ then $\theta_1<0$ and the first range is empty; if $\theta_2=+\infty$, or $\theta_2<+\infty$ and $m_-(T_-)-\delta<c_s(a)$, then $\theta_2>a$ and the second one is empty. The intersection with $[0,a]$ contains two cases and no case distinction on $a$ against $2b$ is needed.

\emph{Case (a): $\xi\le\theta_1$.} Here $c_s(\xi)\ge c_s(\theta_1)=m_+(T_+)+\delta$, so $m_\xi>T_+$ for large $n$, and the edge is removed only if its count falls below $T_+\log n$. By \Cref{prop:tails}(ii) with $m=m_\xi$ and $\mu=T_+$,
\begin{align*}
    \Pr\bigl[C(u,v)<T_+\log n\mid\xi\bigr]\le n^{-\Idiv{T_+}{m_\xi}-{\delta_n''}}.
\end{align*}
with $\delta_n'' = \frac{(T_+-m_\xi)^2\log n}{2n}+O \left(\frac{(\log n)^2}{n^2}\right)>0$.

\emph{Case (b): $\xi\ge\theta_2$.} Here $c_s(\xi)\le c_s(\theta_2)=m_-(T_-)-\delta<T_-$, and the edge is removed only if its count is at least $T_-\log n$. By \Cref{prop:tails}(i) with $m=c_s(\xi)$ and $\mu=T_-$,
\begin{align*}
    \Pr\bigl[C(u,v)\ge T_-\log n\mid\xi\bigr]\le n^{-\Idiv{T_-}{c_s(\xi)}-{\delta_n'''}}.
\end{align*}
with $\delta_n''' = \frac{(T_--c_s(\xi))^2\log n}{2n}+O \left(\frac{(\log n)^2}{n^2}\right)>0$.

Since $\partial_m\Idiv{\mu}{m}=1-\mu/m$, the map $m\mapsto\Idiv{\mu}{m}$ is strictly increasing on $m>\mu$ and strictly decreasing on $m<\mu$, and $\Idiv{T_+}{m_+(T_+)}=\Idiv{T_-}{m_-(T_-)}=1$ by the definition of $m_\pm$. So it follows that
\begin{align*}
    \Idiv{T_+}{m}>1, \forall m>m_+(T_+), \quad
    \Idiv{T_-}{m}>1, \forall m<m_-(T_-).
\end{align*}
In Case (a), one has $m_\xi=c_s(\xi)-\frac4n c_s(\xi)\ge c_s(\xi)-\frac{4(a+b)}{n}$. If $c_s(\xi)\ge m_+(T_+)+\delta$ and $n\ge 8(a+b)/\delta$ then $m_\xi\ge m_+(T_+)+\tfrac\delta2>T_+$ and $\Idiv{T_+}{m_\xi}\ge\Idiv{T_+}{m_+(T_+)+\tfrac\delta2}$. In Case (b), we have that $c_s(\xi)\le m_-(T_-)-\delta$ and then $\Idiv{T_-}{c_s(\xi)}\ge\Idiv{T_-}{m_-(T_-)-\delta}$. Both $\Idiv{T_+}{m_+(T_+)+\tfrac\delta2}$ and $\Idiv{T_-}{m_-(T_-)-\delta}$ are strictly larger than $1$, so 
\begin{align*}
    \eta_2=\min\Bigl\{\Idiv{T_+}{m_+(T_+)+\tfrac\delta2},\Idiv{T_-}{m_-(T_-)-\delta}\Bigr\}-1>0
\end{align*}
is a fixed positive number. Hence, for each same-community edge with $\xi\le\theta_1$ or $\xi\ge\theta_2$, the conditional probability of removal given $\xi$ is at most $n^{-1-\eta_2}$. There are at most $\tfrac{n^2}{4}$ same-community pairs, and each has separation $\xi\le a$ with probability $\tfrac{2a\log n}{n}$. Thus the expected number of same-community edges removed in the two specified ranges is at most
\begin{align*}
    \frac{n^2}{4}\cdot\frac{2a\log n}{n}\cdot n^{-1-\eta_2}=\frac a2 n^{-\eta_2}\log n ,
\end{align*}
and Markov's inequality gives (ii) for any $n\ge 8(a+b)/\delta$. Combing the results of (i) and (ii) completes the proof.
\end{proof}

\subsection{Proof of \Cref{lem:delete-connectivity}}\label{sec:delete-direct-proof}

\begin{proof}
Assume $K(a,b;\delta)>1$. By \Cref{lem:delete}(i) and symmetry, it suffices to show that the retained edges connect $V_1$ with high probability. We show that every component meets a fixed arc and that all vertices of $V_1$ in this arc belong to one component. All lengths below are scaled by $n/\log n$.

\noindent\emph{Step 1. Paths to the left.} Fix $u\in V_1$ at $0$. Let $z=-\xi$ and $w=-a+h$ be the rightmost and leftmost vertices of $V_1$ in $[-a,0)$, respectively. Let $y=a-\xi-g$ be the rightmost vertex of $V_1$ in $(0,a-\xi]$. We first assume that these vertices exist and are distinct.

For two vertices of $V_1$ at $p<q$ with $q-p\le a$, a third vertex is a common neighbor exactly when it lies in $[q-r,p+r]$, where $r=a$ for $V_1$ and $r=b$ for $V_2$. A reversed interval is empty. Enlarging $[p,q]$ can only shrink these intervals, and both counts exclude two endpoints in $V_1$. Hence
\begin{align}
 C(p',q')\le C(p,q) \quad\text{whenever } p'\le p<q\le q' \text{ and } q'-p'\le a.
 \label{eq:delete-monotone}
\end{align}
A path from $u$ to a vertex of $V_1$ in $[-a,0)$ exists after deletion if at least one of the following inequalities holds.
\begin{align}
 C(u,z)\ge T_+\log n,\qquad C(u,w)<T_-\log n,\qquad C(u,y)<T_-\log n.
 \label{eq:delete-progress}
\end{align}
In the first two cases, $uz$ and $uw$ are retained, respectively. If the third holds, then $y-z=a-g\le a$ and \eqref{eq:delete-monotone} gives $C(z,y)\le C(u,y)$. Thus both edges of the path $u,y,z$ are retained.

If every vertex has such a path to the left, no gap between consecutive vertices of a component can exceed $a$. Otherwise, the first vertex after that gap could not reach a vertex of its component within distance $a$ to its left. Consequently, every component meets every arc of length greater than $a$.

\noindent\emph{Step 2. Joint failure of \eqref{eq:delete-progress}.} Since $K\le a/2$, we have $a>2$. If $z$ or $w$ is missing or $z=w$, then $[-a,0)$ contains at most one vertex of $V_1$. If $z$ exists but $y$ is missing, then $(z,z+a]$ contains only $u$ from $V_1$. Let $p_n=a\log n/n$. In either direction from a fixed vertex of $V_1$, the number of other vertices of $V_1$ within distance $a$ has distribution $\operatorname{Bin}(n/2-1,p_n)$. Summing the probabilities of zero or one such vertex over the $n/2$ vertices and both directions bounds the probability of any exception by
\begin{align*}
 n\left[1+\left(\tfrac n2-2\right)p_n\right](1-p_n)^{n/2-2}
 \le \left(1+\tfrac a2\log n\right)n^{1-a/2+2a/n}\to0.
\end{align*}

Fix four distinct vertices $u,z,w,y$ of $V_1$ and condition only on their positions $0,-\xi,-a+h,a-\xi-g$, respectively. Let $\mathcal V$ be the event that the intervals $(-\xi,0)$, $(-a,-a+h)$ and $(a-\xi-g,a-\xi]$ contain no other vertex of $V_1$. For $0<\xi<a$ and $0\le g,h<a-\xi$, the intervals are disjoint with total length $\xi+g+h$. On $\mathcal V$, the vertices $z,w,y$ are precisely those selected in Step~1. Index the three counts in \eqref{eq:delete-progress} in the order shown. From the three common-neighbor intervals in $V_1$ remove the three gaps, leaving the intervals in $V_2$ unchanged. For $i=1,2$ and each nonempty $S\subseteq\{1,2,3\}$, let $\ell_{i,S}$ be the total length in $V_i$ of the regions covered by exactly the intervals indexed by $S$. Then $\lambda_S=(\ell_{1,S}+\ell_{2,S})/2$.

Let $\mathcal E$ be the event that $\mathcal V$ holds and all three inequalities in \eqref{eq:delete-progress} fail. For $t=(\alpha,\beta,\gamma)$ with $0<\alpha\le1$ and $\beta,\gamma\ge1$, define
\begin{equation}\label{eq:delete-F}
 \begin{aligned}
 F(\xi,g,h;t)&=\frac{\xi+g+h}{2}+T_+\ln\alpha+T_-\ln(\beta\gamma)-\sum_S\lambda_S\left(\prod_{j\in S}t_j-1\right),\\
 J(\xi,g,h)&=\sup_t F(\xi,g,h;t)-\frac{\xi+g+h}{2}.
 \end{aligned}
\end{equation}
To account for the dependence among the counts, consider
\begin{align*}
 Z=\mathbf{1}_{\mathcal V}\,\alpha^{C(u,z)}\beta^{C(u,w)}\gamma^{C(u,y)}.
\end{align*}
A vertex in one of the regions counted by $\ell_{i,S}$ contributes a factor $\prod_{j\in S}t_j$ to $Z$, whereas a vertex of $V_1$ in any of the gaps makes $Z$ zero. Since a region of length $\ell$ has probability $\ell\log n/n$, the expected factor for one remaining vertex of $V_i$ is $1+B_i\log n/n$, where
\begin{align*}
 B_i=\sum_S\ell_{i,S}\left(\prod_{j\in S}t_j-1\right)-\mathbf{1}_{\{i=1\}}(\xi+g+h).
\end{align*}
There are $n/2-4$ remaining vertices in $V_1$ and $n/2$ in $V_2$. The four fixed vertices contribute at most two common neighbors to each count, so their combined factor is at most $(\beta\gamma)^2$ since $\alpha\le1$. By independence and $1+x\le e^x$,
\begin{align*}
 \mathbb E[Z\mid X_u,X_z,X_w,X_y]
 &\le (\beta\gamma)^2\left(1+\frac{B_1\log n}{n}\right)^{n/2-4}\left(1+\frac{B_2\log n}{n}\right)^{n/2}\\
 &\le (\beta\gamma)^2 n^{(B_1+B_2)/2-4B_1/n}.
\end{align*}
All three gaps and all common-neighbor intervals in $V_1$ lie in $[-a,a]$. Since the factors are nonnegative, $B_1\ge-2a$. On $\mathcal E$, we have $Z\ge\alpha^{T_+\log n}(\beta\gamma)^{T_-\log n}$. Markov's inequality and \eqref{eq:delete-F} therefore give
\begin{align}\label{eq:delete-joint-bound}
 \Pr(\mathcal E\mid X_u,X_z,X_w,X_y)\le (\beta\gamma)^2 n^{-F(\xi,g,h;t)+8a/n}.
\end{align}

Choose $1<\eta<K$. At each gap triple in \eqref{eq:delete-direct}, some $t$ gives $F>\eta$. For fixed $t$, the interval lengths and hence $F$ vary continuously with the gaps, so the same choice works in a neighborhood of that triple. By compactness, a finite set $\mathcal T$ of such choices covers the gap domain. Let $M=\max_{t\in\mathcal T}(\beta\gamma)^2$. Given $X_u$, the probability that the other three vertices all lie within distance $a$ of $u$ is $(2a\log n/n)^3$. Applying \eqref{eq:delete-joint-bound} and summing over ordered quadruples in $V_1$ gives a failure probability of at most
\begin{align*}
 \left(\frac n2\right)^4\left(\frac{2a\log n}{n}\right)^3 M n^{-\eta+8a/n}
 =\frac{Ma^3}{2}(\log n)^3 n^{1-\eta+8a/n}\to0.
\end{align*}
By Step~1, with high probability every component meets every arc of length $2a$.

\noindent\emph{Step 3. Connectivity within one arc.} We connect consecutive vertices of $V_1$ in a fixed arc of length $2a$ either directly or through a common neighbor, depending on which of the following inequalities holds.
\begin{align}
 a+b>T_+\qquad\text{or}\qquad c_s(a)<T_-.
 \label{eq:delete-hub}
\end{align}
At $\xi=g=h=0$, the three separations are $0,a,a$. By \Cref{lem:profiles}, the sums $\sum_{S\ni j}\lambda_S$ for $j=1,2,3$ are $a+b,c_s(a),c_s(a)$, respectively. Applying $x-1\ge\ln x$ to each product in the definition of $J(0,0,0)$ bounds the expression inside the supremum by $(T_+-a-b)\ln t_1+(T_--c_s(a))\ln(t_2t_3)$. If both inequalities in \eqref{eq:delete-hub} failed, this would be nonpositive for every admissible $t$, contradicting $K\le J(0,0,0)$ and $K>1$.

By continuity of $c_s$, choose $0<\varepsilon<a/2$ such that either $c_s(x)>T_+$ throughout $[0,\varepsilon]$ or $c_s(x)<T_-$ throughout $[a-\varepsilon,a]$. The strict margin is uniform on the chosen interval. By \Cref{lem:profiles,prop:tails}, given the endpoint positions, each edge of $V_1$ in this range is deleted with probability at most $n^{-c}$ for some fixed $c>0$. Fix an origin on the circle. Each pair of vertices of $V_1$ lies in $[0,3a]$ with probability $(3a\log n/n)^2$. Hence the expected number of deleted edges in the chosen separation range with both endpoints in this arc is at most
\begin{align*}
 \binom{n/2}{2}\left(\frac{3a\log n}{n}\right)^2 n^{-c}
 \le \frac{9a^2}{8}(\log n)^2 n^{-c}\to0.
\end{align*}

Partition $[0,3a]$ into a fixed number of equal intervals of length $d<\varepsilon/4$. Each is empty of vertices of $V_1$ with probability at most $n^{-d/2}$. Thus with high probability every subinterval of length $\varepsilon/2$ contains a vertex of $V_1$. In particular, consecutive vertices $p<q$ of $V_1$ in $[0,2a]$ satisfy $q-p\le\varepsilon/2$. If $a+b>T_+$, we choose $[0,\varepsilon]$ as the separation range, so $pq$ is retained. Otherwise, $[q+a-\varepsilon,p+a]$ has length at least $\varepsilon/2$ and lies in $[0,3a]$. Any vertex of $V_1$ in this interval is joined to both $p$ and $q$ by retained edges. Hence all vertices of $V_1$ in $[0,2a]$ belong to one component. Since every component meets this arc by Step~2, the retained graph on $V_1$ is connected with high probability.
\end{proof}

\subsection{Proof of \Cref{lem:false}}\label{sec:false-details}

\begin{proof}
Consider a cross-community non-adjacent pair. Without loss of generality, let $u\in V_1$ and $v\in V_2$. Since $\xi\leq b$ guarantees that $(u,v)$ is adjacent, while $\xi\ge a+b$ implies $c_d(\xi)=0$ by \Cref{lem:profiles}, the regime $\xi\in(b,a+b)$ is the main range of interest. For notational convenience, let $\ell=c_d(\xi)=\min(2b,a+b-\xi)$, so that $\tau(W_1)\subset [r_1-\ell,r_1]$ and $\tau(W_2)\subset [l_2,l_2+\ell]$ from the proof of \Cref{lem:complete}(ii), where $r_1=\min(\xi+b,a)$ and $l_2=\max(-b,\xi-a)$. Thus $t_0=(r_1-l_2-b)^+=[\min(\xi+b,2a-\xi-b)]^+$.

There are $M=\tfrac n2-1$ candidate vertices in each community. Suppose that $n$ is sufficiently large so that $4b\log n\le n$, $\mu \log n\ge4$ and $\mu>\frac{8b^2\log n}{n}+\frac{2}{\log n}$, the last of which holds for every fixed $\mu>0$ once $n$ is large. Define $\mu_n=\mu-\tfrac{2}{\log n}$ and $\varepsilon_n=\tfrac{4b\log n}{n}$. The pair is added only if $C(u,v)\ge\mu \log n$ and $W$ is complete. We consider two cases.

\noindent\emph{Case (i): both $W_1$ and $W_2$ nonempty.} Define the gaps $\alpha=r_1-\max\tau(W_1)$ and $\beta=\min\tau(W_2)-l_2$. Since $\max\tau(W_1)-\min\tau(W_2)=r_1-l_2-\alpha-\beta$, \Cref{lem:complete}(ii) implies that $W$ is complete if and only if $\alpha+\beta\ge t_0$. If $t_0\ge2\ell$, a false addition with both groups nonempty has probability zero, since $\alpha,\beta<\ell$ almost surely in this case. Thus assume $t_0<2\ell$. For the tail calculation, set either variable to $+\infty$ when its group is empty. The event $\alpha\ge x$ means that no vertex of $V_1$ lies in $(r_1-x,r_1]$, so
\begin{align*}
 \Pr(\alpha\ge x) = \left(1-\frac{x\log n}{n}\right)^{M} \le \exp\left(-\frac{Mx\log n}{n}\right) = n^{-x/2+x/n}, \quad \forall 0\le x\le\ell,
\end{align*}
where the inequality holds since $1-t\le e^{-t}$ for any $t\ge0$. The probability density of $\alpha$ is given by 
\begin{align}\label{eq:f_alpha_x}
 f_\alpha(x)=-\frac{d}{dx}\Pr(\alpha\ge x)=\frac{M\log n}{n}\left(1-\frac{x\log n}{n}\right)^{M-1} < \frac {\log n}{2} n^{-x/2+2x/n}.
\end{align}
Similarly, we can find $\Pr(\beta\leq y)$ and $f_\beta(y)$. In the integrals below, these densities are zero outside $(0,\ell)$. 

Condition on $\alpha=x$ and $\beta=y$. The other $M-1$ vertices of $V_1$ are uniform on the complement of $(r_1-x,r_1]$, so the number of them in $[r_1-\ell, r_1-x)$ is Binomial with mean
\begin{align*}
 (M-1) \frac{(\ell-x)\log n/n}{1-x\log n/n} \le \frac{(\ell-x)\log n}{2}\cdot \frac{1}{1-x\log n/n}\le \frac{(\ell-x)\log n}{2} (1+\varepsilon_n),
\end{align*}
where the last inequality holds since $\frac{1}{1-t}\le 1+2t, \forall 0\le t\le \tfrac12$ and substitute $t=x\log n/n$ as well as $x\le \ell\le 2b$. Likewise for $V_2$. Hence $C(u,v)-2$, the count without the two extreme vertices at $r_1-x$ and $l_2+y$, is a sum of independent indicators of mean at most $\bigl(\ell-\tfrac{x+y}2\bigr)\log n(1+\varepsilon_n)$. Since the condition $C(u,v)\ge\mu\log n$ leads to $C(u,v)-2\ge\mu_n\log n$, from \Cref{prop:tails}(i) it gives
\begin{align}\label{eq:upper_C_mu_logn}
 \Pr\bigl(C\ge\mu \log n\mid\alpha=x,\beta=y\bigr) \le n^{-J_+\left(\mu_n,(\ell-\frac{x+y}{2})(1+\varepsilon_n)\right)}.
\end{align}
Here and below, when the threshold does not exceed the mean bound, we use the trivial bound $1$, as encoded by $J_+$.
Setting $w=x+y$, we have that 
\begin{align}
 &\Pr\bigl((u,v)\text{ added},W_1,W_2\ne\emptyset\mid\xi\bigr) \nonumber\\
 &\le\iint_{\substack{0\leq x,y\leq\ell\\x+y\geq t_0}}\Pr\bigl(C\ge\mu \log n\mid\alpha=x,\beta=y\bigr)f_\alpha(x)f_\beta(y)dxdy \nonumber\\
 &=\int_{t_0}^{2\ell}\Pr\bigl(C\ge\mu \log n\mid\alpha+\beta=w\bigr)\left[\int_0^wf_\alpha(x)f_\beta(w-x)dx\right]dw \label{eq:P_add}
\end{align}
For the inner integral, using \eqref{eq:f_alpha_x} and upper bound for $f_\beta$ one has that
\begin{align}\label{eq:inner_integral}
 \int_0^wf_\alpha(x)f_\beta(w-x)dx\le\frac{w(\log n)^2}{4}\cdot n^{-w/2+2w/n}\le\frac{\ell(\log n)^2}{2}\cdot n^{-w/2+2w/n},
\end{align}
Substituting \eqref{eq:upper_C_mu_logn} and \eqref{eq:inner_integral} into \eqref{eq:P_add}, we obtain that 
\begin{align}\label{eq:P_add_2}
 \Pr\bigl((u,v)\text{ added},W_1,W_2\ne\emptyset\mid\xi\bigr)&\le \int_{t_0}^{2\ell}\frac{\ell (\log n)^2}{2}\cdot n^{-\frac w2-J_+\left(\mu_n,(\ell-\frac w2)(1+\varepsilon_n)\right)+\frac{2w}{n}}dw.
\end{align}
Next we bound the term $\frac{t}{2}+J_+\left(\mu_n,(\ell-\frac t2)(1+\varepsilon_n)\right)$ over $[t_0,2\ell]$. For $0<m\le\mu'$ we have $\partial_m\Idiv{\mu'}{m}=1-\mu'/m$, so for a constant $c\ge1$ and $m=c(\ell-t/2)>0$,
\begin{align}\label{eq:phimono}
\frac{d}{dt}\Bigl[\frac t2+J_+\bigl(\mu',c(\ell-\tfrac t2)\bigr)\Bigr] = \begin{cases}
\frac12, & m\ge\mu',\\
\frac12-\frac c2+\frac{c\mu'}{2m}>\frac12, & 0<m<\mu'.
\end{cases}
\end{align}
At $c=1+\varepsilon_n$, the derivative in \eqref{eq:phimono} is therefore positive. Hence, $\frac{t}{2}+J_+\left(\mu_n,(\ell-\frac t2)(1+\varepsilon_n)\right)$ attains its minimum at $t=t_0$. It follows from \eqref{eq:P_add_2} that
\begin{align}\label{eq:P_add_3}
 \Pr\bigl((u,v)\text{ added},W_1,W_2\ne\emptyset\mid\xi\bigr)&\le \ell^2(\log n)^2 n^{-\varphi_n(\xi)+\frac{4\ell}{n}},
\end{align}
where $\varphi_n(\xi)=\frac{t_0}{2}+J_+\left(\mu_n,\bigl(\ell-\frac{t_0}{2}\bigr)(1+\varepsilon_n)\right)$ for $t_0<2\ell$, and $\varphi_n(\xi)=+\infty$ otherwise. 

\noindent\emph{Case (ii): one of $W_1$ and $W_2$ is empty.} Assume $W_2=\emptyset$, that is, no vertex of $V_2$ lies in its interval, so it has probability $(1-\ell \log n/n)^{M}\le n^{-\ell/2+\ell/n}$. On that event $C(u,v)=|W_1|$, which is binomial with mean $M\ell \log n/n\le\ell \log n/2$ and independent of that event, since it counts vertices of $V_1$. Applying \Cref{prop:tails}(i) yields
\begin{align}\label{eq:P_add_4}
 \Pr\bigl((u,v)\text{ added},W_1\ne\emptyset,W_2=\emptyset\mid\xi\bigr)&\le n^{-\ell/2-J_+(\mu,\ell/2)+\ell/n} = n^{-\varphi_e(\xi)+\ell/n}.
\end{align}
The case $W_1=\emptyset$ is symmetric and leads to the same bound.

Combining \eqref{eq:P_add_3}, \eqref{eq:P_add_4} as well as the upper bound for the case $W_1=\emptyset$ and using $\ell\le 2b$, one obtains that 
\begin{align}\label{eq:P_add_5}
 \Pr\bigl((u,v)\text{ added}\mid\xi\bigr) \le \bigl(4b^2(\log n)^2+2\bigr) n^{-\min(\varphi_n(\xi), \varphi_e(\xi))+\frac{8b}{n}} .
\end{align}
A given cross-community pair has separation $\xi\in(b,a+b)$ with density $2\log n/n$, and there are $(n/2)^2$ such pairs, so from \eqref{eq:P_add_5} the expected number of added cross pairs is at most
\begin{align}\label{eq:add_mean}
 \Bigl(\frac n2\Bigr)^{2}\frac{2\log n}{n}\int_b^{a+b}\Pr\bigl((u,v)\text{ added}\mid\xi\bigr)d\xi \le \frac{a\bigl(4b^2(\log n)^2+2\bigr)\log n}{2}\cdot n^{1-\Phi_n+\frac{8b}{n}},
\end{align}
where $\Phi_n=\inf_{b<\xi<a+b}\min(\varphi_n,\varphi_e)$. Applying Markov's inequality on \eqref{eq:add_mean} leads to the upper bound of the probability that some cross-community pair is added. Finally, for $m>0$ we have $-\mu/m\le\partial_m J_+(\mu,m)\le0$. Integrating this inequality and using the homogeneity of $J_+$ gives, for $0<\tau\le1$ and $c\ge1$,
\begin{align*}
 J_+(\tau\mu,cm)
 &=\tau J_+\left(\mu,\frac c\tau m\right)
 \ge\tau J_+(\mu,m)-\tau\mu\ln\frac c\tau.
\end{align*}
Take $\tau=\mu_n/\mu$ and $c=1+\varepsilon_n$. Since $t_0\ge0$, this yields $\varphi_n(\xi)\ge\tau\varphi(\xi)-\mu_n\ln(c/\tau)$ whenever $t_0<2\ell$; otherwise both exponents are $+\infty$. Also $\varphi_e\ge0$, so $\varphi_e\ge\tau\varphi_e-\mu_n\ln(c/\tau)$. Taking the infimum therefore gives the uniform bound
\begin{align*}
 \Phi_n\ge\tau\Phi-\mu_n\ln\frac{1+\varepsilon_n}{\tau}=\Phi-o(1).
\end{align*}
Thus, as $\Phi>1$ there is $n_0$ with $\Phi_n\ge\tfrac{1+\Phi}2$ for $n\ge n_0$, for which the bound of \eqref{eq:add_mean} is at most $(2ab^2+a)(\log n)^3 n^{-(\Phi-1)/2+8b/n}\to0$.
\end{proof}

\subsection{Proof of \Cref{lem:coverage}}\label{sec:coverage-details}

\begin{proof}
WLOG, let $u\in V_1$ and set its coordinate at $0$ and work on the right side. Let $M=\tfrac n2-1$ be the number of vertices of $u$'s community, and let $\varepsilon_n'=\tfrac4n$.

We call $v$ a \textit{candidate} if it belongs to $V_1$ and lies at scaled distance $\xi\in(a,2a)$ to the right of $u$. For such a pair,
\begin{align*}
W(u,v) = \bigl\{z\in V_1: \tau(z)\in[\xi-a, a]\bigr\} \cup \bigl\{z\in V_2: \tau(z)\in[\xi-b, b]\bigr\}.
\end{align*}
As $\xi$ increases, the left endpoint of each interval moves to the right while the right endpoint stays fixed. Thus for candidates $v_1,v_2$ at distances $\xi_1<\xi_2$, we have $W(u,v_2)\subseteq W(u,v_1)$ and hence $C(u,v_2)\le C(u,v_1)$.

By \Cref{lem:complete}(i), completeness is automatic, so $(u,v)$ is added exactly when $C(u,v)\ge\mu\log n$. Choose $v$ to be the nearest candidate on this side and define $G=\xi-a$, setting $G=+\infty$ if no candidate exists. When $G<a$, the common neighbors in $V_1$ lie in $[G,a]$, and by the choice of $v$ the interval $(a,\xi)=(a,a+G)$ contains no vertex of $V_1$ (\Cref{fig:gap}).

\begin{figure}[htbp]
\centering
\begin{tikzpicture}[scale=1.0]
 \def\R{4}
 \draw[gray!45,densely dotted] (126:\R) arc (126:54:\R);
 \draw[blue!55,line width=3.2pt,line cap=round] (102:\R+0.28) arc (102:78:\R+0.28);
 \draw[gray!75,line width=3.2pt,line cap=round,dash pattern=on 3pt off 2.6pt] (78:\R+0.28) arc (78:66:\R+0.28);
 \node[blue!65] at (95:\R+0.66) {\scriptsize $\{z\in V_1:\tau(z)\in[\xi-a,a]\bigr\}$};
 \node[gray!85] at (72:\R+0.62) {\scriptsize $G$};
 \fill (114:\R) circle (2pt);
 \node at (114:\R-0.32) {\small $u$};
 \fill (66:\R) circle (2pt);
 \node at (66:\R-0.32) {\small $v$};
 \draw[gray!70,line width=0.7pt] (102:\R-0.12) -- (102:\R+0.12);
 \node[gray!85] at (102:\R-0.32) {\scriptsize $G$};
 \draw[gray!70,line width=0.7pt] (78:\R-0.12) -- (78:\R+0.12);
 \node[gray!85] at (78:\R-0.32) {\scriptsize $a$};
 \fill[blue!65] (98:\R) circle (1.6pt);
 \fill[blue!65] (92:\R) circle (1.6pt);
 \fill[blue!65] (85:\R) circle (1.6pt);
 \fill[blue!65] (80:\R) circle (1.6pt);
 \draw[black,line width=0.9pt] (66:\R-0.75) arc (66:114:\R-0.75);
 \draw[gray!70,line width=0.7pt] (114:\R-0.87) -- (114:\R-0.63);
 \draw[gray!70,line width=0.7pt] (66:\R-0.87) -- (66:\R-0.63);
 \node at (90:\R-1.10) {\scriptsize $\xi=a+G$};
\end{tikzpicture}
\caption{The gap $G$ on one side of $u$. The dashed stretch $(a, a+G)$ holds no vertex of $V_1$. The dots are the common neighbors of $u$ and $v$ from $V_1$, which lie in $[\xi-a, a]=[G, a]$.}
\label{fig:gap}
\end{figure}
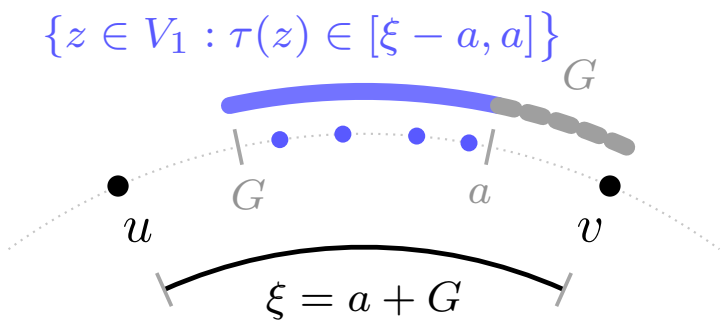
The event $\{G\ge g\}$ therefore implies that no vertex of $V_1$ lies in $(a,a+g)$ so that
\begin{align}\label{eq:G>g}
 \Pr(G\ge g)=\Bigl(1-\frac{g\log n}{n}\Bigr)^{M}\le n^{-g/2+g/n}, \quad for 0\le g\le a
\end{align}
with density 
\begin{align}\label{eq:f_G}
 f_G(g)=\frac{M\log n}{n}\Bigl(1-\frac{g\log n}{n}\Bigr)^{M-1}\le\frac{\log n}{2} n^{-g/2+2g/n}.
\end{align}
Condition on $G=g$ with $g<a$. The candidate $v$ sits at $a+g$ and the remaining $M-1$ vertices of $V_1$ are uniform on the complement of $(a, a+g)$, which is disjoint from the own-community region $[\xi-a, a]=[g, a]$, so the number of them in $[g,a]$ is binomial with mean 
\begin{align*}
 (M-1)\frac{(a-g)\log n}{n(1-g\log n/n)}\ge\frac{(a-g)\log n}{2}\bigl(1-\varepsilon_n'\bigr).
\end{align*}
The cross-community region $[\xi-b, b]$ has length $(2b-a-g)^+$ and concerns the other community, whose vertices are independent of the event $\{G=g\}$, so it contributes an independent binomial of mean $\tfrac12(2b-a-g)^+\log n$. Since $\xi=a+g\le 2a$, the profile at $\xi$ becomes
\begin{align*}
 c_s(a+g)=\tfrac12(2a-\xi)^++\tfrac12(2b-\xi)^+=\tfrac12(a-g)+\tfrac12(2b-a-g)^+ ,
\end{align*}
so, adding the two means and using $1-\varepsilon_n'\le1$,
\begin{align*}
 \mathbb{E}\bigl[C(u,v)\mid G=g\bigr]\ge\Bigl[\tfrac12(a-g)\bigl(1-\varepsilon_n'\bigr)+\tfrac12(2b-a-g)^+\Bigr]\log n\ge c_s(a+g)\bigl(1-\varepsilon_n'\bigr)\log n .
\end{align*}
Distinct vertices are placed independently within each community, and the two communities are independent of each other, so $C(u,v)$ is a sum of independent indicators and \Cref{prop:tails}(ii) gives
\begin{align}\label{eq:P_C<mu}
 \Pr\bigl(C(u,v)<\mu\log n\mid G=g\bigr)\le n^{-J_-\left(\mu,c_s(a+g)(1-\varepsilon_n')\right)}.
\end{align}
Therefore, combining \eqref{eq:G>g}, \eqref{eq:f_G} and \eqref{eq:P_C<mu} the probability of failing to add $v$ to the right side is 
\begin{align}\label{eq:P_fail}
 \Pr(\text{one side failure})& =\Pr(G\ge a)+\int_0^a \Pr\bigl(C(u,v)<\mu\log n\mid G=g\bigr) f_G(g) dg \nonumber\\
 &\le n^{-a/2+a/n}+\frac{a\log n}{2} n^{-E_n+2a/n},
\end{align}
where $E_n=\min_{g\ge0}\bigl[\tfrac g2+J_-\left(\mu,c_s(a+g)(1-\varepsilon_n')\right)\bigr]$. Since $c_s(2a)=0$, the choice $g=a$ gives $E_n\le a/2$, so the first term of \eqref{eq:P_fail} is at most $n^{-E_n+2a/n}$ and
\begin{align}\label{eq:P_fail_2}
 \Pr(\text{one side failure})\le\Bigl(1+\frac{a\log n}{2}\Bigr)n^{-E_n+2a/n}.
\end{align}
Denote $m=c_s(a+g)\ge0$. The function $J_-(\mu,\cdot)$ is nondecreasing and $1$-Lipschitz: its derivative is $0$ for $m\le\mu$ and $1-\mu/m\in[0,1)$ for $m>\mu$. Hence,
\begin{align*}
 0\le J_-(\mu,m)-J_-\bigl(\mu,m(1-\varepsilon_n')\bigr)\le m\varepsilon_n'\le a\varepsilon_n',
\end{align*}
since $c_s(a+g)\le a$ for $g\ge0$. Taking the minimum over $g$ on both sides, one has $0\le E-E_n\le a\varepsilon_n'=\frac{4a}{n}$, which leads \eqref{eq:P_fail_2} to
\begin{align}\label{eq:P_fail_3}
 \Pr(\text{one side failure})\le\Bigl(1+\frac{a\log n}{2}\Bigr)n^{-E+6a/n}.
\end{align}
Each vertex has two sides, so a union bound over the $2n$ vertex-sides gives
\begin{align*}
 \Pr(\text{some side failure}) \le 2n\Bigl(1+\frac{a\log n}{2}\Bigr)n^{-E+6a/n}=\bigl(2+a\log n\bigr) n^{1-E+6a/n},
\end{align*}
which tends to $0$ when $E>1$.
\end{proof}

\subsection{Proof of \Cref{lem:merge}}\label{sec:connectivity-proof}

\begin{proof}
\noindent Let $H$ be the graph on $V_1$ consisting of the edges inserted within $V_1$ by the add stage. Since the repaired graph contains $H$, it suffices to prove that $H$ is connected. The same argument applies to $V_2$. If $H$ is disconnected, two vertices consecutive in the circular order of $V_1$ lie in different components.

Let $S=\{x_1,\dots,x_{n/2}\}$ be the locations of the vertices of $V_1$ in increasing order around the circle with indices read cyclically. For a location $x=x_i$ we write $x^+=x_{i+1}$ for the next location and $g(x)=x^+-x$ is the gap between them. Let $\mathcal C$ be the event that the nearest candidate of every vertex on each side is added as in \Cref{lem:coverage}, so $\Pr(\mathcal C^c)\le(2+a\log n) n^{1-E+6a/n}$. Since $c_s(2a)=0$, it follows that $E\leq a/2$ and the condition $E>1$ leads to $a>2$. Set $M=n/2-1$. Let $\mathcal G$ be the event that every gap is at most $(a+2)/2$; a gap exceeds this with probability $\bigl(1-\tfrac{(a+2)\log n}{2n}\bigr)^{M}\le n^{-(a+2)/4+(a+2)/(2n)}$, so $\Pr(\mathcal G^c)\le \tfrac n2 n^{-(a+2)/4+(a+2)/(2n)}\to0$ because $a>2$. On $\mathcal G$, every gap is less than $a$.

\noindent\emph{Step 1: boundaries propagate.} On $\mathcal C\cap\mathcal G$ and suppose $H$ is disconnected. Call $(x,x^+)$ a \emph{boundary} if $x$ and its successor $x^+$ lie in different components $K\ne K'$ of $H$. We show that if such a boundary exists, then so does another one. 

Let $g{=}g(x)$ and $g<a$ since $\mathcal G$. Consider the arc $A=(x+a,x^++a]$. This arc is nonempty: otherwise $x$ and $x^+$ have the same nearest right candidate, and $\mathcal C$ adds both pairs, contradicting that they lie in different components. For any location $y\in A\cap S$, we have $y\in(x+a, x^++a]$, so $y-x\in(a, a+g]\subset(a,2a)$ and no point of $S$ lies in $(x,y-a)$ since $y-a-x<x^+-x$ and $x^+$ is $x$'s successor. Hence $x$ is the nearest left candidate of $y$, and, on $\mathcal C$ the pair is added, we have $y\in K$. Let $x'$ be the last location in $A$ and $x''$ the first location beyond $x^++a$ with $\delta=x''-(x^++a)$. Then $x'\in K$, and $x''$ is the nearest right candidate of $x^+$ because $0<x''-(x^++a)<a$ on $\mathcal{G}$, so $x''\in K'$. Since no location lies between $x'$ and $x''$, we have $(x')^+=x''$, so $(x',x'')$ is a boundary between $K$ and $K'$.

Finally, we show that $(x,x'')$ is not added only because $C(x,x'')<\mu\log n$. Were it added, $x$ and $x''$ would be joined by an added edge, so $x$ would lie in the component of $x''$, which is $K'$, contradicting $x\in K$ and $K\ne K'$. Moreover, $x,x''\in V_1$ so the pair is same-community, and $\xi=x''-x=a+g+\delta>a$ makes it non-adjacent. By \Cref{lem:complete}(i) the common neighborhood $W(x,x'')$ then induces a complete subgraph when $\xi\le2a$; when $\xi>2a$, it is empty and hence also complete. From \Cref{alg:main}, not adding $(x,x'')$ means $C(x,x'')<\mu \log n$. 

\emph{Step 2: the chain.} Define the \emph{geometric chain} from a location $x_0\in S$ by the recursion $x\mapsto x'$ of Step~1, which sends $x$ to the last location of $S$ in the arc $A=(x+a, x^++a]$ and stops when that arc holds no location of $S$ or when $g(x)\ge a$ or $\delta\ge a$. Call each application of the recursion a \emph{hop}, and call $(x,x'')$ the \textit{witness} pair of that hop, as in Step~1.

A hop advances the location by more than $a$, since $x'>x+a$, and by less than $2a$ before stopping, since $x'\le x^++a<x+2a$. The circle has scaled length $L=n/\log n$. Choose $K_0=4\lfloor n/(16a\log n)\rfloor$, so over $K_0$ hops the chain advances less than half a circumference and its $K_0$ witness pairs are distinct. All arcs used below end before $x_0+2aK_0+3a<x_0+L$ for large $n$, so the stopped exploration does not wrap around. On $\mathcal C\cap\mathcal G$, a boundary chain never stops for any of these reasons.

Let $\mathcal D$ be the event that for some $x_0\in S$ the geometric chain makes $K_0$ hops and all $K_0$ of its witness counts are below $\mu\log n$. If a boundary exists, Step~1 supplies one at every hop of the chain started from it, and each witness count is below $\mu\log n$, so $\mathcal C\cap\mathcal G\cap\{H\text{ disconnected}\} \subseteq \mathcal D$.

\emph{Step 3: a long boundary chain is unlikely.}

Let $\mathcal F$ be the event that the geometric chain started from a fixed labelled vertex, placed at $0$ by rotation makes $K_0$ hops and all $K_0$ of its witness counts are below $\mu\log n$. Since $n/2$ locations of $S$ are exchangeable, it is clear that $\Pr(\mathcal D)\le \tfrac n2\Pr(\mathcal F)$. 

In order to bound $\Pr(\mathcal F)$, we replace the two communities by Poisson processes. Let $\mathbb Q$ be the probability measure under which $V_1$ consists of a marked point at $0$ and a Poisson process, while $V_2$ is an independent Poisson process, both processes having intensity $n/2$ on the unit circle. This is a rate of $\frac n2\cdot\frac{\log n}{n}=\frac{\log n}{2}$ in scaled coordinates. The event $\mathcal F$ is a statement about the positions of the two communities alone, so it is defined under $\mathbb Q$ as well, and conditioning $\mathbb Q$ on the unmarked counts being $n/2-1$ and $n/2$, respectively, returns the original model rooted at the fixed vertex.

Let $\mathcal A$ be this count-conditioning event, so that $\Pr(\cdot)=\mathbb Q(\cdot\mid\mathcal A)$ and therefore $\Pr(\mathcal F)=\mathbb Q(\mathcal F\cap\mathcal A)/\mathbb Q(\mathcal A)\le\mathbb Q(\mathcal F)/\mathbb Q(\mathcal A)$. The two processes are independent, and $\Pr(\mathrm{Poisson}(N)=N-1)=\Pr(\mathrm{Poisson}(N)=N)$ for integer $N=n/2$, so $\mathbb Q(\mathcal A)=\bigl[\Pr(\mathrm{Poisson}(n/2)=n/2)\bigr]^{2}$, and using Robbins' form of Stirling's formula {\citep{robbins1955}}, $\lambda!\le\sqrt{2\pi\lambda}(\lambda/e)^{\lambda}e^{1/(12\lambda)}$ at $\lambda=n/2$, gives 
\begin{align}
 \Pr\Bigl(\mathrm{Poisson}\bigl(\tfrac n2\bigr)=\tfrac n2\Bigr)
 =\frac{e^{-n/2}(n/2)^{n/2}}{(n/2)!}
 \ge\frac{1}{\sqrt{\pi n}e^{1/12}} .
\end{align}
Hence $\mathbb Q(\mathcal A)\ge(\pi n)^{-1}e^{-1/6}$ and 
\begin{align}\label{eq:F-Q}
 \Pr(\mathcal F)\le\pi ne^{1/6}\mathbb Q(\mathcal F).
\end{align}

At hop $k$, write $g_k=x_k^+-x_k$ and $\delta_k=x_k''-(x_k^++a)$.

To \textit{reveal} an arc means to condition on the positions of the points of $V_1$ inside it: once revealed, its contents are known and carry no further randomness, while over any arc disjoint from everything revealed the process is still Poisson with its original rate. The \textit{exploration} reveals $(0,x_0^+]$ initially, stopping if $g_0\ge a$. At a hop with $g_k<a$, it leaves $B_k=(x_k^+,x_k+a]$ unrevealed, reveals $A_k=(x_k+a,x_k^++a]$, and, if $A_k$ is nonempty, scans right to the first point $x_k''$, stopping if $\delta_k\ge a$. The next location is the last point $x_{k+1}$ in $A_k$, and $x_{k+1}^+=x_k''$ is already known. Thus every new reveal is to the right of the previous frontier, and all future reveals are beyond $B_k$. We impose these stopping rules without conditioning on $\mathcal C$ or $\mathcal G$.

The $k$-th witness pair $(x_k,x_k'')$ has separation $\xi_k=a+g_k+\delta_k$. Its own-community common neighbors are the points of $V_1$ in the lens $\Lambda_k=[x_k''-a, x_k+a]$, of scaled length $(2a-\xi_k)^+$ (interpreting a reversed interval as empty), and, when $\xi_k\le 2b$, its other-community ones are the points of $V_2$ in an arc of scaled length $2b-\xi_k$. Each nonempty $\Lambda_k$ lies in $(x_k^+, x_k+a]$, between the arcs revealed at hops $k{-}1$ and $k$, so it is disjoint from every revealed arc and from every other lens. Inductively, conditional on the exploration, each skipped block $B_k$ retains its independent Poisson process: its endpoints are already known when it is skipped, and subsequent reveals never inspect it. The lens endpoints are determined only by those reveals. The $V_2$ lenses $[x_k''-b,x_k+b]$, when nonempty, are also disjoint, since $x_{k+1}>x_k+a$ and $x_{k+1}''-b>x_k+2a-b>x_k+b$; the exploration uses only $V_1$. Hence, conditional on the exploration, on a path with $K_0$ successful hops, the counts $C(x_k,x_k'')$ for $k<K_0$ are independent Poisson variables with means $c_s(\xi_k)\log n$.

When $A_k$ is nonempty, let $\beta_k=x_k^++a-x_{k+1}$ be the gap from its last point to its right endpoint. Then $g_{k+1}=x_k''-x_{k+1}=\beta_k+\delta_k$. To account for the possibility that $A_k$ is empty, introduce an auxiliary law $\mathbb R$ with $\lambda=\tfrac12\log n$. Under $\mathbb R$, draw $g_0\sim\mathrm{Exp}(\lambda)$. At each hop draw $\beta_k$ from $\mathrm{Exp}(\lambda)$ conditioned on $\beta_k<g_k$, and independently draw $\delta_k\sim\mathrm{Exp}(\lambda)$, then set $g_{k+1}=\beta_k+\delta_k$. Under $\mathbb Q$, a fresh $A_k$ is nonempty with probability $1-e^{-\lambda g_k}$, and conditional on this $\beta_k$ has exactly that truncated law. Thus, after integrating out the other revealed points, the law of a successful stopped path under $\mathbb Q$ is its law under $\mathbb R$ multiplied by $\prod_{k<K_0}(1-e^{-\lambda g_k})$ and the indicator of the stopping constraints. Both factors are at most one.

The Poisson lower tail then gives $\mathbb Q(C(x_k,x_k'')<\mu\log n\mid\text{exploration})\le n^{-J_-(\mu,c_s(\xi_k))}$. Since $E>1$ we have $c_s(a)>m_+(\mu)>\mu$ and thus, $g_\mu=\sup\{g:c_s(a+g)>\mu\}$ is positive; fix $G\in(0,g_\mu)$ and define $\theta_G=\Idiv{\mu}{c_s(a+G)}>0$. Every hop with $g_k+\delta_k\le G$ then contributes a factor at most $n^{-\theta_G}$, so
\begin{align*}
 \mathbb Q(\mathcal F) \le \mathbb E_{\mathbb R}\bigl[ n^{-\theta_G N_G}\bigr],\quad N_G=\#\{k<K_0: g_k+\delta_k\le G\}.
\end{align*}
Under $\mathbb R$, let $\mathcal F_k=\sigma(g_0,\beta_0,\delta_0,\dots,\beta_{k-1},\delta_{k-1})$ be the information available at the start of hop $k$.

For $t\ge0$, truncating the exponential distribution at $g_k$ gives
\begin{align*}
 \Pr\nolimits_{\mathbb R}\bigl(\beta_k>t\mid\mathcal F_k\bigr)\le n^{-t/2}.
\end{align*}
By independence, $\Pr\nolimits_{\mathbb R}(\delta_k>t\mid\mathcal F_k,\beta_k)=n^{-t/2}$. Now for $k\ge1$, $g_k{+}\delta_k=\beta_{k-1}{+}\delta_{k-1}{+}\delta_k$, so if $g_k{+}\delta_k>G$ then at least one of $\beta_{k-1}>G/4$, $\delta_{k-1}>G/4$, $\delta_k>G/2$ holds. Each has conditional probability at most $n^{-G/8}$ given the information revealed before it, so
\begin{align*}
 \Pr\nolimits_{\mathbb R}\bigl(g_k+\delta_k>G\mid\mathcal F_{k-1}\bigr)\le q:=3n^{-G/8}.
\end{align*}
For $k=0$, the unconditional bound is $\Pr\nolimits_{\mathbb R}(g_0+\delta_0>G)\le2n^{-G/4}\le q$. Set $D_k=\{g_k+\delta_k>G\}\in\mathcal F_{k+1}$. For any $r$ selected indices of the same parity, iterated conditioning on $\mathcal F_{k-1}$ gives probability at most $q^r$ for their intersection, because all earlier selected events are measurable there. If more than $K_0/2$ indices are bad, one parity contains at least $K_0/4$ bad indices. A union bound over subsets of that size gives
\begin{align*}
 \Pr\nolimits_{\mathbb R}\bigl(N_G<K_0/2\bigr)\le 2\binom{K_0/2}{K_0/4}q^{K_0/4}\le 2\bigl(4q\bigr)^{K_0/4},
\end{align*}
and
\begin{align}\label{eq:upper_Q}
 \mathbb Q(\mathcal F) \le n^{-\frac{\theta_G K_0}{2}} + 2(4q)^{\frac{K_0}{4}} .
\end{align}
Let $n$ be large enough that $\log n\le\frac{n}{32a}$ and $\log n\ge\frac{16\ln 12}{G}$. Since $K_0\ge\frac{n}{4a\log n}-4$, so $K_0\log n\ge\frac{n}{4a}-4\log n\geq \frac{n}{8a}$ and 
\begin{align}\label{eq:Q_1}
 n^{-\frac{\theta_G K_0}{2}}=e^{-\frac{\theta_G K_0\log n}{2}}\le e^{-\frac{n\theta_G }{16a}}.
\end{align}
Moreover, $4q=12n^{-\frac{G}{8}}$ and $\log n\ge\frac{16\ln 12}{G}$ implies $\frac{\ln 12}{4}-\frac{G\log n}{32}\le-\frac{G\log n}{64}$, so
\begin{align}\label{eq:Q_2}
 2(4q)^{\frac{K_0}{4}}=2e^{K_0\left(\frac{\ln 12}{4}-\frac{G\log n}{32}\right)}\le 2e^{-\frac{GK_0\log n}{64}}\le 2e^{-\frac{Gn}{512a}} .
\end{align}
Assembling \eqref{eq:F-Q},\eqref{eq:upper_Q},\eqref{eq:Q_1} and \eqref{eq:Q_2} yields
\begin{align*}
 \Pr(\mathcal D) \le \frac{\pi n^2 e^{1/6}}{2}\bigl(e^{-\frac{n\theta_G}{16a}}+2e^{-\frac{Gn}{512a}}\bigr) \le 2\pi n^2 e^{1/6} e^{-cn},
\end{align*}
where $c=\min\Bigl\{\frac{\theta_G}{16a}, \frac{G}{512a}\Bigr\}$. The probability $\Pr(\mathcal D)$ goes to $0$ as $n\to\infty$. Together with the bounds on $\Pr(\mathcal C^c)$ and $\Pr(\mathcal G^c)$ above, this proves the lemma.
\end{proof}

\section{Boundary calculations}\label{sec:boundary-details}

We derive the explicit recovery boundaries in \Cref{prop:boundaries} for added and retained edges separately, and then establish their asymptotic behavior in \Cref{cor:all}.

\subsection{Boundary for added edges}\label{sec:add-boundary-proof}

\begin{lemma}[Closed form $E$ and $\Phi$]\label[lemma]{lem:EPhi}
Let $a>b>0$ and $\mu>0$, and let $\iota\{P\}=0$ when the statement $P$ holds and $+\infty$ otherwise. Let $\ell_*=\min\{\mu,a,2b\}$ and $\varphi_e^\ast=\tfrac{\ell_*}{2}+J_+(\mu,\tfrac{\ell_*}{2})$, and set
\begin{align*}
    \widehat\Phi=a-2b+\mu\ln2+\iota\bigl\{2b-a<\tfrac\mu2<b\bigr\}, \quad
    \widehat E=\tfrac b2-\mu\ln2+\iota\bigl\{0\le b-2\mu\le 2b-a\bigr\}.
\end{align*}
\begin{enumerate}
\item[(i)] If $a\ge2b$ then
\begin{align*}
    E=J_-\bigl(\mu,\tfrac a2\bigr),
    \quad
    \Phi=\min\bigl\{b+J_+(\mu,b), \varphi_e^\ast\bigr\}.
\end{align*}
\item[(ii)] If $b<a<2b$ then
\begin{align*}
    E&=\min\bigl\{J_-(\mu,b), \widehat E, \tfrac{2b-a}2+J_-(\mu,a-b)\bigr\}, \\ 
    \Phi&=\min\bigl\{J_+(\mu,2b-a), \widehat\Phi, {a-b+J_+(\mu,b)}, \varphi_e^\ast\bigr\}.
\end{align*}
\end{enumerate}
\end{lemma}

\begin{proof}
In both parts, we can restrict the minimum defining $E$ to $0\le g\le a$, since $c_s(a+g)=0$ for $g\ge a$. To evaluate $\Phi$, let $F(m)=m+J_+(\mu,m)$ for $m>0$. Its derivative is $2-\mu/m$ for $m<\mu$ and $1$ for $m\ge\mu$. Thus $F$ decreases up to $m=\mu/2$ and increases thereafter, with $F(\mu/2)=\mu\ln2$. Since $\varphi_e=F(\ell/2)$ and the closure of the range of $\ell$ is $[0,\min\{a,2b\}]$, the infimum of $\varphi_e$ is $\varphi_e^\ast$, with the endpoint value understood as a limit if necessary.

\emph{Part (i).} For $a\ge2b$, we have $c_s(a+g)=(a-g)/2$ on $[0,a]$. The derivative of $g/2+J_-(\mu,c_s(a+g))$ is $\mu/(a-g)$ when $(a-g)/2>\mu$ and $1/2$ otherwise. Hence the minimum is at $g=0$, giving $E=J_-(\mu,a/2)$.

Here $\varphi_e^\ast=\min_{0<m\le b}F(m)$. For $b<\xi\le a-b$, we have $\ell=2b$ and $t_0=\xi+b$. Since $t_0/2\ge b$ and $J_+(\mu,\cdot)$ is nonincreasing, $\varphi\ge b+J_+(\mu,b)$. For $\xi>a-b$, we have $t_0=2a-b-\xi$ and $m=\ell-t_0/2=(3b-\xi)/2<b$. If $m\le0$, then $\varphi=+\infty$. Otherwise $\varphi=a-2b+F(m)\ge\varphi_e^\ast$. Thus $\Phi=\varphi_e^\ast$, as $b+J_+(\mu,b)=F(b)\ge\varphi_e^\ast$.

\emph{Part (ii).} Let $d=2b-a$ for $b<a<2b$. Then $c_s(a+g)=b-g$ on $[0,d]$ and $c_s(a+g)=(a-g)/2$ on $[d,a]$. By the same derivative calculation as in part (i), the expression minimized in $E$ is increasing on $[d,a]$. On $[0,d]$ its derivative is $\mu/(b-g)-1/2$ when $b-g>\mu$ and $1/2$ otherwise. The minimum therefore occurs at $g=0$, at $g=d$, or at $g=b-2\mu$ if this point lies in $[0,d]$. Substitution gives the two endpoint values in part (ii) and the interior value $b/2-\mu\ln2$.

For $\Phi$, we have $\ell=a+b-\xi\in(0,a)$. When $\xi\ge2a-b$, $t_0=0$ and $\ell\le d$, so the minimum of $\varphi=J_+(\mu,\ell)$ is $J_+(\mu,d)$. When $b<\xi<2a-b$, we have $t_0=2a-b-\xi$ and $m=(3b-\xi)/2\in(d,b)$. Thus $\varphi=F(m)-d$. Its endpoint limits are $J_+(\mu,d)$ and $a-b+J_+(\mu,b)$. The interior minimum $\mu\ln2-d$ contributes exactly when $d<\mu/2<b$. Taking the minimum with $\varphi_e^\ast$ proves the formula for $\Phi$.
\end{proof}

With the minima over the gap $g$ and the separation $\xi$ evaluated in \Cref{lem:EPhi}, we can now find the infimum of $a>b$ for which a single threshold $\mu>0$ satisfies both $E(a,b,\mu)>1$ and $\Phi(a,b,\mu)>1$.

\begin{proposition}[Explicit addition boundary]\label[proposition]{prop:add-boundary}
For $b>1$, let $\mu^{\mathrm A}=\mu_-(b)$. Define the addition breakpoints by
\begin{align*}
 b_1^{\mathrm A}&=\tfrac1{2\ln2},\qquad
 b_2^{\mathrm A}=m_+(\tfrac1{\ln2}),\qquad
 b_3^{\mathrm A}=\tfrac{2+2\ln2}{1-\frac12\ln2},\\
 b_4^{\mathrm A}&=\tfrac{2}{1-\ln2},\qquad
 b_5^{\mathrm A}=m_+\bigl(\tfrac{1}{\ln2-1/2}\bigr).
\end{align*}
For $0<b\le b_1^{\mathrm A}$, let $\nu^{\mathrm A}(b)$ be the unique root $\mu>b$ of $\Idiv{\mu}{b}=1-b$. For $b_2^{\mathrm A}<b\le b_3^{\mathrm A}$, let $\kappa^{\mathrm A}(b)$ be the larger of the two roots $a\in(b,2b]$ of
\begin{align*}
 \Idiv{\frac{1+2b-a}{\ln2}}{a-b}=\frac{2+a-2b}{2}.
\end{align*}
For every $b>0$, the sufficient boundary for connectivity through added edges is
\begin{align*}
 a_{\mathrm{add}}(b)=
 \begin{cases}
 2m_+\bigl(\nu^{\mathrm A}(b)\bigr), & 0<b\le b_1^{\mathrm A},\\[4pt]
 2m_+\bigl(\tfrac1{\ln2}\bigr), & b_1^{\mathrm A}<b\le b_2^{\mathrm A},\\[4pt]
 \kappa^{\mathrm A}(b), & b_2^{\mathrm A}<b\le b_3^{\mathrm A},\\[4pt]
 2+\tfrac32 b, & b_3^{\mathrm A}<b\le b_4^{\mathrm A},\\[4pt]
 1+2b-\mu^{\mathrm A}\ln2, & b_4^{\mathrm A}<b\le b_5^{\mathrm A},\\[4pt]
 2b-m_-\bigl(\mu^{\mathrm A}\bigr), & b>b_5^{\mathrm A} .
 \end{cases}
\end{align*}
In particular, $a_{\mathrm{add}}(b)\to2$ as $b\to0$ and $a_{\mathrm{add}}(b)=2b_2^{\mathrm A}\approx7.728$ on $[b_1^{\mathrm A},b_2^{\mathrm A}]$.
\end{proposition}

\begin{proof}
We split the proof at $b_2^{\mathrm A}$, where $a_{\mathrm{add}}(b_2^{\mathrm A})=2b_2^{\mathrm A}$. For $0<b\le b_2^{\mathrm A}$, the boundary is at or above $2b$, while for $b>b_2^{\mathrm A}$, it lies below $2b$. The two cases therefore use different rate formulas from \Cref{lem:EPhi}.

\emph{Case 1 ($0<b\le b_2^{\mathrm A}$).} We first exclude $b<a<2b$. In this regime $E>1$ requires $J_-(\mu,b)>1$, hence $\mu<b$. Then $\Phi\le\varphi_e^\ast=\mu\ln2$ by \Cref{lem:EPhi}(ii), so $\Phi>1$ requires $\mu>1/\ln2$. This would give $b>m_+(\mu)>b_2^{\mathrm A}$, a contradiction.

For $a\ge2b$, \Cref{lem:EPhi}(i) gives $E=J_-(\mu,a/2)$, so $E>1$ exactly when $a>2m_+(\mu)$. The other rate is $\Phi=\mu\ln2$ for $\mu\le2b$ and $\Phi=b+\Idiv{\mu}{b}$ for $\mu>2b$. These increasing branches meet at $2b\ln2$. Thus $\Phi>1$ is equivalent to $\mu>\nu^{\mathrm A}(b)$ for $0<b\le b_1^{\mathrm A}$ and to $\mu>1/\ln2$ for $b_1^{\mathrm A}<b\le b_2^{\mathrm A}$. At $b=b_1^{\mathrm A}$ the two limiting levels agree because $\nu^{\mathrm A}(b_1^{\mathrm A})=2b_1^{\mathrm A}=1/\ln2$.

Since $m_+$ is continuous and increasing, taking the infimum over admissible $\mu$ gives $2m_+\!(\nu^{\mathrm A}(b))$ for $0<b\le b_1^{\mathrm A}$ and $2m_+(1/\ln2)=2b_2^{\mathrm A}$ for $b_1^{\mathrm A}<b\le b_2^{\mathrm A}$. The first value exceeds $2b$ since $m_+(\nu^{\mathrm A}(b))>\nu^{\mathrm A}(b)>b$, and the second is at least $2b$, with equality at $b=b_2^{\mathrm A}$. As $b\to0$, the defining equation gives $\nu^{\mathrm A}(b)\to0$, hence $m_+(\nu^{\mathrm A}(b))\to1$ and $a_{\mathrm{add}}(b)\to2$.

\emph{Case 2 ($b>b_2^{\mathrm A}$).} At $a=2b$, the limiting level $\mu=1/\ln2$ gives $E>1$ and $\Phi=1$. Increasing $\mu$ slightly makes both inequalities strict, and they persist for $a$ just below $2b$ by continuity. Let $d=2b-a$ for $b<a<2b$. Since $E>1$ requires $\mu<b$, we restrict attention to this range. By \Cref{lem:EPhi}(ii), the minimum of $m+J_+(\mu,m)-d$ over $[d,b]$ occurs at $\max\{d,\mu/2\}$ and is at most $\varphi_e^\ast=\mu\ln2$. Thus $\Phi>1$ is equivalent to $\mu>\mu(d)$, where
\begin{align*}
 \Phi=\begin{cases}
 \mu\ln2-d, & d\le\mu/2,\\
 J_+(\mu,d), & d>\mu/2.
 \end{cases}
 \qquad
 \mu(d)=\begin{cases}
 (1+d)/\ln2, & d\le 1/(2\ln2-1),\\
 \mu_+(d), & d>1/(2\ln2-1).
 \end{cases}
\end{align*}
The two expressions for $\Phi$ agree at $\mu=2d$, where $\Phi=d(2\ln2-1)$. This gives the breakpoint in $\mu(d)$. By continuity and monotonicity of $E$ in $\mu$, both conditions hold for some $\mu$ exactly when $E(2b-d,b,\mu(d))>1$.

By the proof of \Cref{lem:EPhi}(ii), this exponent is the minimum of $g/2+J_-(\mu(d),b-g)$ over $[0,d]$, attained at $g=\min\{d,\max\{0,b-2\mu(d)\}\}$. As $d$ increases, the interval expands and $\mu(d)$ increases. The minimum decreases strictly while $\mu(d)<b$, since $b-g>\mu(d)$ at the minimizer, and is zero once $\mu(d)\ge b$. It therefore crosses $1$ exactly once.

For $b\ge b_4^{\mathrm A}$, we have $\mu^{\mathrm A}\ge b/2$ since $\Idiv{b/2}{b}=b(1-\ln2)/2\ge1$. Thus $\mu(d)=\mu^{\mathrm A}$ gives $g=0$ and $E=1$. The first branch of $\mu(d)$ gives $d=\mu^{\mathrm A}\ln2-1$ until $\mu^{\mathrm A}=1/(\ln2-1/2)$, equivalently $b=b_5^{\mathrm A}$. Beyond this point the second branch gives $d=m_-(\mu^{\mathrm A})$.

For $b_3^{\mathrm A}\le b\le b_4^{\mathrm A}$, the equations $E=b/2-\mu(d)\ln2=1$ and $\mu(d)=(1+d)/\ln2$ give $d=b/2-2$. Substitution shows that $0\le b-2\mu(d)\le d$ precisely over this range, so the minimum is attained at $g=b-2\mu(d)$ and $a=2+3b/2$.

Finally, for $b_2^{\mathrm A}<b<b_3^{\mathrm A}$, let $d_0=(b\ln2-2)/(2+\ln2)$. Then $0<d_0<1/(2\ln2-1)$ and $b-2\mu(d_0)=d_0$. At $d_0$ the minimum is $b/2-1-d_0<1$, with equality at $b=b_3^{\mathrm A}$. Hence the crossing occurs at $d<d_0$, where $g=d$ and $\mu(d)=(1+d)/\ln2$. The equation $d/2+\Idiv{\mu(d)}{b-d}=1$ is exactly the equation defining $\kappa^{\mathrm A}(b)$.

To see which root applies, let $u=(1+d)/\ln2$ for $0<d<b$. The derivative of $d/2+\Idiv{u}{b-d}$ is $z-1/2+\ln z/\ln2$, where $z=u/(b-d)$ increases strictly with $d$. This derivative is negative at the crossing since $z<1/2$, and the function tends to infinity as $d\uparrow b$. Thus the crossing is the smaller root in $d$ and the larger root in $a=2b-d$.
\end{proof}

\subsection{Boundary for retained edges}\label{sec:del-boundary-proof}

We derive an explicit upper bound on $a_{\mathrm{del}}(b)$ by bounding $K(a,b;\delta)$ from below.

Let $b_4^{\mathrm D}=23/4$ and $\mu^{\mathrm D}=\mu_+(2b)$. For $t=(\alpha,\beta,\gamma)$ with $0<\alpha\le1$ and $\beta,\gamma\ge1$, let $P=\alpha\beta$, $Q=\alpha\gamma$ and $R=\alpha\beta\gamma$. Define
\begin{align*}
 \mathcal T_1&=\{t:\alpha+P+Q\ge2\gamma,\ \alpha+P\ge R,\ \alpha+Q\ge R\},\\
 \mathcal T_2&=\{t:\alpha+P+Q\ge1+\gamma,\ R\le P+Q\le2\}.
\end{align*}
Let $J_i(a,b)$ be $J(0,0,0)$ in \Cref{lem:delete-connectivity} at $\delta=0$ with the supremum restricted to $\mathcal T_i$. For $b>2$ and $a>b+2$, define $H=\mu^{\mathrm D}\ln\alpha+\mu_-(\min\{a,2b\})\ln(\beta\gamma)$ and
\begin{align*}
 F_1(a,b;t)&=(a-b)(1-\alpha)+b(2-P-Q)+H,\\
 F_2(a,b;t)&=b(1-\alpha)+\tfrac a2(2-P-Q)+H.
\end{align*}
These are the values of $F$ in \eqref{eq:delete-F} at zero gaps and $\delta=0$ for $a\le2b$ and $a\ge2b+2$, respectively. Thus $J_i(a,b)=\sup_{t\in\mathcal T_i}F_i(a,b;t)$ in the corresponding ranges. For $b>2$, define
\begin{align}
 \kappa^{\mathrm D}(b)=\begin{cases}
 \inf\{a\ge 2b+2:\sup_{t\in\mathcal T_2}F_2(a,b;t)>1\}, & 2<b<b_4^{\mathrm D},\\
 \inf\{b+2<a\le 2b:\sup_{t\in\mathcal T_1}F_1(a,b;t)>1\}, & b\ge b_4^{\mathrm D}.
 \end{cases}
 \label{eq:delete-annulus-root}
\end{align}
For fixed $t\in\mathcal T_i$, $F_i$ is nondecreasing in $a$ on its range. For $F_1$, this follows from $\alpha\le1$ and the monotonicity of $\mu_-(a)$. For $F_2$, $P+Q\le2$ and $H$ is constant in $a$. The first infimum in \eqref{eq:delete-annulus-root} is finite since $t=(3/4,1,1)\in\mathcal T_2$ gives $F_2\to\infty$ as $a\to\infty$. We verify $J_1(2b,b)>1$ for $b\ge b_4^{\mathrm D}$ below.

\begin{lemma}[Joint Chernoff bound for deletion]\label[lemma]{lem:delete-joint}
Let $b>2$ and $a>\kappa^{\mathrm D}(b)$. Then $K(a,b;\delta)>1$ for all sufficiently small fixed $\delta>0$.
\end{lemma}

\begin{proof}
By \eqref{eq:delete-direct} and \eqref{eq:delete-F}, it suffices to show that $a/2>1$ and that for each admissible triple $(\xi,g,h)$ we can choose $t=(\alpha,\beta,\gamma)$ with $F(\xi,g,h;t)>1$.

\noindent\emph{Step 1. Reduction to the relevant gaps and common-neighbor intervals.} By \eqref{eq:delete-annulus-root}, $a>\kappa^{\mathrm D}(b)\ge b+2$. In particular, $a/2>1$. If $\xi+g+h>2$, taking $t=(1,1,1)$ gives $F=(\xi+g+h)/2>1$. It remains to consider $\xi+g+h\le2$.

Index $uz,uw,uy$ by $1,2,3$ as in \eqref{eq:delete-progress}. We omit braces and commas in the subscripts of $\lambda_S$. In $V_1$ the three common-neighbor intervals are $[-a,a-\xi]$, $[-a,h]$ and $[-\xi-g,a]$. After removing the gaps in \Cref{sec:delete-direct-proof}, the second and third intervals overlap on $[-\xi-g,-\xi]\cup[0,h]$, which lies in the first interval. On either side of this overlap, a segment of length $a-\xi-g-h$ contributes to two counts, $1$ and $2$ on the left and $1$ and $3$ on the right. The segment $(a-\xi,a]$ contributes only to count $3$.

In $V_2$ the intervals are $[-b,b-\xi]$, $[-b,b-a+h]$ and $[a-\xi-g-b,b]$, respectively. The last two are disjoint since $2(a-b)>\xi+g+h$. Let $d=a-2b$. Since $a-b>2\ge\xi+h$, the second interval lies in the first and has length $(h-d)^+$. The third has length $(\xi+g-d)^+$, of which $(g-d)^+$ lies in the first. Combining the lengths in the two communities gives
\begin{align*}
 \lambda_1&=\tfrac12\bigl(2b-\xi-(h-d)^+-(g-d)^+\bigr),\\
 \lambda_{12}&=\tfrac12\bigl(a-\xi-g-h+(h-d)^+\bigr),\\
 \lambda_{13}&=\tfrac12\bigl(a-\xi-g-h+(g-d)^+\bigr),\\
 \lambda_3&=\tfrac12\bigl(\xi+(\xi+g-d)^+-(g-d)^+\bigr),\qquad
 \lambda_{123}=\tfrac12(g+h).
\end{align*}
All other coefficients vanish.

\noindent\emph{Step 2. A lower bound for $F$.} For fixed weights, increasing the margin from zero to $\delta$ changes $F$ by $\Delta=\delta\ln(\alpha/(\beta\gamma))$.

\emph{Case (i). $b\ge b_4^{\mathrm D}$ and $a\le2b$.} Since $d\le0$, each positive part equals its argument. Substitution in \eqref{eq:delete-F} gives
\begin{align}
 2(F-F_1-\Delta)=(\alpha+P+Q-2\gamma)\xi+(\alpha+P-R)g+(\alpha+Q-R)h.
 \label{eq:delete-cancel}
\end{align}
The three coefficients on the right are nonnegative for $t\in\mathcal T_1$. Since $a>\kappa^{\mathrm D}(b)$, monotonicity gives $J_1(a,b)>1$. Choose $t\in\mathcal T_1$ with $F_1(a,b;t)>1$. Then \eqref{eq:delete-cancel} gives $F>1$ uniformly over the gaps for all sufficiently small fixed $\delta>0$.

\emph{Case (ii). $2<b<b_4^{\mathrm D}$.} Here $a>2b+2$, so $d>2$ and all three positive parts vanish. We obtain
\begin{align*}
 2(F-F_2-\Delta)=(\alpha+P+Q-1-\gamma)\xi+(P+Q-R)(g+h).
\end{align*}
Both coefficients are nonnegative for $t\in\mathcal T_2$. As in Case (i), $J_2(a,b)>1$ gives a choice of $t$ for which $F>1$ for all sufficiently small fixed $\delta>0$.

\emph{Case (iii). $b\ge b_4^{\mathrm D}$ and $a>2b$.} Here $T_-=\mu_-(2b)-\delta$. Let $s=\ln(5/2)$ and $q=\ln(25/18)$. Define
\begin{align*}
 S_\delta(b)=sT_--qT_+,\qquad R_\delta(b)=\frac{2b}{5}+T_-\ln\frac{208}{75}-T_+\ln\frac53.
\end{align*}
Using $t=(18/25,5/3,3/2)$ and the identity $x^+=x+(-x)^+$ gives
\begin{align*}
 F=S_\delta(b)+\tfrac7{25}d+\tfrac3{50}g-\tfrac6{25}(d-h)^+
       +\tfrac7{100}(d-g)^+-\tfrac14(d-\xi-g)^+.
\end{align*}
If $h\ge d$ or $\xi+g\ge d$, at least one of the two negative terms vanishes and the other is at least $-d/4$. Thus $F\ge S_\delta(b)+3d/100$.

If $h<d$ and $\xi+g<d$, all three positive parts in the formulas for $\lambda_S$ vanish. To eliminate $d$ and $\xi$ from $F$, we now require $\alpha(\beta+\gamma)=2$ and $\alpha(1+\beta+\gamma)=1+\gamma$. Taking $\alpha=3/5$ gives $\beta=26/15$ and $\gamma=8/5$. Substituting in \eqref{eq:delete-F} yields
\begin{align*}
 F=R_\delta(b)+\tfrac{21}{125}(g+h)\ge R_\delta(b).
\end{align*}

\noindent\emph{Step 3. Verification of the bounds.} We show that $S_0(b)$ and $R_0(b)$ exceed one for $b\ge b_4^{\mathrm D}$. For $m\ge23/2$, evaluating $\Idiv{\mu}{m}$ at $\mu=3m/5$ and $\mu=3m/2$ gives values greater than $7m/75$ and $m/10$, respectively, since $\ln(5/3)<23/45$ and $\ln(3/2)>2/5$. Both bounds exceed one. Thus $3m/5<\mu_-(m)<m<\mu_+(m)<3m/2$. Implicit differentiation gives $\mu_\pm'(m)=(z-1)/\ln z$ for $z=\mu_\pm(m)/m$. This ratio increases with $z$, so $3/4<\mu_-'(m)<1<\mu_+'(m)<5/4$. Consequently, for every fixed $\delta$,
\begin{align*}
 S_\delta'(b)&>\tfrac32\ln(5/2)-\tfrac52\ln(25/18)>0,\\
 R_\delta'(b)&>\tfrac25+\tfrac32\ln(208/75)-\tfrac52\ln(5/3)>0.
\end{align*}

It remains to check $b=23/4$. To bound the logarithms, we integrate the geometric series for $(1-z^2)^{-1}$ to obtain, for $0<z<1$,
\begin{align*}
 0<\ln\frac{1+z}{1-z}-2\sum_{j=0}^{9}\frac{z^{2j+1}}{2j+1}
 <\frac{2z^{21}}{21(1-z^2)}.
\end{align*}
Using $z=|x-1|/(x+1)$ to bound $|\ln x|$, we obtain $\Idiv{7.050}{11.5}>1$ and $\Idiv{16.619}{11.5}>1$. Hence $\mu_-(11.5)>7.050$ and $\mu_+(11.5)<16.619$. The same bound gives $s>0.91629$, $q<0.32851$, $\ln(208/75)>1.02000$ and $\ln(5/3)<0.51083$. Substitution yields
\begin{align*}
 \min\{S_0(23/4),R_0(23/4)\}>1.0003.
\end{align*}
At $a=2b$, the weights $t=(18/25,5/3,3/2)$ belong to $\mathcal T_1$ and give $F_1(2b,b;t)=S_0(b)>1$, as required in \eqref{eq:delete-annulus-root}. For $a>2b$ and $b\ge b_4^{\mathrm D}$, continuity gives $S_\delta(b)>1$ and $R_\delta(b)>1$ for all sufficiently small fixed $\delta>0$. By Step~2, every gap triple admits weights with $F>1$. Since $\sup_t F$ is lower semicontinuous on the compact domain in \eqref{eq:delete-direct}, its minimum exceeds one. Together with $a/2>1$, this proves $K(a,b;\delta)>1$.
\end{proof}

We next derive a bound valid for every $b>0$ by considering only the edge between consecutive vertices of the same community. For $b>b_3^{\mathrm D}$, we combine this bound with \Cref{lem:delete-joint}.

\begin{proposition}[Explicit deletion boundary]\label[proposition]{prop:del-boundary}
Let $\rho=\tfrac12-\ln(3/2)$ and $\sigma=1-\ln2$. Define the four breakpoints by the following equations, taking the unique positive roots in the first two.
\begin{align*}
 b_1^{\mathrm D}+\sigma\mu_+(2b_1^{\mathrm D})=1,\quad
 b_2^{\mathrm D}+\rho\mu_+(2b_2^{\mathrm D})=1,\quad
 b_3^{\mathrm D}=\tfrac12 m_-(\rho^{-1}),\quad b_4^{\mathrm D}=\tfrac{23}{4}.
\end{align*}
Let $b>0$ and $\mu^{\mathrm D}=\mu_+(2b)$. For $b>b_3^{\mathrm D}$, let $\kappa^{\mathrm D}(b)$ be defined by \eqref{eq:delete-annulus-root}. Define
\begin{align*}
 \overline{a}_{\mathrm{del}}(b)=\begin{cases}
 2+2\mu^{\mathrm D}\ln2, & 0<b\le b_1^{\mathrm D},\\[3pt]
 2b+(1-b)m_+\!\left(\dfrac{\mu^{\mathrm D}}{1-b}\right), & b_1^{\mathrm D}<b\le b_2^{\mathrm D},\\[5pt]
 3+3\mu^{\mathrm D}\ln(3/2)-b, & b_2^{\mathrm D}<b\le b_3^{\mathrm D},\\[3pt]
 \min\{m_+(\mu^{\mathrm D})-b,\kappa^{\mathrm D}(b)\}, & b>b_3^{\mathrm D}.
 \end{cases}
\end{align*}
If $a>\overline{a}_{\mathrm{del}}(b)$, then $K(a,b;\delta)>1$ for all sufficiently small fixed $\delta>0$. Consequently, deletion alone recovers the two communities with high probability. In particular, $a_{\mathrm{del}}(b)\le \overline{a}_{\mathrm{del}}(b)$.
\end{proposition}

\begin{proof}
\noindent\emph{Step 1. The bound from consecutive vertices.} Let $a>\max\{2,b\}$. Taking $\beta=\gamma=1$ in \eqref{eq:delete-F} leaves only the count for $uz$. All three gaps lie in its common-neighbor interval in $V_1$. After removing them, the mean coefficient is $m(\xi)-(g+h)/2$, where $m(\xi)=a-\xi+(b-\xi/2)^+$. Hence
\begin{align*}
 F(\xi,g,h;(\alpha,1,1))=\frac{\xi}{2}+T_+\ln\alpha-m(\xi)(\alpha-1)+\frac{\alpha(g+h)}{2}.
\end{align*}
Dropping the last term and maximizing over $0<\alpha\le1$ gives $\xi/2+J_-(T_+,m(\xi))$. For $\xi>2$, the gap alone gives $\xi/2>1$. Thus a sufficient condition for $K>1$ is
\begin{align*}
 K_{\mathrm{consec}}(a,b;\delta)=\min_{0\le\xi\le2}\left\{\frac{\xi}{2}+J_-(T_+,m(\xi))\right\}>1.
\end{align*}

To find the direct bound $D(b)$, we solve $K_{\mathrm{consec}}(a,b;0)=1$ for $a$. At $\delta=0$, the function being minimized is $f(\xi)=\xi/2+J_-(\mu^{\mathrm D},m(\xi))$. It is convex since $m$ is convex and $J_-(\mu^{\mathrm D},\cdot)$ is convex and nondecreasing. Where $m(\xi)\le\mu^{\mathrm D}$, the derivative is $1/2$. Elsewhere, away from $2b$,
\begin{align*}
 f'(\xi)=
 \begin{cases}
 -1+3\mu^{\mathrm D}/(2m(\xi)),&\xi<2b,\\
 -1/2+\mu^{\mathrm D}/m(\xi),&\xi>2b.
 \end{cases}
\end{align*}
The minimum cannot equal one at $\xi=2$, since this would require $m(2)\le\mu^{\mathrm D}$ and hence a positive left derivative. We consider the four possible locations of the minimum.

\emph{Case (i). $2b<\xi<2$.} Solving $f'(\xi)=0$ on this branch gives $m(\xi)=2\mu^{\mathrm D}$. Since $\Idiv{\mu^{\mathrm D}}{2\mu^{\mathrm D}}=\sigma\mu^{\mathrm D}$, the equation $f(\xi)=1$ gives $\xi=2-2\sigma\mu^{\mathrm D}$ and $D(b)=2+2\mu^{\mathrm D}\ln2$. The condition $\xi>2b$ is equivalent to $b<b_1^{\mathrm D}$.

\emph{Case (ii). $\xi=2b$.} The left derivative is nonpositive and the right derivative is nonnegative precisely when $3\mu^{\mathrm D}/2\le m(2b)\le2\mu^{\mathrm D}$. Since $m(2b)=a-2b$, the equation $f(2b)=1$ becomes $\Idiv{\mu^{\mathrm D}}{a-2b}=1-b$. The two endpoint values of the divergence are $\rho\mu^{\mathrm D}$ and $\sigma\mu^{\mathrm D}$, so this case occurs for $b_1^{\mathrm D}\le b\le b_2^{\mathrm D}$. By homogeneity of $I$,
\begin{align*}
 D(b)=2b+(1-b)m_+\left(\frac{\mu^{\mathrm D}}{1-b}\right).
\end{align*}

\emph{Case (iii). $0<\xi<2b$.} Here $f'(\xi)=0$ gives $m(\xi)=3\mu^{\mathrm D}/2$. Thus $f(\xi)=1$ gives $\xi=2-2\rho\mu^{\mathrm D}$ and $D(b)=3+3\mu^{\mathrm D}\ln(3/2)-b$. This location lies in $(0,2b)$ precisely for $b_2^{\mathrm D}<b<b_3^{\mathrm D}$.

\emph{Case (iv). $\xi=0$.} The equation $f(0)=1$ gives $a+b=m_+(\mu^{\mathrm D})$. The right derivative is nonnegative if and only if $m_+(\mu^{\mathrm D})\le3\mu^{\mathrm D}/2$, or equivalently $\rho\mu^{\mathrm D}\ge1$. Thus $D(b)=m_+(\mu^{\mathrm D})-b$ for $b\ge b_3^{\mathrm D}$.

The first three breakpoints are unique since $\mu^{\mathrm D}=\mu_+(2b)$ increases continuously from zero to infinity, and the adjacent formulas agree at the breakpoints. Each expression for $D(b)$ exceeds $\max\{2,b\}$. In Case (i), $D(b)>2$ and $b<b_1^{\mathrm D}<1$. In Case (ii), $\sigma\mu^{\mathrm D}\ge1-b$ and $\sigma<1/2$, so $D(b)\ge2b+3\mu^{\mathrm D}/2>2$. In Case (iii), $\mu^{\mathrm D}>2b$ and $3\ln(3/2)>1$ give $D(b)>3+b$. In Case (iv), $D(b)>\mu^{\mathrm D}-b>\max\{b,1/(2\rho)\}$.

At each minimizer we have $m(\xi)>\mu^{\mathrm D}$. Increasing $a$ above $D(b)$ therefore increases $f$ strictly at these points and cannot decrease it elsewhere. Hence $K_{\mathrm{consec}}(a,b;0)>1$, and continuity gives $K_{\mathrm{consec}}(a,b;\delta)>1$ for all sufficiently small fixed $\delta>0$.

\noindent\emph{Step 2. Combining the bounds.} For every $b>0$, Step~1 gives $K>1$ whenever $a>D(b)$. For $b>b_3^{\mathrm D}$, \Cref{lem:delete-joint} also gives $K>1$ whenever $a>\kappa^{\mathrm D}(b)$. Either condition suffices, so in this range we obtain
\begin{align*}
 \overline a_{\mathrm{del}}(b)=\min\{D(b),\kappa^{\mathrm D}(b)\}
 =\min\{m_+(\mu^{\mathrm D})-b,\kappa^{\mathrm D}(b)\}.
\end{align*}
\Cref{lem:delete-connectivity} gives exact recovery. Taking the infimum over $a$ gives $a_{\mathrm{del}}(b)\le\overline a_{\mathrm{del}}(b)$.
\end{proof}

\subsection{Asymptotic recovery boundary}\label{sec:asymptotic-boundary-proof}

\begin{lemma}\label[lemma]{lem:range_mu_-+}
For any fixed $m>92$ the equation $\Idiv{\mu}{m}=1$ has two roots $\mu_-(m)\in(0,m)$ and $\mu_+(m)\in(m,\infty)$, and they satisfy
\begin{align*}
 \mu_-(m)\in(m-\sqrt{2m}-1,m-\sqrt{2m}+1),\quad 
 \mu_+(m)\in(m+\sqrt{2m}-1,m+\sqrt{2m}+1).
\end{align*}
\end{lemma}

\begin{proof}
The two roots exist and are unique by the monotonicity of $\Idiv{\mu}{m}$. It suffices to check four signs of $\Idiv{\mu}{m}-1$ at $\mu=m\pm\sqrt{2m}\pm1$.

Let $\mu=m+\delta$ and $h(u)=(1+u)\ln(1+u)-u$. Then $\Idiv{m+\delta}{m}=mh(\delta/m)$. For $m\ge12$ the four points satisfy $|\delta|\le\sqrt{2m}+1\le m/2$ and $|u|\leq\tfrac12$. Since $h(0)=h'(0)=0$, $h''(0)=1$, $h'''(0)=-1$ and $|h^{(4)}(u)|=2(1+u)^{-3}\le16$ on $|u|\le\frac12$, applying Taylor's expansion on $h(u)$ at $u=0$ gives
\begin{align*}
 \Idiv{m+\delta}{m}=\frac{\delta^2}{2m}-\frac{\delta^3}{6m^2}+\theta, \quad |\theta|\le\frac{2\delta^4}{3m^3}.
\end{align*}
Substituting $\delta=s\sqrt{2m}+C$ with $s\in\{+1,-1\}$ and $|C|\le1$, and using
\begin{align*}
 \frac{\delta^2}{2m}=1+sC\sqrt{\frac2m}+\frac{C^2}{2m},
 \quad
 \frac{\delta^3}{6m^2}=\frac s3\sqrt{\frac2m}+\frac Cm+\frac{sC^2\sqrt2}{2m^{3/2}}+\frac{C^3}{6m^2},
\end{align*}
we obtain that
\begin{align*}
 \Idiv{m+\delta}{m}-1=s\Bigl(C-\frac13\Bigr)\sqrt{\frac2m}+\rho, \quad \rho=\Bigl(\frac{C^2}{2}-C\Bigr)\frac1m-\frac{sC^2\sqrt2}{2m^{3/2}}-\frac{C^3}{6m^2}+\theta.
\end{align*}
For $m\ge8$ we have $|\delta|\le\frac54\sqrt{2m}$, so $|\theta|\le\frac23\bigl(\frac54\bigr)^4\frac{(2m)^2}{m^3}\le\frac{6.6}{m}$, and the first three terms of $\rho$ are at most $\frac{3}{2m}$, $\frac{\sqrt2}{2m}$ and $\frac1{6m}$ in absolute value, from which $|\rho|\le\frac9m$.

Finally $m>92$ gives $\frac23\sqrt{\frac2m}>\frac9m$. Evaluating the display at the four points, each time with $|\rho|\le\frac9m$,
\begin{align*}
 \Idiv{m+\sqrt{2m}+1}{m}-1 &\ge \frac23\sqrt{\frac2m}-\frac9m>0,\\
 \Idiv{m+\sqrt{2m}-1}{m}-1 &\le -\frac43\sqrt{\frac2m}+\frac9m<0,\\
 \Idiv{m-\sqrt{2m}+1}{m}-1 &\le -\frac23\sqrt{\frac2m}+\frac9m<0,\\
 \Idiv{m-\sqrt{2m}-1}{m}-1 &\ge \frac43\sqrt{\frac2m}-\frac9m>0 .
\end{align*}
\end{proof}

\begin{corollary}[Asymptotic boundary]\label[corollary]{cor:all}
Let $c_1=(2+2\sqrt2)/3$ and $c_2=\sqrt{2c_1[1-(c_1-\sqrt2)^2]}/3$. For all sufficiently large $b$, $a_{\mathrm{rep}}(b)=\overline a_{\mathrm{del}}(b)=a_{\mathrm{del}}(b)$. As $b\to\infty$,
\begin{align*}
 a_{\mathrm{add}}(b)=b+2\sqrt{2b}+O(1),\qquad a_{\mathrm{del}}(b)=b+c_1\sqrt b+c_2 b^{1/4}+O(1).
\end{align*}
\end{corollary}

\begin{proof}
By \Cref{lem:range_mu_-+}, $\mu_\pm(m)=m\pm\sqrt{2m}+O(1)$ as $m\to\infty$. For $m=m_\pm(y)$ we have $y=\mu_\mp(m)=m\mp\sqrt{2m}+O(1)$, so $\sqrt m=\sqrt y+O(1)$ and hence $m_\pm(y)=y\pm\sqrt{2y}+O(1)$. For $b\ge b_5^{\mathrm A}$, substituting $\mu^{\mathrm A}=b-\sqrt{2b}+O(1)$ gives $a_{\mathrm{add}}=2b-m_-(\mu^{\mathrm A})=2b-\mu^{\mathrm A}+\sqrt{2\mu^{\mathrm A}}+O(1)=b+2\sqrt{2b}+O(1)$.

To bound $a_{\mathrm{del}}$ from below, take $b>2$ and evaluate \eqref{eq:delete-direct} at $\xi=g=h=0$. For $b<a\le2b$, the only nonzero coefficients are $\lambda_1=a-b$ and $\lambda_{12}=\lambda_{13}=b$. Let $A=a-b$, $z=\max\{b,\mu_-(a)\}$, $X=\mu^{\mathrm D}-2z$ and $x=\min\{A,X\}$. Whenever $X>0$, we have $x+2z\le T_+$ and $z\ge T_-$. Since $\ln\alpha\le0$ and $\ln(\beta\gamma)\ge0$, it follows that
\begin{align*}
 T_+\ln\alpha+T_-\ln(\beta\gamma)\le x\ln\alpha+z\ln P+z\ln Q.
\end{align*}
Maximizing the terms in $\alpha,P,Q$ separately and using $\sup_{v>0}\{y\ln v-m(v-1)\}=\Idiv{y}{m}$ gives
\begin{align*}
 K(a,b;\delta)\le \Idiv{x}{A}+2\Idiv{z}{b}=:G(a,b).
\end{align*}
For fixed $b$, $G$ is nondecreasing in $a$ while $X>0$. Indeed, $z$ is nondecreasing and $z\ge b$. The first term vanishes for $A\le X$ and increases thereafter as $A$ increases and $X$ is nonincreasing.

Now let $A=c_1\sqrt b+u b^{1/4}$, with $u$ in a fixed closed interval about $c_2$ contained in $(0,\infty)$. The root expansions give $\mu^{\mathrm D}=2b+2\sqrt b+O(1)$ and $\mu_-(a)=b+(c_1-\sqrt2)\sqrt b+u b^{1/4}+O(1)$. Thus $z=\mu_-(a)>b$ and $A-X=3u b^{1/4}+O(1)$, so $0<X<A$ for large $b$. Using the expansion $\Idiv{m+y}{m}=y^2/(2m)+O(|y|^3/m^2)$ for $|y|=o(m)$ gives, uniformly in $u$,
\begin{align*}
 G(a,b)=\frac{9u^2}{2c_1}+(c_1-\sqrt2)^2+O(b^{-1/4}).
\end{align*}
The leading expression equals one at $u=c_2$ and has positive derivative there. Since $G$ is continuous and strictly increasing in this interval, the unique solution $a_0$ of $G(a_0,b)=1$ there satisfies $a_0=b+c_1\sqrt b+c_2 b^{1/4}+O(1)$. For every $b<a\le a_0$ and every $\delta>0$, we have $K(a,b;\delta)\le G(a,b)\le1$. Hence $a_{\mathrm{del}}(b)\ge a_0$.

For $a$ just above $a_0$ in the same interval, choose $\alpha=X/A$ and $\beta=\gamma=z/(b\alpha)$. These weights attain the three separate maxima at $\delta=0$. They tend to $(1,1,1)$, where the three gap coefficients in \eqref{eq:delete-cancel} are strictly positive. Thus $t\in\mathcal T_1$ for large $b$, and $J_1(a,b)\ge F_1(a,b;t)=G(a,b)>1$. By \eqref{eq:delete-annulus-root} and \Cref{prop:del-boundary},
\begin{align*}
 a_0\le a_{\mathrm{del}}(b)\le\overline a_{\mathrm{del}}(b)\le\kappa^{\mathrm D}(b)\le a_0.
\end{align*}
Since $c_1<2\sqrt2$, \eqref{eq:repair-boundary} gives $a_{\mathrm{rep}}(b)=a_{\mathrm{del}}(b)$ for all sufficiently large $b$.
\end{proof}

\section{More than two communities}\label{sec:k}

Let $k\ge2$ be fixed, and let each community contain $n/k$ vertices. We retain the radii $r_s=a\log n/n$ and $r_d=b\log n/n$ with $a>b>0$. Each community contributes $\ell\log n/k$ vertices on average to an arc of scaled length $\ell$. Summing the overlap lengths as in \Cref{lem:profiles} gives
\begin{align*}
 c_s^{(k)}(\xi)&=\tfrac1k(2a-\xi)^++\tfrac{k-1}{k}(2b-\xi)^+,\\
 c_d^{(k)}(\xi)&=\tfrac2k\min\{2b,(a+b-\xi)^+\}+\tfrac{k-2}{k}(2b-\xi)^+.
\end{align*}
For a cross-community pair, the last term $h_k(\xi)=(k-2)(2b-\xi)^+/k$ accounts for common neighbors outside the two endpoint communities. They can contribute to the count when $b<\xi<2b$, even though the endpoints are non-adjacent.

For $b<\xi<a+b$, let $\ell$ and $t_0$ be as in \Cref{lem:false}.

\begin{lemma}[Common neighborhoods in the $k$-community model]\label[lemma]{lem:k-counts}
Let $\mu,\delta>0$ be fixed.
\begin{enumerate}
\item[(i)] If $u$ and $v$ are non-adjacent and belong to the same community, then $W(u,v)$ induces a complete subgraph.
\item[(ii)] The cross-community profile is nonincreasing on $[0,b]$, with $c_d^{(k)}(0)=2b$ and $c_d^{(k)}(b)=(2\min\{2b,a\}+(k-2)b)/k$. With high probability the delete stage removes every cross-community edge when $T_+=\mu_+(2b)+\delta$ and
\begin{align*}
 T_-=\begin{cases}
 \mu_-\bigl(c_d^{(k)}(b)\bigr)-\delta,&c_d^{(k)}(b)>1,\\
 0,&c_d^{(k)}(b)\le1.
 \end{cases}
\end{align*}
\item[(iii)] The coverage exponent is
\begin{align*}
 E_k(a,b,\mu)=\min_{0\le g\le a}\left\{\frac gk+J_-\bigl(\mu,c_s^{(k)}(a+g)\bigr)\right\}.
\end{align*}
If $E_k>1$, then with high probability each vertex gains a same-community neighbor on each side. For $a\ge2b$, we have $E_k=J_-(\mu,a/k)$, so $E_k>1$ if and only if $a>km_+(\mu)$.
\item[(iv)] For $b<\xi<a+b$, define
\begin{align*}
 \varphi_k(\xi)&=\frac{t_0}{k}+J_+\left(\mu,\frac{2\ell-t_0}{k}+h_k(\xi)\right) \quad\text{if }t_0<2\ell,\\
 \varphi_{e,k}(\xi)&=\frac{\ell}{k}+J_+\left(\mu,\frac{\ell}{k}+h_k(\xi)\right).
\end{align*}
Set $\varphi_k(\xi)=+\infty$ when $t_0\ge2\ell$. The add stage inserts no cross-community edge with high probability if
\begin{align*}
 \Phi_k(a,b,\mu)=\inf_{b<\xi<a+b}\min\{\varphi_k(\xi),\varphi_{e,k}(\xi)\}>1.
\end{align*}
\end{enumerate}
\end{lemma}

\begin{proof}
(i) Let $u,v\in V_1$ have scaled coordinates $0,\xi$ with $\xi>a$. Common neighbors in $V_1$ lie in $[\xi-a,a]$, of length at most $a$. All other common neighbors lie in $[\xi-b,b]$, of length at most $b$, so any two of them are adjacent even if they belong to different communities. A pair with one vertex from each group has separation at most $a+b-\xi<b$. Empty intervals contribute no pairs.

(ii) Both terms in $c_d^{(k)}$ are nonincreasing, and substitution gives the stated endpoint values. Conditional on the endpoint positions, the mean count of a cross-community edge lies between $(1-k/n)c_d^{(k)}(b)\log n$ and $2b\log n$. The factor $1-k/n$ accounts for the one excluded endpoint in each of two communities. As in \Cref{sec:deletion-window-details}, the fixed margin and \Cref{prop:tails} bound the survival probability by $2n^{-1-\eta}$ for some $\eta>0$ and all sufficiently large $n$. When $T_-\le0$, only the upper tail is needed. There are at most $n^2/2$ pairs, each within cross-community range with probability $2b\log n/n$, so the probability that any cross-community edge survives is at most $2b n^{-\eta}\log n$.

(iii) Fix a vertex and a direction. Let $G$ be the distance beyond $a$ to the nearest same-community candidate in $(a,2a)$, with $G=+\infty$ if there is none. For $0\le g\le a$, we have $\Pr(G\ge g)=(1-g\log n/n)^{n/k-1}$. Conditional on $G=g<a$, the empty gap $(a,a+g)$ is disjoint from the common-neighbor interval $[g,a]$ in the vertex's own community. The $n/k-2$ remaining vertices in that community are uniform outside the gap, and all other communities are unaffected. Thus the conditional mean count is at least $(1-2k/n)c_s^{(k)}(a+g)\log n$. By part (i), the candidate is added whenever its count reaches $\mu\log n$.

As in \Cref{sec:coverage-details}, the density of $G$ on $(0,a)$ is at most $(\log n/k)n^{-g/k+2g/n}$. Since $J_-(\mu,\cdot)$ is $1$-Lipschitz and $c_s^{(k)}(a+g)\le a$, integrating the lower-tail bound, adding $\Pr(G\ge a)$ and summing over both sides of all vertices gives
\begin{align*}
 \Pr(\text{coverage fails})
 \le 2\left(1+\frac{a\log n}{k}\right)n^{1-E_k+(2k+2)a/n}.
\end{align*}
Here $E_k\le a/k$ by taking $g=a$. The bound tends to zero if $E_k>1$.

If $a\ge2b$, then $c_s^{(k)}(a+g)=(a-g)/k$. The derivative of the expression minimized in $E_k$ is $\mu/(a-g)$ when $(a-g)/k>\mu$ and $1/k$ otherwise. The minimum is therefore attained at $g=0$, and \eqref{eq:rate-roots} gives the stated equivalence.

(iv) Let $u\in V_1$, $v\in V_2$ and $W_i=W(u,v)\cap V_i$. Each of $W_1,W_2$ has an available interval of length $\ell$. The remaining communities contribute an independent binomial count of mean $h_k(\xi)\log n$. We use the necessary condition that $W_1\cup W_2$ induces a complete subgraph, while counting all common neighbors toward $\mu\log n$. For $k>2$, this may overestimate the probability of a false addition.

If both $W_1$ and $W_2$ are nonempty, the two extreme gaps in \Cref{sec:false-details} have total length $w\ge t_0$ and $w<2\ell$ almost surely. Their vacancy exponent is $w/k$, and the remaining mean coefficient is $(2\ell-w)/k+h_k(\xi)$. The sum of the vacancy and upper-tail exponents is nondecreasing in $w$, giving $\varphi_k$ at $w=t_0$. If one endpoint community contributes no common neighbor, its vacancy exponent is $\ell/k$ and the remaining mean coefficient is $\ell/k+h_k(\xi)$, giving $\varphi_{e,k}$. The uniform tail estimate and union bound in \Cref{sec:false-details} apply with $n/k-1$ candidates in each endpoint community and the independent additional count. For $\xi\ge a+b$ the common neighborhood is empty almost surely.
\end{proof}

Define
\begin{align*}
 a_{\mathrm{add},k}(b)=\inf\{a>b:\ \exists\,\mu>0\text{ such that }E_k(a,b,\mu)>1\text{ and }\Phi_k(a,b,\mu)>1\}.
\end{align*}
For $k=2$ this is $a_{\mathrm{add}}(b)$.

\begin{proposition}[Comparison with the two-community boundary]\label[proposition]{prop:k}
Let $k\ge2$ and $0<b\le\tfrac{k}{2}b_2^{\mathrm A}$. Then
\begin{align*}
 a_{\mathrm{add},k}(b)\ge\frac{k}{2}a_{\mathrm{add}}\left(\frac{2b}{k}\right).
\end{align*}
Equality holds for $k=2$ throughout this range and for every $k>2$ when $k/2<b\le\tfrac{k}{2}b_2^{\mathrm A}$.
\end{proposition}

\begin{proof}
Let $a'=2a/k$, $b'=2b/k$ and $\xi'=2\xi/k$. Under this substitution, $\ell$ and $t_0$ scale by $2/k$. Omitting $h_k(\xi)$ in both false-addition bounds therefore gives exactly the two-community expressions at $(a',b',\xi')$. Since $J_+(\mu,\cdot)$ is nonincreasing, we have
\begin{align*}
 \Phi_k(a,b,\mu)\le\Phi(a',b',\mu).
\end{align*}
For $\xi\ge2b$ the expressions agree pointwise. Thus equality holds whenever restricting the infimum for $\Phi_k$ to this range leaves its value unchanged.

\noindent\emph{Step 1. Excluding $b<a<2b$.} Suppose that $E_k>1$ and $\Phi_k>1$ in this range. Let $x=(a-b)/k$ and $y=(2b-a)/k$, so $2x+2y=b'\le b_2^{\mathrm A}$. Taking $g=ky$ in $E_k$ and $\xi=2a-b$ in $\varphi_k$ gives
\begin{align*}
 E_k\le y+J_-(\mu,2x),\qquad
 \Phi_k\le J_+\bigl(\mu,2y+(k-2)(y-x)^+\bigr).
\end{align*}
If $y\ge1$, then $x<1$ since $b_2^{\mathrm A}<4$. At $g=k$ the mean coefficient in $E_k$ is $2x+k(y-1)$, so $E_k>1$ requires $\mu<2x+k(y-1)$. The mean in the bound for $\Phi_k$ is $ky-(k-2)x$, which exceeds this quantity by $k(1-x)>0$. This contradicts $\Phi_k>1$.

Suppose $y<1$. Then $E_k>1$ implies $\mu<2x$. At $\xi=a+b-k\mu/2>2b$ we have $\ell=k\mu/2$ and $h_k(\xi)=0$. Thus $\varphi_{e,k}(\xi)=\mu\ln2$ gives $\Phi_k\le\mu\ln2$, so $\mu>v:=1/\ln2$. Since $2x\le b_2^{\mathrm A}-2y$,
\begin{align*}
 E_k\le y+J_-(v,b_2^{\mathrm A}-2y).
\end{align*}  
The right-hand side is convex in $y$ and equals one at $y=0$. At $y=3/4$ it is less than one, since $b_2^{\mathrm A}<3.9$ and $J_-(v,2.4)<1/4$. Hence $E_k>1$ requires $y>3/4$. But then $2y>1.5$ and $\mu<2x<2.4$, so $\Phi_k\le J_+(2.4,1.5)<1$, again a contradiction.

\noindent\emph{Step 2. Comparing the boundaries.} For $a\ge2b$, \Cref{lem:k-counts}(iii) gives $E_k(a,b,\mu)=E(a',b',\mu)$. Every feasible pair $(a,\mu)$ thus yields a feasible pair $(a',\mu)$ for the two-community conditions. Taking infima gives the lower bound.

Now suppose $b'>1$. By \Cref{prop:add-boundary}, $a_{\mathrm{add}}(b')=2b_2^{\mathrm A}$. For any $a>kb_2^{\mathrm A}$, we have $a>2b$. Choose $\mu>1/\ln2$ sufficiently close to $1/\ln2$ that $m_+(\mu)<a/k$ and $\mu<2b'$. Then $E_k>1$ and $\Phi(a',b',\mu)=\mu\ln2>1$ by \Cref{lem:EPhi}(i). It remains to consider $b<\xi<2b$, where
\begin{align*}
 \ell\ge\min\{2b,a-b\}>k,\qquad t_0\ge\min\{2b,2a-3b\}>k,
\end{align*}
since $2b>k$, $a-b>a/2>k$ and $2a-3b>a/2$. Hence both vacancy terms exceed one by a fixed positive margin throughout this interval. Thus $\Phi_k>1$ for the same $\mu$. Taking the infimum over $a>kb_2^{\mathrm A}$ proves equality.
\end{proof}

\section{Numerical experiments}\label{sec:experiments}

\subsection{Synthetic data}\label{sec:simulations}

We varied $b$ from $0.5$ to $12$ in steps of $0.5$ and $a>b$ in steps of $0.25$. At each $(a,b)$, we generated $51$ independent graphs from the two-community GBM with $n=8{,}000$ vertices. We ran \Cref{alg:main} and deletion alone on the same graphs with $\delta=0.3$ in \eqref{eq:T-+}. For the add stage, we chose $\mu\in\{0.3,0.4,\ldots,7.9\}$ to maximize $\min\{E(a,b,\mu),\Phi(a,b,\mu)\}$ without using the planted labels. We counted a trial as successful when the connected components coincided with the two planted communities.

For \Cref{fig:recovery-frequency}(c), let $M=m_+(\mu_+(2b))$. On the displayed range, the curve for \citet[Theorem~8]{gbm2023} is $1+M$, obtained by requiring the retained interval starting at zero to have scaled length greater than $2$. For $b\ge1$, the zero-query condition of \citet[Theorem~4.2]{chien2020} requires $a>2b$ and $\mu_-(a+b-2)>\mu_+(2b)$, giving the boundary $\max\{2b,2+M-b\}$. For $b<1$, their Theorem~4.3 replaces $a+b-2$ by $a-1$, so the two curves coincide.

\Cref{fig:recovery-frequency} compares the observed recovery frequencies with the sufficient boundaries as $\delta\downarrow0$. The repair curve takes the smaller of the two bounds in \eqref{eq:repair-boundary}, whereas the simulations use the same rule for choosing $\mu$ throughout. In each column, the endpoint colors extend beyond the tested range of $a$. Graph repair improved recovery for $1.5\le b\le5$. At $(a,b)=(10,4)$, repair succeeded in $50$ of $51$ trials and deletion alone in none. Deletion alone performed better at $b=0.5$ and $b=1$, while the two methods had similar recovery transitions for $b\ge6$.

\subsection{Real networks}\label{sec:realdata}

We tested whether adding edges after deletion improves spectral clustering on Polblogs \citep{adamic2005blogs} and Amazon Photo and Computers \citep{shchur2018pitfalls}. We removed self-loops, treated edges as undirected and kept the largest connected component. We used no product features. We replaced the connected-component step in \Cref{alg:main} with spectral clustering and used the same clustering procedure on the original graph and after deletion alone.

Since the GBM radii are unknown, we chose the deletion window from the observed common-neighbor counts. Let $q_j$ be the $j$th decile of the counts over edges, rounded down. We removed edges with counts in $[q_j,q_{j+1})$ for one $j\in\{1,2,3\}$. We then joined non-adjacent pairs with $C(u,v)\ge w$ and edge density at least $\rho$ in $W(u,v)$, using the original graph for both tests. We tested $w\in\{4,6,10\}$. The clique rule fixes $\rho=1$. To allow missing edges among common neighbors, we also tested a variant that selects $\hat\rho$ from $\{0.6,0.75,0.9,1\}$.

For $k=2$, we split the generalized Fiedler vector at zero or its median. For $k>2$, we applied $k$-means to the normalized rows of the matrix formed by the leading $k$ eigenvectors of $D_G^{-1/2}G D_G^{-1/2}$. In each of $30$ stratified splits, we used $\max\{2,\lfloor0.2|V_j|\rfloor\}$ labeled vertices per class $V_j$ for calibration. We chose the window that maximized calibration accuracy for deletion alone and held it fixed for both repair variants. We used the same criterion to select the addition thresholds, the splitting rule and the one-to-one mapping from clusters to classes. We evaluated these choices on the remaining vertices.

\begin{table}[htbp]
\centering
{\small
\setlength{\tabcolsep}{6pt}
\begin{tabular}{lrrrrrr}
\toprule
Dataset & $n$ & $k$ & Spectral & Deletion & OURS ($\rho=1$) & OURS ($\rho=\hat\rho$)\\
\midrule
Polblogs & 1,222 & 2 & 91.50 & 91.82 & 92.09 & \textbf{94.71} \\
Amazon Photo & 7,487 & 8 & 57.78 & 59.38 & 59.63 & \textbf{59.94} \\
Amazon Computers & 13,381 & 10 & 63.10 & \textbf{67.68} & 67.61 & 67.61 \\
\bottomrule
\end{tabular}}
\caption{Mean test accuracy (\%) over $30$ splits of each network and four spectral clustering initializations. All four methods use spectral clustering. The last two apply it after both deletion and addition.}
\label{tab:realdata-accuracy}
\end{table}

In \Cref{tab:realdata-accuracy}, the clique rule improved mean accuracy over deletion alone by less than $0.3$ percentage points on Polblogs and Amazon Photo. With the density rule, the gains were $2.89$ and $0.56$ points, respectively. On Amazon Computers, deletion alone performed slightly better than either repair variant.

\end{document}